\pdfoutput=1
\documentclass[pdflatex,sn-mathphys-ay]{sn-jnl}

\usepackage{graphicx}%
\usepackage{multirow}%
\usepackage{amsmath,amssymb,amsfonts}%
\numberwithin{equation}{section}
\usepackage{amsthm}%
\usepackage{mathrsfs}%
\usepackage[title]{appendix}%
\usepackage{xcolor}%
\usepackage{textcomp}%
\usepackage{manyfoot}%
\usepackage{booktabs}%
\usepackage{algorithm}%
\usepackage{algorithmicx}%
\usepackage{algpseudocode}%
\usepackage{listings}%
\usepackage{bm}
\usepackage{newtxtext}
\usepackage{natbib}
\usepackage{setspace}
\usepackage{ulem} 
\usepackage{accents} 
\usepackage{subfigure}
\usepackage{cancel}
\theoremstyle{thmstyleone}%
\theoremstyle{thmstyletwo}%

\theoremstyle{thmstylethree}%

\begin{document}

\title[Article Title]{A New Triple Decomposition Formula for the Viscous Dissipation Rate of Fluid Motion}


\author*[1]{\fnm{Tao} \sur{Chen}}\email{chentao2023@njust.edu.cn}
\author[1]{\fnm{Yanxu} \sur{Yao}}

\affil*[1]{\orgdiv{School of Physics}, \orgname{Nanjing University of Science and Technology}, \orgaddress{ \city{Nanjing}, \postcode{210094}, \country{China}}}




\abstract{\mathversion{normal}The present study proposes a new triple decomposition formula for the viscous dissipation rate in a generic compressible Newtonian fluid. This novel result is built upon the proposed kinematic vorticity decompositions and the real Schur form of the velocity gradient tensor, in which the vorticity is decomposed into rigid rotation and spin/shear modes within a characteristic algebraic framework, extending beyond the classical single-vorticity paradigm in fluid mechanics. It is shown that the viscous dissipation rate is intrinsically separated into three physical constituents arising from pure shear, isotropic dilatation, and anisotropic straining motions, which definitely receives no actual contribution from rigid rotation. Both the vortical constituent $\mu\omega^2$ and the surface-deformation-stress-related constituent $\Phi_{B}\equiv-2\mu\bm{\nabla}\bm{\cdot}(\bm{B}\bm{\cdot}\bm{u})$ in the existing triple decomposition formula are shown to comprise the nonphysical rigid-rotation contributions from the terms $\pm\mu\Delta$ (where $\bm{B}$ is the surface rate of deformation tensor, and $\Delta$ is the discriminant of the restricted velocity gradient tensor to the rotation-axis-normal plane), and therefore cannot be interpreted as two independent dissipation mechanisms. Notably, being distinguished from the existing triple decompositions, the isotropic dilatational dissipation rate is caused solely by the bulk viscosity and is independent of the dynamic viscosity. The dynamic viscosity accounts for both the pure shear and anisotropic straining dissipation rates. Furthermore, we propose a new integral identity for the global dissipation rate that eliminates the surface integral term of $\Phi_{B}$ in the generalized Bobyleff-Forsyth formula. Example flows include the Lamb-Oseen vortex and the lid-driven cavity flow with an internal square obstacle, revealing the spatial features of different dissipation constituents within typical vortex structures. The proposed theoretical formula could be useful for studying the physical roles of coherent structures and energy dissipation mechanisms in diverse flows.}





\maketitle
\tableofcontents
\section{Introduction}\label{Introduction}
The dissipation rate of fluid kinetic energy is of crucial importance for characterizing small-scale turbulence structures and statistics.
As vividly articulated in the renowned rhyme by~\citet{Richardson1922}, kinetic energy injected at large turbulence scales is transferred to progressively smaller scales, until it is finally dissipated by viscosity at the Kolmogorov scale~\citep{Kolmogorov1941a,Kolmogorov1941b}. The separation of turbulence scales between energy injection and dissipation establishes the notion of the classical energy cascade. This multiscale nature is intrinsic to all turbulent flows, underpinning
much of their complexity. As the Reynolds number approaches infinity, theoretical and numerical studies have suggested a remarkable dissipation anomaly: the mean dissipation rate approaches a finite constant (often referred to as the zeroth law of turbulence)~\citep{Buaria2026turbulence}.  Turbulence intermittency, dominated by small-scale motions, is closely related to the fluctuation dynamics and geometry of vorticity and strain-rate fields, as well as to the dissipation rate ~\citep{Pope2000,Moin2024fundamentals}.

Although existing studies have demonstrated the importance of the dissipation rate (i.e., the dissipation function) in turbulent flows, few theoretical investigations have addressed its mathematical structure and intrinsic connections to vortical, dilatational, and straining flow structures, within the context of vorticity and vortex dynamics. In studying homogeneous isotropic turbulence invoking Stokes's hypothesis (i.e., zero bulk viscosity), the ensemble-averaged viscous dissipation rate is decomposed into ensemble dilatational and solenoidal contributions: $\langle\Phi\rangle\approx\langle\mu\omega^2\rangle+\langle\frac{4}{3}\mu\vartheta^2\rangle$, where the terms (small but nonzero values) arsing from viscosity variations have been neglected~\citep{Zeman1990,Sarkar1991,Lele1994,Samtaney2001}. Here, $\mu$ is the dynamics viscosity, $\bm{\omega}\equiv\bm{\nabla}\times\bm{u}$ is the vorticity, and $\vartheta\equiv\bm{\nabla}\bm{\cdot}\bm{u}$ is the dilatation. This decomposition was modified to incorporate the effect of bulk viscosity, i.e., $\langle\Phi\rangle\approx\langle\mu\omega^2\rangle+\langle\left(\mu_{b}+\frac{4}{3}\mu\right)\vartheta^2\rangle$~\citep{Lele1994}. By using a kinematic identity from~\citet{Truesdell1954},~\citet{WuJZ1999} proposed a triple decomposition for the instantaneous dissipation rate, formulated as $\Phi=\mu\omega^2+\left(\mu_{b}+\frac{4}{3}\mu\right)\vartheta^2+\Phi_{B}$, where $\Phi_{B}\equiv-\mu\bm{\nabla}\bm{\cdot}\left(\bm{B}\bm{\cdot}\bm{u}\right)$ equals the work rate done by the surface deformation stress. It was found that $\Phi_{B}$ contributes only to the change of internal energy, but not to that of kinetic energy. Here, $\bm{B}\equiv\vartheta\bm{I}-\bm{A}^{\rm T}$ is the surface deformation tensor~\citep{Dishington1965}, which describes the rate of change of an oriented material surface element, with $\bm{A}\equiv\bm{\nabla}\bm{u}$ being the velocity gradient tensor (VGT). If $\mu$ is constant, then the spatial average of $\Phi_{B}$ under periodic boundary conditions vanishes. An equivalent version of Wu's triple decomposition was also reported by~\citet{Andreopoulos2000}, though without introducing the surface deformation tensor and the bulk viscosity. In his work, $\Phi_{B}=2\mu(\partial_{j}u_{i}\partial_{i}u_{j}-\vartheta^2)$ was interpreted as ``the contributions to the
dissipation rate by the purely nonhomogeneous part of the flow''. The triple decomposition formula was employed by~\citet{WangJC2012} to analyze the effect of compressibility on small-scale structures in isotropic turbulence based on numerical simulations. The constituents of the dissipation rate, along with some derived quantities, are closely associated with typical coherent turbulence structures, which include axial vortices, shear layers, and shocklets~\citep{Tanaka1993,Fu2010DNS,Johnson2024Multiscale}.

The foregoing studies about the viscous dissipation rate are all based on a single vorticity measure. Although both vorticity and enstrophy have been applied in various flow visualizations since the pioneering work of~\citet{Helmholtz1858} and~\citet{Truesdell1954}, recent studies have revealed that vorticity itself cannot distinguish between pure shear and rigid-rotation (swirling) motions, which usually coexist in a vortex~\citep{Kolar2007VortexID,LiuCQ2018}.
To address this issue, various kinematic decompositions have been proposed to separate the normal straining, rigid rotation, and pure shear constituents embedded within the VGT $\bm{A}$, which encompass the triple decomposition of motion (TDM)~\citep{Kolar2007VortexID,Kronborg2023}, and the normal-nilpotent decomposition (NND) based on the real Schur form~\citep{LiZhen2014,LiuCQ2018,Gao2019RortexVGT,Wang2019Liutex} or the complex Schur form~\citep{Keylock2018schur}. Several kinematic vorticity decompositions have also been proposed, including the Liutex-shear decomposition (LSD)~\citep{LiuCQ2018,Gao2019RortexVGT}, the invariant vorticity decompositions (IVDs)~\citep{Chen2026General}, the direction-dependent vorticity decomposition (DVD)~\citep{Chen2025Kinematic,Chen2026General}, and the operator-form vorticity decomposition (OVD)~\citep{Chen2026Kinematic,Chen2026LagrangianVGT}. In a general viscous flow, axial vortices and shear layers often coexist within a single vortical system, whose asymptotic models are vortex filaments and sheets. The vorticity decomposition approaches enable the quantitative characterization of the interaction and transformation mechanisms between axial vortices and shear layers, which cannot be achieved using the conventional vortex identification criteria.

The physical implications of distinct VGT and vorticity constituents have been explored in forced incompressible isotropic turbulence, wall-bounded turbulence, separated shear flows, and turbulent jets~\citep{Beaumard2019,Das2020,Nagata2020,Arun2024,Yu2021,Keylock2025,BilbaoLudena2025}. Using direct numerical simulation datasets of forced isotropic turbulence,~\citet{Das2020} showed that pure shear, rather than rigid rotation, was dominant in extreme enstrophy and dissipation events associated with strong small-scale intermittency. By contrast, the pressure Laplacian displays no such intermittency. The parallel velocity difference across the shear layer is of the order of the root-mean-squared velocity fluctuation~\citep{Nagata2020}. Strong shear gives rise to flow instability that induces shear-layer roll-up, within which perturbations grow far more rapidly than large-scale turbulent motions~\citep{Watanabe2020}. In a fully developed turbulent channel flow with zero pressure gradient, the contribution of pure shear to total energy dissipation is 99.99\%, while rigid rotation does not cause any viscous dissipation~\citep{WuYF2020}. These numerical findings were further supported by~\citet{Boukharfane2021}, who concluded that the strain-rate magnitude is more correlated with shear than with rigid rotation, and that shear dominates in regions of high intermittency. These findings are consistent with the triple decomposition of the dissipation rate built upon the Reynolds decomposition (namely, that the contribution of large-scale coherent vortices to the dissipation rate is small while residual small-scale turbulence dominates)~\citep{Reynolds1972,Elsner1996,Zhang2026effect}, but they further explicitly emphasize the critical role of shear vorticity in the dissipation nature of small-scale turbulence. Moreover, by introducing a compact upper bound (i.e., the Lee bound) on the non-normality of the VGT to classify vortex flows, it was shown by~\citet{Keylock2019} that within vortex regions there exists a source of intermittency in the turbulent dissipation rate that is masked by standard analysis, namely the approach of the normal total strain to zero. To the author's knowledge, however, no theoretical analysis of the viscous dissipation rate has yet been conducted using the vorticity decomposition approach.

The article is organized as follows.  Sections~\ref{cv} and~\ref{Invariant vorticity decompositions} establish the theoretical foundation by introducing the commutative vorticity operators, the real Schur form, and the invariant vorticity decompositions. Section~\ref{triple} is dedicated to the triple decomposition formulae for the viscous dissipation rate, including Wu's formula and our new one. After a discussion on the Bolyleff-Forsyth formula in Section~\ref{BF_equation}, we apply the theoretical results to the Lamb-Oseen vortex in Section~\ref{example_flow}. In Section~\ref{cavity_flow}, the lid-driven cavity flow with an internal square obstacle at $Re=1000$ is examined as a second example to demonstrate the physics of the dissipation rate constituents. Conclusions and discussions are presented in Section~\ref{Conclusions and Outlook}.

\section{Commutative vorticity operators and real Schur form}\label{cv}
\begin{figure}[t]
	\centering
	\subfigure[]{
		\begin{minipage}[t]{0.8\linewidth}
			\centering
			\includegraphics[width=1.0\columnwidth,trim={6cm 5cm 6cm 3cm},clip]{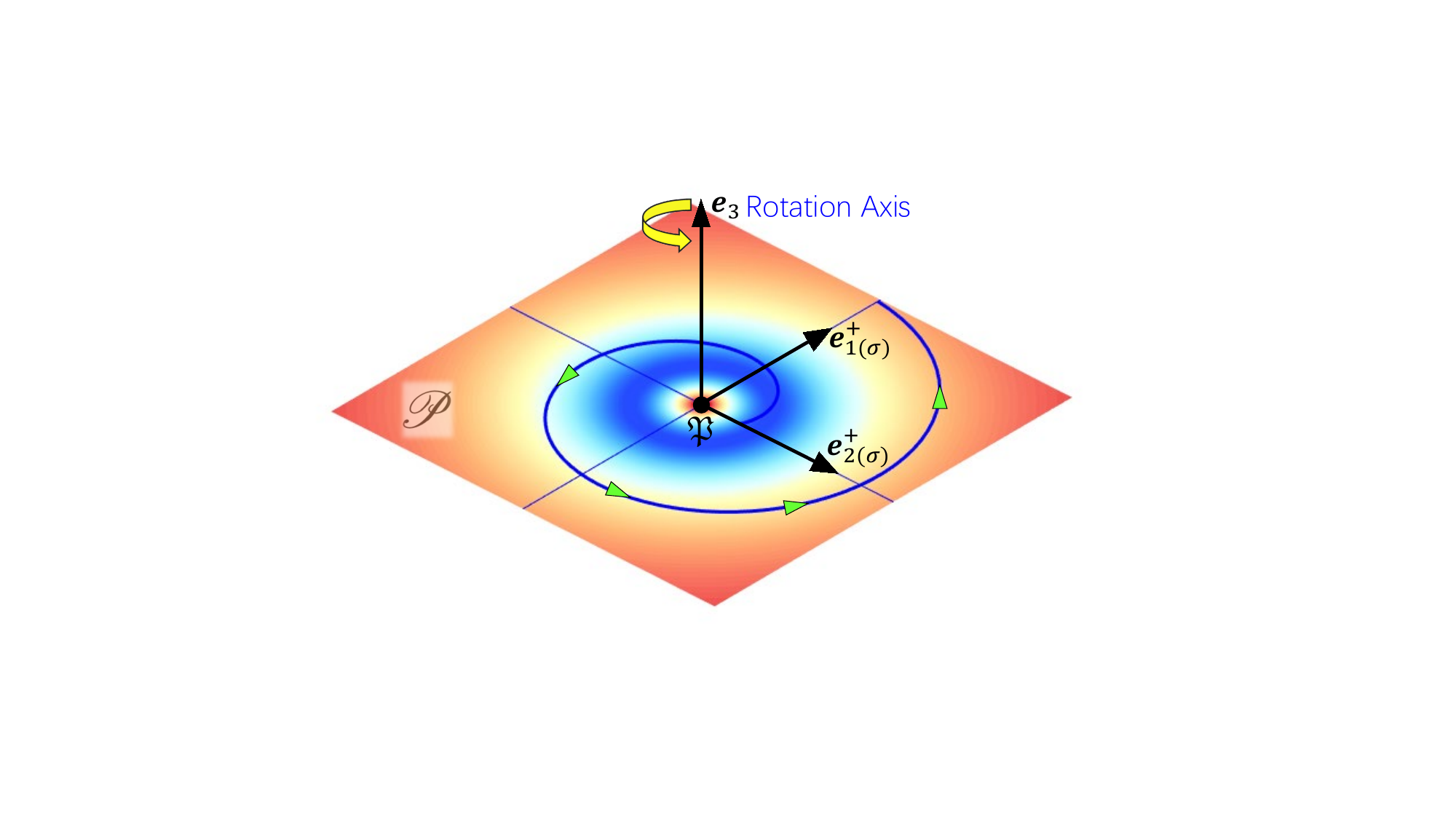}
			\label{rotation_axis_and_plane}
		\end{minipage}%
	}%
	
	\subfigure[]{
		\begin{minipage}[t]{0.9\linewidth}
			\centering
			\includegraphics[width=1.0\columnwidth,trim={5cm 1.5cm 5cm 1.5cm},clip]{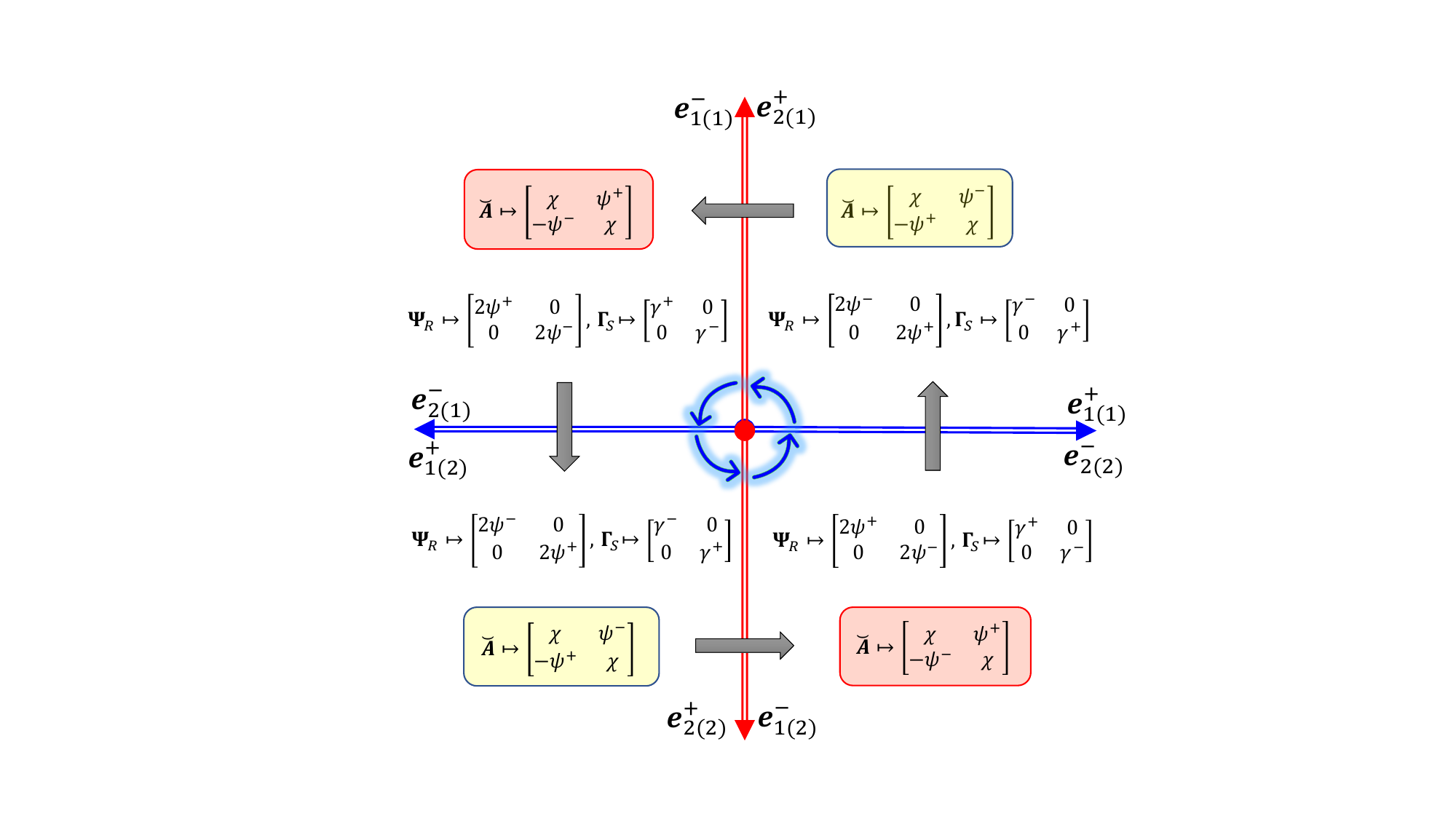}
			\label{Schur_frames}
		\end{minipage}%
	}%
	\caption{(a) The Schur frames $(\bm{e}_{1(\sigma)}^{\pm},\bm{e}_{2(\sigma)}^{\pm},\bm{e}_{3})$ at the point $\mathfrak{P}$, where $\sigma\in\left\{1,2\right\}$. The axis of rotation $\bm{e}_{3}$ is the real eigenvector of the VGT determined by the condition $\omega_{3}\equiv\bm{\omega}\bm{\cdot}\bm{e}_{3}>0$. The rotation-axis-normal plane is denoted as $\mathscr{P}\equiv{\rm Span}\left\{\bm{e}_{1(\sigma)}^{\pm},\bm{e}_{2(\sigma)}^{\pm}\right\}$. The blue curve on $\mathscr{P}$ represents a typical swirling streamline of the velocity field relative to $\mathfrak{P}$, with the green arrows indicating its orientation. (b) The matrix representations of $\breve{\bm{A}}$ and the vorticity-operator pair $(\bm{\Psi}_{R},\bm{\Gamma}_{S})$ on $\mathscr{P}$ under different Schur frames.}
	\label{kkkk}
\end{figure}

We consider an arbitrary instantaneous velocity field $\bm{u}$ and the resulting velocity gradient tensor (VGT) $\bm{A}\equiv\bm{\nabla}\bm{u}$. Applying the symmetric-antisymmetric decomposition (SAD) to the VGT yields $\bm{A}=\bm{D}+\bm{\varOmega}$, where $\bm{D}\equiv(\bm{A}+\bm{A}^{\rm T})/2$ is the strain-rate tensor, and $\bm{\varOmega}\equiv(\bm{A}-\bm{A}^{\rm T})/2$ is the rotation-rate tensor. The dual vector of $\bm{\varOmega}$ gives the vorticity $\bm{\omega}\equiv\bm{\nabla}\times\bm{u}$ (i.e., the curl of the velocity field). According to the general principle of~\citet{Chong1990General}, the traditional vortical-flow region $\mathscr{V}$ should satisfy the condition $\Delta_{\rm 3D}>0$, where $\Delta_{\rm 3D}$ denotes the discriminant of the characteristic polynomial of the VGT. This implies a closed or spiral streamlines of the relative velocity field near the considered point. The VGT at any point $\mathfrak{P}\in\mathscr{V}$ has one real eigenvalue $\lambda_{r}$ and a pair of complex conjugate eigenvalues $\lambda_{\rm cr}\pm\rm{i}\lambda_{\rm ci}~(\lambda_{\rm ci}>0)$, where $\chi\equiv\lambda_{\rm cr}$ is the real part and $\lambda_{\rm ci}$ the imaginary part. The local axis of rotation is uniquely defined as the real eigenvector $\bm{e}_{3}$ subjected to the positive axial vorticity component, i.e., $\omega_{3}=\bm{\omega}\bm{\cdot}\bm{e}_{3}>0$~\citep{LiuCQ2018,Tian2018VortexVector}. Then, denoting the 2D plane perpendicular to $\bm{e}_{3}$ as $\mathscr{P}$, the Euclidean space attached to the point $\mathfrak{P}$ admits an orthogonal decomposition $\mathbb{R}^{3}=\mathscr{P}\oplus\left\{\zeta\bm{e}_{3}\lvert\zeta\in\mathbb{R}\right\}$. On the rotation-axis-normal plane $\mathscr{P}$,~\citet{Chen2026Kinematic} proposed an operator-form vorticity decomposition (OVD) as
\begin{subequations}
	\begin{gather}
		\omega_3 \mathbf{I}_{\rm 2D} \equiv \bm{\Psi}_R + \bm{\Gamma}_S,\label{com1} \\
		[\bm{\Psi}_R,\bm{\Gamma}_S] \equiv \bm{\Psi}_R \circ \bm{\Gamma}_S - \bm{\Gamma}_S \circ \bm{\Psi}_R \equiv \mathbf{O},\label{com2}
	\end{gather}
\end{subequations}
where $\mathbf{I}_{\rm 2D}$ is the 2D identity tensor on $\mathscr{P}$; $\bm{\Psi}_{R}$ is the rigid-rotation vorticity operator and $\bm{\Gamma}_{S}$ is the spin vorticity operator, which satisfy the commutation relation~\eqref{com2}. In an arbitrary Cartesian orthonormal basis $\left\{\breve{\bm{e}}_{1},\breve{\bm{e}}_{2}\right\}$ spanning $\mathscr{P}$, the restricted VGT and strain-rate tensors are, respectively, $\breve{\bm{A}}=\breve{A}_{\xi\eta}\breve{\bm{e}}_{\xi}\breve{\bm{e}}_{\eta}$ and $\breve{\bm{D}}=\breve{D}_{\xi\eta}\breve{\bm{e}}_{\xi}\breve{\bm{e}}_{\eta}$ where $\breve{A}_{\xi\eta}=\breve{\bm{e}}_{\xi}\bm{\cdot}\breve{\bm{A}}\bm{\cdot}\breve{\bm{e}}_{\eta}=\breve{\bm{e}}_{\xi}\bm{\cdot}\bm{A}\bm{\cdot}\breve{\bm{e}}_{\eta}$, $\breve{D}_{\xi\eta}=(\breve{A}_{\xi\eta}+\breve{A}_{\eta\xi})/2$ for $\left\{\xi,\eta\right\}\in\left\{1,2\right\}$. The discriminant of $\breve{\bm{A}}$ is calculated as $\Delta\equiv\Delta_{\rm 2D}=4(\breve{A}_{11}\breve{A}_{22}-\breve{A}_{12}\breve{A}_{21})-(\breve{A}_{11}+\breve{A}_{22})^2$. This leads to the following matrix representations of $(\bm{\Psi}_R,\bm{\Gamma}_S)$:
\begin{subequations}\label{vorticity_operators}
	\begin{gather}
		\boldsymbol{\Psi}_R \mapsto 
		\begin{bmatrix}
			2\breve{A}_{12} & -(\breve{A}_{11} - \breve{A}_{22}) \\
			-(\breve{A}_{11} - \breve{A}_{22}) & -2\breve{A}_{21}
		\end{bmatrix}, \\
		\boldsymbol{\Gamma}_S \mapsto 
		\begin{bmatrix}
			-2\breve{D}_{12} & \breve{D}_{11} - \breve{D}_{22} \\
			\breve{D}_{11} - \breve{D}_{22} & 2\breve{D}_{21}
		\end{bmatrix}.
	\end{gather}
\end{subequations}
As shown by~\citet{Chen2026Kinematic}, the eigenvalues of $\bm{\Psi}_{R}$ are given by $(2\psi^{-}\geq2\psi^{+})$
\begin{subequations}
\begin{equation}\label{RS1}
	R_{N}^{+}\equiv2\psi^{+} = \omega_3 - \sqrt{\omega_3^2 - \Delta},~~
	R_{N}^{-}\equiv2\psi^{-} = \omega_3 + \sqrt{\omega_3^2 - \Delta},
\end{equation}
while those of $\bm{\Gamma}_{S}$ are given by $(\gamma^{+}=-\gamma^{-})$
\begin{equation}\label{RS2}
		S_{N}^{+}\equiv\gamma^{+}=\sqrt{\omega_3^2 - \Delta},~~	S_{N}^{-}\equiv\gamma^{-}=-\sqrt{\omega_3^2 - \Delta}.
\end{equation}	
\end{subequations}
From~\eqref{RS1} and~\eqref{RS2}, we obtain two decompositions for the normal vorticity component:
\begin{equation}
\omega_{3}=2\psi^{+}+\gamma^{+}=2\psi^{-}+\gamma^{-}.
\end{equation}
As demonstrated in figure~\ref{kkkk}, their complete common real eigenvectors, together with $\bm{e}_{3}$, constitute four pairs of right-handed orthonormal bases (referred to as the Schur frame~\citep{Chen2026Kinematic,Chen2026General}), which include \((\bm{e}_{1(\sigma)}^{+},\bm{e}_{2(\sigma)}^{+},\bm{e}_{3})\) and \((\bm{e}_{1(\sigma)}^{-},\bm{e}_{2(\sigma)}^{-},\bm{e}_{3})\), with \(\bm{e}_{3}=\bm{e}_{1(\sigma)}^{\pm}\times\bm{e}_{2(\sigma)}^{\pm}\) and $\sigma\in\left\{1,2\right\}$. Consequently, we obtain the following results.
\begin{itemize}
	\item\textbf{Case A.} Under the Schur frame $(\bm{e}_{1(\sigma)}^{+},\bm{e}_{2(\sigma)}^{+},\bm{e}_{3})$, the matrix of $\bm{A}$ takes the real Schur form as
	\begin{subequations}\label{CaseAab}
	\begin{equation}
		\bm{A} \mapsto
		\begin{bmatrix}
			\chi & \psi^{+} + \gamma^{+} & -\beta_{(\sigma)}^+ \\
			-\psi^{+} & \chi & \alpha_{(\sigma)}^+ \\
			0 & 0 & \lambda_r
		\end{bmatrix}
		=\begin{bmatrix}
			\chi & \psi^{-} & -\beta_{(\sigma)}^+ \\
			-\psi^{+} & \chi & \alpha_{(\sigma)}^+ \\
			0 & 0 & \lambda_r
		\end{bmatrix}.
	\end{equation}
	Therefore, on the plane $\mathscr{P}$, it follows that
	\begin{equation}
	\breve{\bm{A}}\mapsto\begin{bmatrix}
		\chi & \psi^{-}  \\
		-\psi^{+} & \chi
	\end{bmatrix},~~	\bm{\Psi}_{R}\mapsto\begin{bmatrix}
	2\psi^{-} & 0 \\
    0 & 2\psi^{+}
	\end{bmatrix},~~	\bm{\Gamma}_{S}\mapsto\begin{bmatrix}
	\gamma^{-} & 0 \\
	0 & \gamma^{+}
	\end{bmatrix}.
	\end{equation}		
	\end{subequations}
		\item\textbf{Case B.} Under the Schur frame $(\bm{e}_{1(\sigma)}^{-},\bm{e}_{2(\sigma)}^{-},\bm{e}_{3})$, the matrix of $\bm{A}$ takes the real Schur form as
	\begin{subequations}\label{CaseBab}
	\begin{equation}
		\bm{A} \mapsto
		\begin{bmatrix}
			\chi & \psi^{-} + \gamma^{-} & -\beta_{(\sigma)}^{-} \\
			-\psi^{-} & \chi & \alpha_{(\sigma)}^{-}\\
			0 & 0 & \lambda_r
		\end{bmatrix}
		=\begin{bmatrix}
			\chi & \psi^{+} & -\beta_{(\sigma)}^{-} \\
			-\psi^{-} & \chi & \alpha_{(\sigma)}^{-} \\
			0 & 0 & \lambda_r
		\end{bmatrix}.
	\end{equation}
		Therefore, on the plane $\mathscr{P}$, it follows that
	\begin{equation}
		\breve{\bm{A}}\mapsto\begin{bmatrix}
			\chi & \psi^{+}  \\
			-\psi^{-} & \chi
		\end{bmatrix},~~	\bm{\Psi}_{R}\mapsto\begin{bmatrix}
			2\psi^{+} & 0 \\
			0 & 2\psi^{-}
		\end{bmatrix},~~	\bm{\Gamma}_{S}\mapsto\begin{bmatrix}
			\gamma^{+} & 0 \\
			0 & \gamma^{-}
		\end{bmatrix}.
	\end{equation}			
	\end{subequations}
\end{itemize}
Here, the relative stretching rates along the Schur basis vectors are $\lambda_{r}=\bm{e}_{3}\bm{\cdot}\bm{A}\bm{\cdot}\bm{e}_{3}$ and $\chi=\bm{e}_{1(\sigma)}^{\pm}\bm{\cdot}\bm{A}\bm{\cdot}\bm{e}_{1(\sigma)}^{\pm}=\bm{e}_{2(\sigma)}^{\pm}\bm{\cdot}\bm{A}\bm{\cdot}\bm{e}_{2(\sigma)}^{\pm}$. Letting $(\gamma^{+})^{2}=(\gamma^{-})^{2}\equiv\gamma^2$, the 2D discriminant of $\breve{\bm{A}}$ is expressed as
\begin{equation}
	\Delta=4\lambda_{\rm ci}^2=4\psi^{+}\psi^{-}=\omega_{3}^{2}-\gamma^{2},
\end{equation}
which is equivalent to the 3D discriminant
\begin{equation}
\Delta_{\mathrm{3D}} = \frac{1}{27} \lambda_{\mathrm{ci}}^2 \left[ \lambda_{\mathrm{ci}}^2 + (\chi - \lambda_r)^2 \right]^2 = \frac{1}{108} \Delta \left[ \frac{1}{4} \Delta + (\chi - \lambda_r)^2 \right]^2 .
\end{equation}
For $\Delta\leq 0$, the VGT possesses three real eigenvalues, and the rotation axis $\bm{e}_{3}$ can be chosen as one of the eigenvectors according to the physical requirements of a specific problem~\citep{Chen2026Kinematic}. The canonical matrices in~\eqref{CaseAab} and~\eqref{CaseBab} can be extended and applied to the entire domain~\citep{LiZhen2024}. Once the rotation axis is determined, the analysis proceeds analogously to the case of  $\Delta>0$.

\section{Invariant vorticity decompositions}\label{Invariant vorticity decompositions}
From~\eqref{CaseAab} and~\eqref{CaseBab}, we obtain two invariant vorticity decompositions (IVDs) as follows.
\begin{itemize}
	\item \textbf{Case A.} Under the Schur frame $(\bm{e}_{1(\sigma)}^{+},\bm{e}_{2(\sigma)}^{+},\bm{e}_{3})$, the strain-rate and rotation-rate tensors are
	\begin{equation}
	\bm{D}\mapsto\begin{bmatrix}
		\chi & \frac{1}{2}\gamma^{+} & -\frac{1}{2}\beta_{(\sigma)}^+ \\
		\frac{1}{2}\gamma^{+} & \chi & \frac{1}{2}\alpha_{(\sigma)}^+ \\
		-\frac{1}{2}\beta_{(\sigma)}^+ & \frac{1}{2}\alpha_{(\sigma)}^+ & \lambda_r
	\end{bmatrix},~\bm{\varOmega}\mapsto	\begin{bmatrix}
	0 & \psi^{+} + \frac{1}{2}\gamma^{+} & -\frac{1}{2}\beta_{(\sigma)}^+ \\
	-\left(\psi^{+} + \frac{1}{2}\gamma^{+}\right) & 0 & \frac{1}{2}\alpha_{(\sigma)}^+ \\
	\frac{1}{2}\beta_{(\sigma)}^+ & -\frac{1}{2}\alpha_{(\sigma)}^+ & 0
	\end{bmatrix}.
	\end{equation}
	Evaluating the dual vector of $\bm{\varOmega}$ yields the IVD-I as
\begin{subequations}
	\begin{gather}
		\bm{\omega}=\bm{R}_{N}^{+}+\bm{S}_{N}^{+}, \label{vv1} \\
		\bm{R}_{N}^{+}\equiv2\psi^{+}\bm{e}_{3},~\bm{S}_{N}^{+}\equiv\alpha_{(\sigma)}^{+}\bm{e}_{1(\sigma)}^{+}+\beta_{(\sigma)}^{+}\bm{e}_{2(\sigma)}^{+}+\gamma^{+}\bm{e}_{3}.\label{vv2}
	\end{gather}
\end{subequations}
In this case, $\bm{R}_{N}^{+}$ is termed the characteristic rigid-rotation mode, which is exactly the Liutex (or Rortex) widely used in extracting vortices in complex flows~\citep{LiuCQ2018,Wang2019Liutex,Liu2019ObjectiveRortex,Liu2020LiutexActa}. Equations~\eqref{vv1} and~\eqref{vv2} are referred to as the Liutex-shear decomposition (LSD) in the region where $\Delta>0$.
$\bm{S}_{N}^{+}$ is termed the characteristic spin mode, whose magnitude is 
\begin{eqnarray}
\lVert\bm{S}_{N}^{+}\rVert^{2}&=&(\alpha_{(\sigma)}^{+})^2+(\beta_{(\sigma)}^{+})^2+(\gamma^+)^2\nonumber\\
&=&\lVert\bm{\omega}\rVert^2-\omega_{3}^2+\gamma^2\nonumber\\
&=&\lVert\bm{\omega}\rVert^2-\Delta.
\end{eqnarray}
Clearly, $\alpha_{(\sigma)}^{+}\equiv\bm{\omega}\bm{\cdot}\bm{e}_{1(\sigma)}^{+}$ and $\beta_{(\sigma)}^{+}\equiv\bm{\omega}\bm{\cdot}\bm{e}_{2(\sigma)}^{+}$ vary with the selected Schur frame.
	\item \textbf{Case B.} Under the Schur frame $(\bm{e}_{1(\sigma)}^{-},\bm{e}_{2(\sigma)}^{-},\bm{e}_{3})$, the strain-rate and rotation-rate tensors are
	\begin{equation}
		\bm{D}\mapsto\begin{bmatrix}
			\chi & \frac{1}{2}\gamma^{-} & -\frac{1}{2}\beta_{(\sigma)}^- \\
			\frac{1}{2}\gamma^{-} & \chi & \frac{1}{2}\alpha_{(\sigma)}^- \\
			-\frac{1}{2}\beta_{(\sigma)}^- & \frac{1}{2}\alpha_{(\sigma)}^- & \lambda_r
		\end{bmatrix},~\bm{\varOmega}\mapsto	\begin{bmatrix}
			0 & \psi^{-} + \frac{1}{2}\gamma^{-} & -\frac{1}{2}\beta_{(\sigma)}^- \\
			-\left(\psi^{-} + \frac{1}{2}\gamma^{-}\right) & 0 & \frac{1}{2}\alpha_{(\sigma)}^- \\
			\frac{1}{2}\beta_{(\sigma)}^- & -\frac{1}{2}\alpha_{(\sigma)}^- & 0
		\end{bmatrix}.
	\end{equation}
	Evaluating the dual vector of \(\bm{\varOmega}\) yields the IVD-II as
\begin{subequations}
	\begin{gather}
		\bm{\omega}=\bm{R}_{N}^{-}+\bm{S}_{N}^{-}, \\
		\bm{R}_{N}^{-}\equiv2\psi^{-}\bm{e}_{3},~\bm{S}_{N}^{-}\equiv\alpha_{(\sigma)}^{-}\bm{e}_{1(\sigma)}^{-}+\beta_{(\sigma)}^{-}\bm{e}_{2(\sigma)}^{-}+\gamma^{-}\bm{e}_{3}.
	\end{gather}
\end{subequations}
In this case, $\bm{R}_{N}^{-}$ denotes the characteristic rigid-rotation mode, and $\bm{S}_{N}^{-}$ represents the characteristic spin/shear mode~\citep{Chen2026General,Chen2026Kinematic,Chen2026LagrangianVGT}. 
	The magnitude of $\bm{S}_{N}^{-}$ is evaluated as
	\begin{eqnarray}
		\lVert\bm{S}_{N}^{-}\rVert^{2}&=&(\alpha_{(\sigma)}^{-})^2+(\beta_{(\sigma)}^{-})^2+(\gamma^-)^2\nonumber\\
		&=&\lVert\bm{\omega}\rVert^2-\omega_{3}^2+\gamma^2\nonumber\\
		&=&\lVert\bm{\omega}\rVert^2-\Delta.
	\end{eqnarray}
	Clearly, $\alpha_{(\sigma)}^{-}\equiv\bm{\omega}\bm{\cdot}\bm{e}_{1(\sigma)}^{-}$ and $\beta_{(\sigma)}^{-}\equiv\bm{\omega}\bm{\cdot}\bm{e}_{2(\sigma)}^{-}$ vary with the selected Schur frame.
\end{itemize}

In summary, for a given Schur frame $\left\{\bm{e}_{1},\bm{e}_{2},\bm{e}_{3}\right\}$, we drop the subscripts and superscripts of the relevant physical quantities to facilitate the subsequent analysis, arriving at the following unified representation:
\begin{subequations}
\begin{equation}\label{A_and_D}
	\bm{A} \mapsto
	\begin{bmatrix}
		\chi & \psi + \gamma & -\beta \\
		-\psi & \chi & \alpha \\
		0 & 0 & \lambda_{r}
	\end{bmatrix},~\bm{D}\mapsto 	\begin{bmatrix}
	\chi & \frac{1}{2}\gamma & -\frac{1}{2}\beta \\
	\frac{1}{2}\gamma & \chi & \frac{1}{2}\alpha \\
	-\frac{1}{2}\beta & \frac{1}{2}\alpha & \lambda_{r}
	\end{bmatrix},
\end{equation}
where the relative stretching rates are given by
\begin{equation}
\lambda_{r}=\bm{e}_{3}\bm{\cdot}\bm{A}\bm{\cdot}\bm{e}_{3},~\chi=\bm{e}_{1}\bm{\cdot}\bm{A}\bm{\cdot}\bm{e}_{1}=\bm{e}_{2}\bm{\cdot}\bm{A}\bm{\cdot}\bm{e}_{2}.
\end{equation}
\end{subequations}
The two IVDs can be expressed in a unified form as
\begin{subequations}\label{bb12}
	\begin{gather}
		\bm{\omega} = \bm{R}_{N}+\bm{S}_{N}, \label{bb1} \\
		\bm{R}_{N} = 2\psi\bm{e}_{3},~\bm{S}_{N}=\alpha\bm{e}_{1}+\beta\bm{e}_{2}+\gamma\bm{e}_{3}. \label{bb2}
	\end{gather}
\end{subequations}
The triplet $(\lVert\bm{S}_{N}\rVert,\lVert\bm{\omega}\rVert,\sqrt{\lvert\Delta\rvert})$ must satisfy the Pythagorean theorem (i.e., the Gougu theorem in China)
\begin{subequations}\label{eqs310ab}
	\begin{itemize}
		\item For $\Delta>0$, 
		\begin{equation}
			\lVert\bm{\omega}\rVert^2=\lVert\bm{S}_{N}\rVert^2+(\sqrt{\Delta})^2;
		\end{equation}
		\item For $\Delta\leq0$, 
		\begin{equation}
			\lVert\bm{S}_{N}\rVert^2=\lVert\bm{\omega}\rVert^2+(\sqrt{-\Delta})^2.
		\end{equation}
	\end{itemize}
\end{subequations}

\section{Triple decomposition formulae for the viscous dissipation rate}\label{triple}
\subsection{The concept of the viscous dissipation rate}
For a general compressible Newtonian fluid, the viscous stress tensor satisfies the Cauchy-Poisson constitutive relation~\citep{Serrin1959,Batchelor1967}
\begin{eqnarray}\label{gg1}
\bm{T}_{\rm vis}=2\mu\bm{D}+\left(\mu_{b}-\frac{2}{3}\mu\right)\vartheta\bm{I},
\end{eqnarray}
where $\mu$ is the dynamic viscosity, and $\mu_{b}$ the bulk viscosity; $\bm{I}\equiv\bm{I}_{\rm 3D}$ denotes the 3D unit tensor. All viscosities are assumed as constant throughout the discussion. The fluid dilatation is
\begin{equation}\label{dilatation_rate}
	\vartheta\equiv\bm{\nabla}\bm{\cdot}\bm{u}={\rm tr}(\bm{A})={\rm tr}(\bm{D})=2\chi+\lambda_{r}.
\end{equation}
The Naiver-Stokes (NS) equation governs the evolution dynamics of fluid and is expressed as
\begin{eqnarray}\label{gg2}
\rho\frac{D\bm{u}}{Dt}=-\bm{\nabla}p+\bm{\nabla}\bm{\cdot}\bm{T}_{\rm vis}+\rho\bm{f},
\end{eqnarray}
where $\rho$ is the density, $p$ is the pressure, $\bm{u}$ is the velocity, and $\bm{f}$ is the body force per unit mass; $D/Dt$ is the material derivative. Taking the dot product of~\eqref{gg2} with $\bm{u}$, we obtain the evolution equation of the kinetic energy which reads
\begin{equation}\label{hhh1}
\rho\frac{D}{Dt}\left(\frac{1}{2}u^2\right)=-\bm{\nabla}\bm{\cdot}(p\bm{u})+p\vartheta+\bm{\nabla}\bm{\cdot}(\bm{T}_{\rm vis}\bm{\cdot}\bm{u})-\Phi+\rho\bm{f}\bm{\cdot}\bm{u}.
\end{equation}
The viscous dissipation rate is written as
\begin{eqnarray}\label{viscous_dissipation}
\Phi\equiv\bm{T}_{\rm vis}\bm{:}\bm{D}=2\mu\bm{D}\bm{:}\bm{D}+\left(\mu_{b}-\frac{2}{3}\mu\right)\vartheta^2,
\end{eqnarray}
which is the rate at which the mechanical
work is transferred into heat.
Denoting the deviatoric strain-rate tensor as $\bm{D}^{\prime}\equiv\bm{D}-(1/3)\vartheta\bm{I}$,~\eqref{viscous_dissipation} implies the non-negativity of $\Phi$:
\begin{eqnarray}
	\Phi=2\mu\bm{D}^{\prime}\bm{:}\bm{D}^{\prime}+\mu_{b}\vartheta^2\geq 0.
\end{eqnarray}

\subsection{Wu's triple decomposition formula for the viscous dissipation rate}\label{sec4p2}
The surface deformation tensor is defined as $\bm{B}\equiv\vartheta\bm{I}-\bm{A}^{\rm T}$, which satisfies $\bm{\nabla}\bm{\cdot}\bm{B}=\bm{0}$~\citep{Truesdell1954,Dishington1965}. For a directed material surface element $\delta\bm{\Sigma}=\delta\Sigma\bm{n}_{\Sigma}$, its relative rate of change is directly related to $\bm{B}$ via $\frac{1}{\delta\Sigma}\frac{D\delta\bm{\Sigma}}{Dt}=\bm{n}_{\Sigma}\bm{\cdot}\bm{B}$, where $\delta\Sigma$ denotes the differential surface area, and $\bm{n}_{\Sigma}$ denotes the surface unit normal vector~\citep{Dishington1965,Batchelor1967,Wu2005FluidKinematics,Xie2013,Chen2026General}. For constant $\mu$, the surface deformation tensor does not affect the local momentum balance~\citep{Wu2006vorticity}. Using the identity $
\bm{D}:\bm{D} = \vartheta^2 + \frac12 \omega^2 - \nabla\cdot(\bm{B}\cdot \boldsymbol{u})$~\citep{Truesdell1954}, a triple decomposition formula for $\Phi$ was proposed as~\citep{WuJZ1999,Wu2006vorticity}
\begin{eqnarray}\label{Wu_formula}
\Phi=\mu\omega^{2}+\mu_{\vartheta}\vartheta^2+\Phi_{B},~\Phi_{B}\equiv-2\mu\bm{\nabla}\bm{\cdot}\left(\bm{B}\bm{\cdot}\bm{u}\right).
\end{eqnarray}
On the right-hand side of this formula, the first term is related to the vorticity magnitude $\omega\equiv\lVert\bm{\omega}\rVert$ (or the enstrophy $\Omega\equiv\frac{1}{2}\omega^2$) and the dynamic viscosity $\mu$. The second term is associated with the dilatation $\vartheta$ and the longitudinal viscosity $\mu_{\vartheta}\equiv\mu_{b}+\frac{4}{3}\mu$. The third term $\Phi_{B}$ can be either positive or negative, which equals exactly the work rate per unit volume done by the ``surface deformation stress'' $\bm{t}_{s}=-2\mu\bm{n}_{\Sigma}\bm{\cdot}\bm{B}$, i.e.,
\begin{eqnarray}
-2\mu\bm{\nabla}\bm{\cdot}\left(\bm{B}\bm{\cdot}\bm{u}\right)=\lim\limits_{\mathscr{V}\rightarrow 0}\frac{1}{\mathscr V}\int_{\partial\mathscr{V}}\bm{t}_{s}\bm{\cdot}\bm{u}dS=\Phi_{B}.
\end{eqnarray}
Here, the material volume $\mathscr{V}$ is bounded by the closed surface $\partial\mathscr{V}$; $\bm{t}_{s}$ represents the viscous resistance of the fluid surface to its motion and deformation~\citep{Wu2006vorticity}.
The term $\bm{\nabla}\bm{\cdot}(\bm{T}_{\rm vis}\bm{\cdot}\bm{u})$ in~\eqref{hhh1} can be decomposed as
\begin{equation}\label{decomp1}
\bm{\nabla}\bm{\cdot}(\bm{T}_{\rm vis}\bm{\cdot}\bm{u})=\bm{\nabla}\bm{\cdot}\left(\mu_{\vartheta}\vartheta\bm{u}\right)-\bm{\nabla}\bm{\cdot}\left(\mu\bm{\omega}\times\bm{u}\right)-2\mu\bm{\nabla}\bm{\cdot}\left(\bm{B}\bm{\cdot}\bm{u}\right).
\end{equation} 
The last term in~\eqref{decomp1} exactly cancel $\Phi_{B}$ in~\eqref{Wu_formula}. Therefore, the work rate done by the surface deformation stress does not affect the rate of change of the kinetic energy but always cause a change of the internal energy and entropy. For this reason, the sum of the first two terms on the right-hand side of~\eqref{Wu_formula} forms the reduced dissipation rate $\widehat{\Phi}\equiv\mu\omega^2+\mu_{\vartheta}\vartheta^2$ in the sense of $\bm{T}_{\rm vis}$ is replaced by the reduced viscous stress tensor $\widehat{\bm{T}}\equiv\mu_{\vartheta}\vartheta\bm{I}+2\mu\bm{\varOmega}$~\citep{WuJZ1999}. It is noted that due to $\Phi_{B}$, the dissipation rate could exist even for irrotational incompressible flows (or the viscous potential flow)~\citep{Joseph2003,Buresti2009}.
 
We show that the term $\Phi_{B}$ can be further written as
\begin{eqnarray}\label{Phi_B_and_Q}
\Phi_{B}&=&-2\mu(\bm{\nabla}\bm{\cdot}\bm{B})\bm{\cdot}\bm{u}-2\mu\bm{B}\bm{:}\bm{A}\nonumber\\
&=&-2\mu\bm{B}\bm{:}\bm{A}\nonumber\\
&=&-2\mu\left(\vartheta^2-\bm{A}^{\rm T}\right)\bm{:}\bm{A}\nonumber\\
&=&-2\mu\left(\vartheta^2-{\rm tr}(\bm{A}^2)\right)\nonumber\\
&=&-4\mu\mathcal{Q},
\end{eqnarray}
which is proportional to the second principal invariant $\mathcal{Q}\equiv\frac{1}{2}\left(\vartheta^2-{\rm tr}(\bm{A}^2)\right)$ of the VGT~\citep{Hunt1988eddies,Jeong1995Vortex}. Since $\mathcal{Q}=0$ must hold on a stationary no-slip boundary~\citep{Chen2024}, so does $\Phi_{B}$. Moreover, $-2\mathcal{Q}$ serves as the sound source for the modified Phillips wave equation~\citep{Mao2022a} and its boundary generation mechanism was discussed in~\citet{Chen2024}. For incompressible flow, the pressure satisfies $\nabla^{2}(p/\rho)=2\mathcal{Q}$ which implies $\Phi_{B}=-2\nu\nabla^{2}p$.

Although the decomposition~\eqref{Wu_formula} has proven useful in existing studies, its individual terms may incorporate nonphysical physical effects. For example, consider a pure rigid-body rotation about the axis $\bm{e}_{3}$ with the angular velocity $\bm{W}(t)=W\bm{e}_{3}$. Since $\bm{D}=\bm{O}$, it is shown that $\bm{A}=\bm{\varOmega}$, $\vartheta=0$, and $\bm{\omega}=2\bm{W}$. Then~\eqref{viscous_dissipation} implies the zero dissipation rate $\Phi=0$. The individual terms in~\eqref{Wu_formula} are evaluated as
\begin{equation}\label{tt1}
	\mu\omega^2=4\mu W^2,~\mu_{\vartheta}\vartheta^2=0,~\Phi_{B}=-4\mu\mathcal{Q}=-4\mu W^2.
\end{equation}
Equation~\eqref{tt1} suggests that the rigid rotation produces a dissipation rate of $4\mu W^2$ through the term $\mu\omega^2$, which is exactly cancelled by $\Phi_{B}$, yielding $\Phi=0$. Physically, however, rigid-body rotation gives rise to no viscous dissipation. This simple example illustrates that $\mu\omega^2$ and $\Phi_{B}$ cannot be interpreted as two distinct mechanisms due to complex physical constituents. This observation motivates the proposition of a new decomposition formula for $\Phi$ in \S~\ref{A new decomposition formula of viscous dissipation rate}.
\begin{figure}[t]
	\centering 
	\includegraphics[width=1.0\columnwidth,trim={2cm 2cm 2cm 3cm},clip]{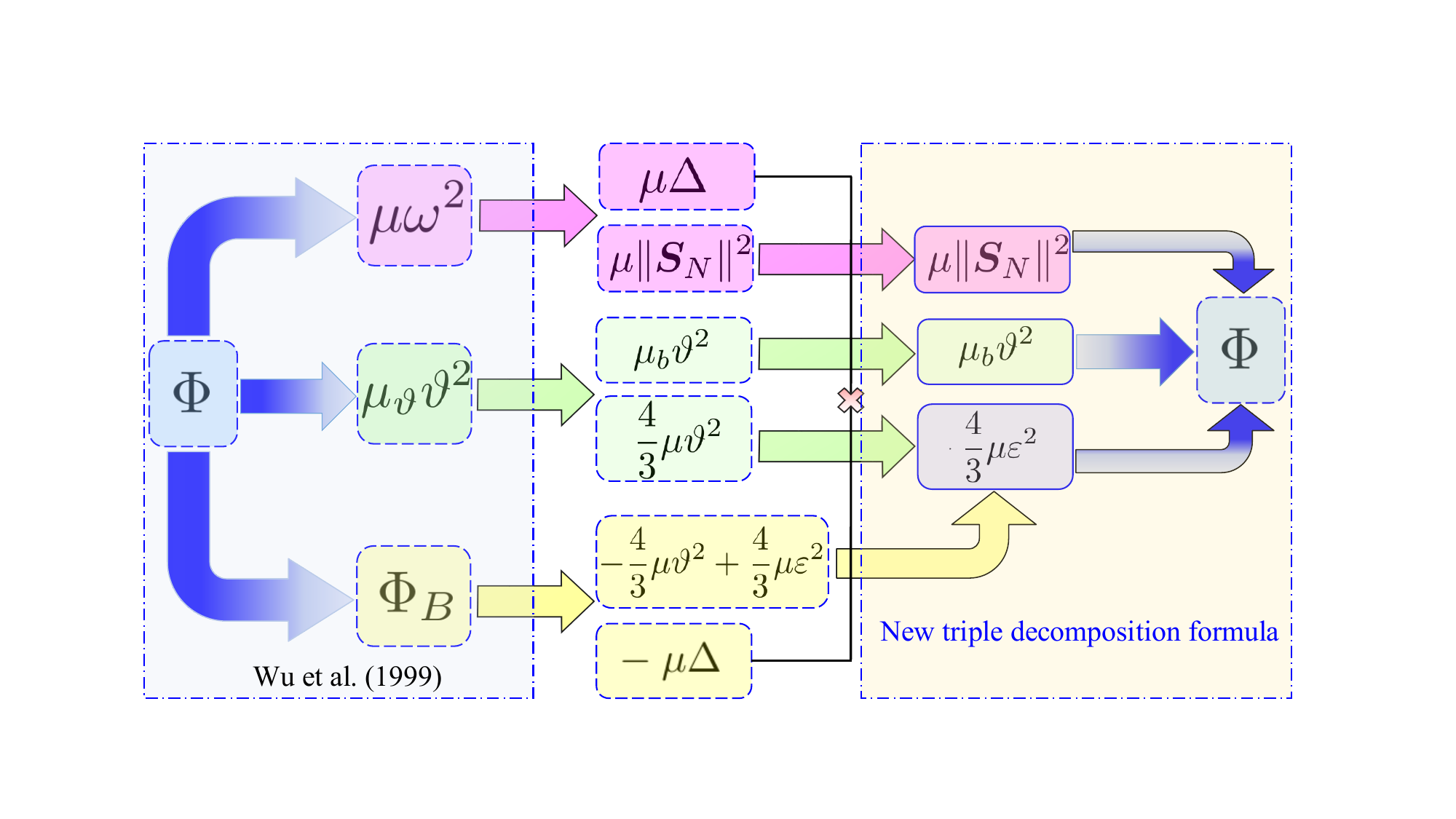}
	\caption{Relationship between Wu's triple decomposition formula for the viscous dissipation rate~\eqref{Wu_formula} and the new triple decomposition formula~\eqref{final_expression} in the present work. The contributions to $\mu\omega^2$ and $\Phi_{B}$ arising from rigid rotation are embedded within $\pm\mu\Delta$. Since rigid rotation does not cause actual dissipation, $\mu\omega^2$ and $\Phi_{B}$ cannot be interpreted as two distinct viscous dissipation mechanisms. Nevertheless, the three constituents in Wu's decomposition can be associated with the enstrophy, the dilatation squared, and the work rate per unit volume done by the surface deformation stress, respectively.} 
	\label{Dissipation_Wu_present}
\end{figure}

\subsection{A new triple decomposition formula for the viscous dissipation rate}\label{A new decomposition formula of viscous dissipation rate}
Using~\eqref{eqs310ab}, the vortical term $\mu\omega^2$ in~\eqref{Wu_formula} evaluates to 
\begin{equation}\label{xx1}
\mu\omega^2=\mu\lVert\bm{S}_{N}\rVert^{2}+\mu\Delta.
\end{equation}
It is noted that the rigid rotation $\psi$ is hidden in $\mu\Delta$.
Using~\eqref{dilatation_rate}, the dilatational dissipation rate $	\mu_{\vartheta}\vartheta^2$ is expanded as
\begin{eqnarray}\label{xx6}
	\mu_{\vartheta}\vartheta^2&=&\mu_{b}\vartheta^{2}+\frac{4}{3}\mu\vartheta^{2}\nonumber\\
	&=&\mu_{b}\vartheta^{2}+\frac{4}{3}\mu(4\chi^2+4\chi\lambda_{r}+\lambda_{r}^2).
\end{eqnarray}
From the matrix of $\bm{A}$ in~\eqref{A_and_D}, we obtain
\begin{subequations}\label{xx23}
	\begin{align}
		\vartheta^2&=({\rm tr}(\bm{A}))^2=4\chi^2+4\chi\lambda_{r}+\lambda_{r}^2,\label{xx2}\\
		{\rm tr}(\bm{A}^{2})&=2\chi^2+\lambda_{r}^2-\frac{1}{2}\Delta.\label{xx3}
	\end{align}
\end{subequations}
Therefore, the second principal invariant of the VGT is evaluated as
\begin{equation}\label{QQQ}
\mathcal{Q}=\chi^2+2\chi\lambda_{r}+\frac{1}{4}\Delta,
\end{equation}
where $\chi^2$ and $2\chi\lambda_{r}$ originate from $\vartheta^2$, while $\frac{1}{4}\Delta$ comes from ${\rm tr}(\bm{A}^{2})$. Substituting~\eqref{QQQ} into~\eqref{Phi_B_and_Q} yields
\begin{eqnarray}\label{xx5}
	\Phi_{B}&=&\mu\left(-4\chi^{2}-8\chi\lambda_{r}-\Delta\right)\nonumber\\
	&=&\frac{4}{3}\mu\left(-3\chi^2-6\chi\lambda_{r}\right)-\mu\Delta\nonumber\\
	&=&-\frac{4}{3}\mu\vartheta^2+\frac{4}{3}\mu\varepsilon^2-\mu\Delta.
	\end{eqnarray}
When summing over~\eqref{xx1},~\eqref{xx6} and~\eqref{xx5}, $\mu\Delta$ from~\eqref{xx1} and $-\mu\Delta$ from~\eqref{xx5} cancel each other out.
Summing the terms owing to the relative stretching rates in~\eqref{xx6} and~\eqref{xx5} gives $\frac{4}{3}\mu\varepsilon^2$, where $\varepsilon\equiv\chi-\lambda_{r}$ denotes the difference between the relative stretching rates along $\bm{e}_{1,2}$ and $\bm{e}_{3}$. Consequently, we arrive at a new triple decomposition of $\Phi$ as
	\begin{eqnarray}\label{final_expression}
		\Phi=\mu\lVert\bm{S}_{N}\rVert^2+\mu_{b}\vartheta^2+\frac{4}{3}\mu\varepsilon^2.
		\end{eqnarray}
These relations are clearly demonstrated in figure~\ref{Dissipation_Wu_present}.
Each constituent term in~\eqref{final_expression} has a clear physical interpretation. The first term represents the pure shear dissipation rate due to the dynamic viscosity. The second term denotes the isotropic dilatational dissipation rate owing to the bulk viscosity. The third term represents the anisotripic straining dissipation rate due to the dynamic viscosity. Notably, although the rigid-rotation motion makes no contribution to $\Phi$, it contributes to both $\mu\omega^2$ and $\Phi_{B}$ through $\mu\Delta$ and $-\mu\Delta$, respectively. The absence of rigid rotation in~(\ref{final_expression}) clearly elucidates why shear, rather than rigid rotation, dominates during strongly intermittent events observed in the numerical simulations~\citep{Das2020,WuYF2020}. Since rigid rotation does not induce any dissipation, the term $\mu\omega^2$ cannot be interpreted as an independent dissipation mechanism; rather, it can serve as a measure of the enstrophy $\Omega\equiv\omega^2/2$ (i.e., the vorticity strength).

\section{Bobyleff-Forsyth formula and global dissipation rate}\label{BF_equation}
\begin{itemize}
	\item For incompressible flow, the global dissipation rate in a material volume $\mathscr{V}$ with the boundary surface $\partial\mathscr{V}$ can be evaluated via the Bobyleff-Forsyth (B-F) formula~\citep{Bobyleff1873,Forsyth1880}
	\begin{eqnarray}\label{xx12}
		\int_{\mathscr{V}}\Phi dV=\int_{\mathscr{V}}\mu\omega^2 dV+2\mu\oint_{\partial\mathscr{V}}\bm{n}\bm{\cdot}\bm{a}dS,
	\end{eqnarray}
	where $\bm{a}=\partial_{t}\bm{u}+\bm{u}\bm{\cdot}\bm{\nabla}\bm{u}$ is the fluid acceleration on $\partial\mathscr{V}$. When $\bm{a}=\bm{0}$ holds on $\partial\mathscr{V}$, the global dissipation rate is exactly determined by the total enstrophy in $\mathscr{V}$. For irrotational flow, the global dissipation rate can be evaluated from the
	component of the acceleration normal to $\partial\mathscr{V}$. This equation was also derived by~\citet{Lamb1932hydrodynamics} and~\citet{Serrin1959} using different approaches, also used in the analysis of~\citet{Buresti2009,Buresti2012elements}. Since the fluid is incompressible (i.e., $\vartheta\equiv\bm{\nabla}\bm{\cdot}\bm{u}$), it holds that
	\begin{equation}\label{xx3}
		\oint_{\partial\mathscr{V}}\bm{n}\bm{\cdot}\frac{\partial\bm{u}}{\partial t}dS=\int_{\mathscr{V}}\bm{\nabla}\bm{\cdot}\frac{\partial\bm{u}}{\partial t}dV=\int_{\mathscr{V}}\frac{\partial\vartheta}{\partial t}dV=0,
	\end{equation}
	~\eqref{xx12} is equivalently expressed as
	\begin{eqnarray}\label{xx4}
		\int_{\mathscr{V}}\Phi dV=\int_{\mathscr{V}}\mu\omega^2 dV+2\mu\oint_{\partial\mathscr{V}}\bm{n}\bm{\cdot}(\bm{u}\bm{\cdot}\bm{\nabla}\bm{u})dS.
	\end{eqnarray}
	\item For compressible flow, integrating~\eqref{Wu_formula} over the material volume $\mathscr{V}$ yields a generalized B-F formula ~\citep{WuJZ1999}:
	\begin{eqnarray}\label{xxx5}
		\int_{\mathscr{V}}\Phi dV=\int_{\mathscr{V}}\mu\omega^2 dV+\int_{\mathscr{V}}\mu_{\vartheta}\vartheta^2 dV-2\mu\oint_{\partial\mathscr{V}}\bm{n}\bm{\cdot}\bm{B}\bm{\cdot}\bm{u}dS.
	\end{eqnarray}
	When $\bm{n}\bm{\cdot}\bm{B}\bm{\cdot}\bm{u}=0$ holds on $\partial\mathscr{V}$, the global dissipation rate is simply obtained by the integrals of $\omega^2$ and $\vartheta^2$. However, according to the discussion in \S\S~\ref{sec4p2} and \ref{A new decomposition formula of viscous dissipation rate}, each term on the right-hand side of~\eqref{xxx5} cannot be interpreted as an independent dissipation mechanism.
	\item For compressible flow, by the integral of~\eqref{final_expression} over the material volume $\mathscr{V}$, we derive a new integral identity for the viscous dissipation rate as
	\begin{eqnarray}\label{final_expression1}
		\int_{\mathscr{V}}\Phi dV=\int_{\mathscr{V}}\mu\lVert\bm{S}_{N}\rVert^{2}dV+\int_{\mathscr{V}}\mu_{b}\vartheta^{2}dV+\int_{\mathscr{V}}\frac{4}{3}\mu\varepsilon^{2}dV.
	\end{eqnarray}
	In contrast to~\eqref{xxx5}, no surface integral term exists in~\eqref{final_expression1}. Importantly, each term on the right-hand side of~\eqref{final_expression1} can be interpreted as an independent physical mechanism. On the right-hand side of~\eqref{final_expression1}, these non-negative terms represent, from left to right, the global dissipation rates due to pure shear, isotropic dilatation, and anisotropic straining motions.
\end{itemize}

\section{The Lamb-Oseen Vortex}\label{example_flow}
\subsection{Solutions to velocity and vorticity fields}
\begin{figure}[t]
	\centering
	\subfigure[]{
		\begin{minipage}[t]{0.5\linewidth}
			\centering
			\includegraphics[width=1.0\columnwidth,trim={0cm 1.3cm 0cm 1.5cm},clip]{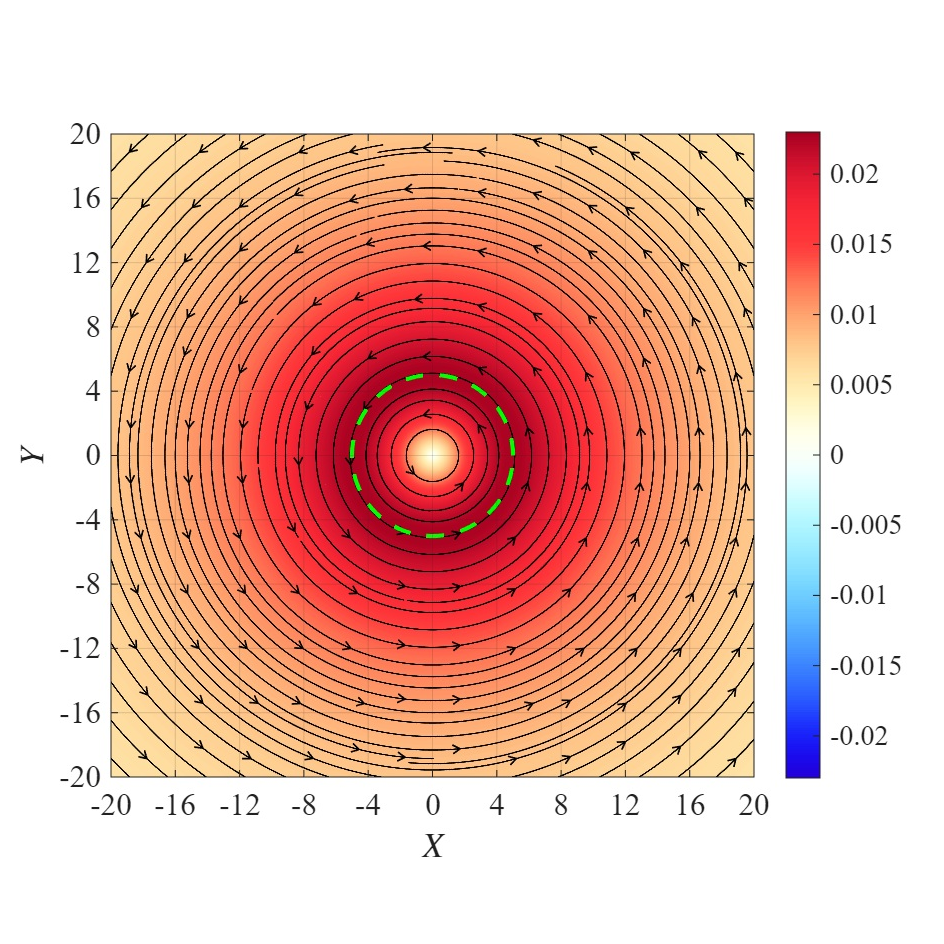}
			\label{utheta_profile1}
		\end{minipage}%
	}%
	\subfigure[]{
		\begin{minipage}[t]{0.5\linewidth}
			\centering
			\includegraphics[width=1.0\columnwidth,trim={8cm 1.6cm 7cm 2cm},clip]{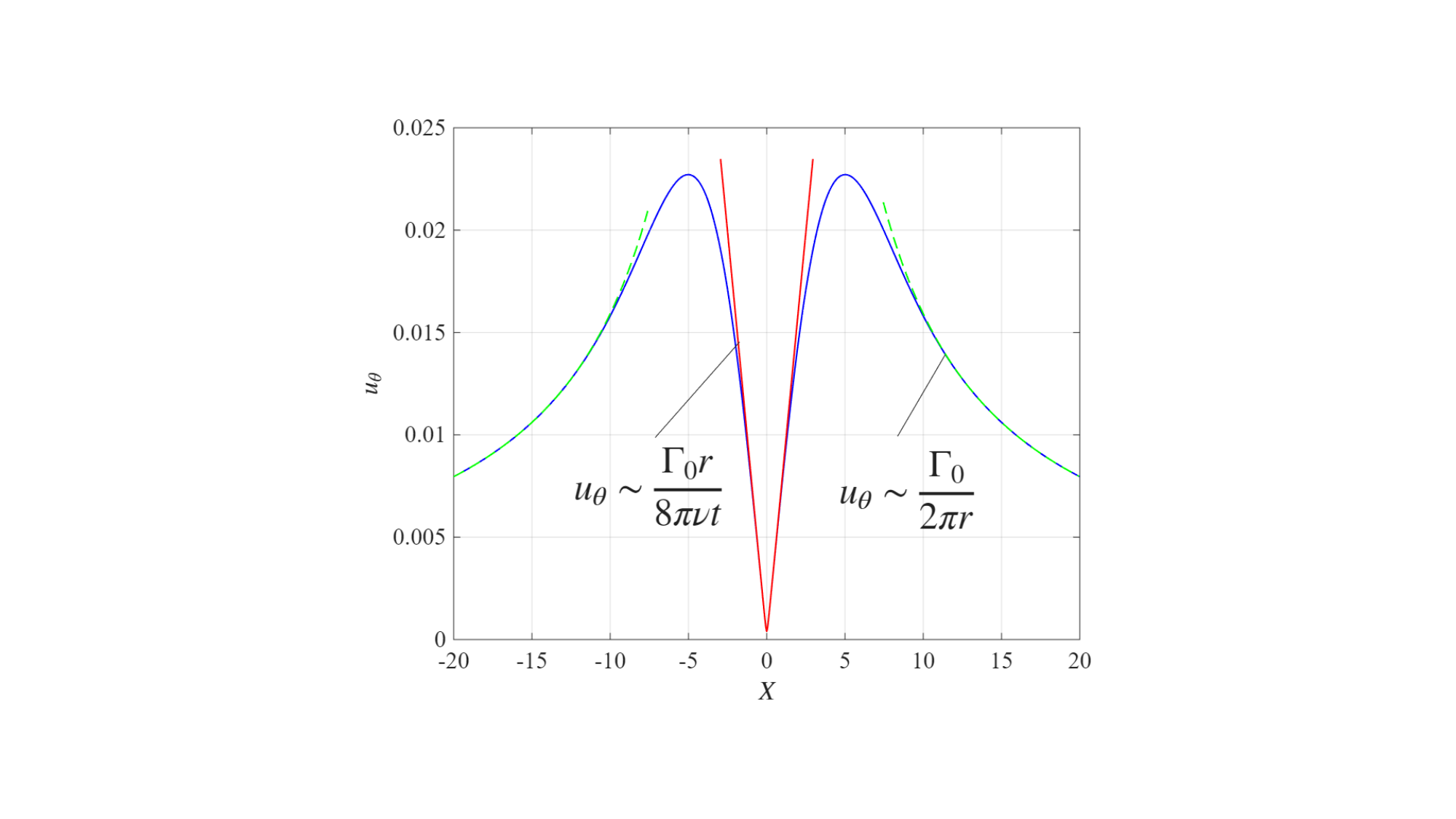}
			\label{utheta_profile2}
		\end{minipage}%
	}%
	\caption{(a) Streamlines superimposed on the contour maps of $u_{\theta}$. The green dashed circle denotes the vortex--core radius $r_{c}=5.0128$, where $u_{\theta}$ attains its maximum and $\Delta=0$. (b) The radial profile of $u_{\theta}$ and two asymptotes.}
	\label{visual0}
\end{figure}

\begin{figure}[h!]
	\centering
		\subfigure[$\omega_{z}$]{
		\begin{minipage}[t]{0.5\linewidth}
			\centering
			\includegraphics[width=1.0\columnwidth,trim={0cm 1.3cm 0cm 1.5cm},clip]{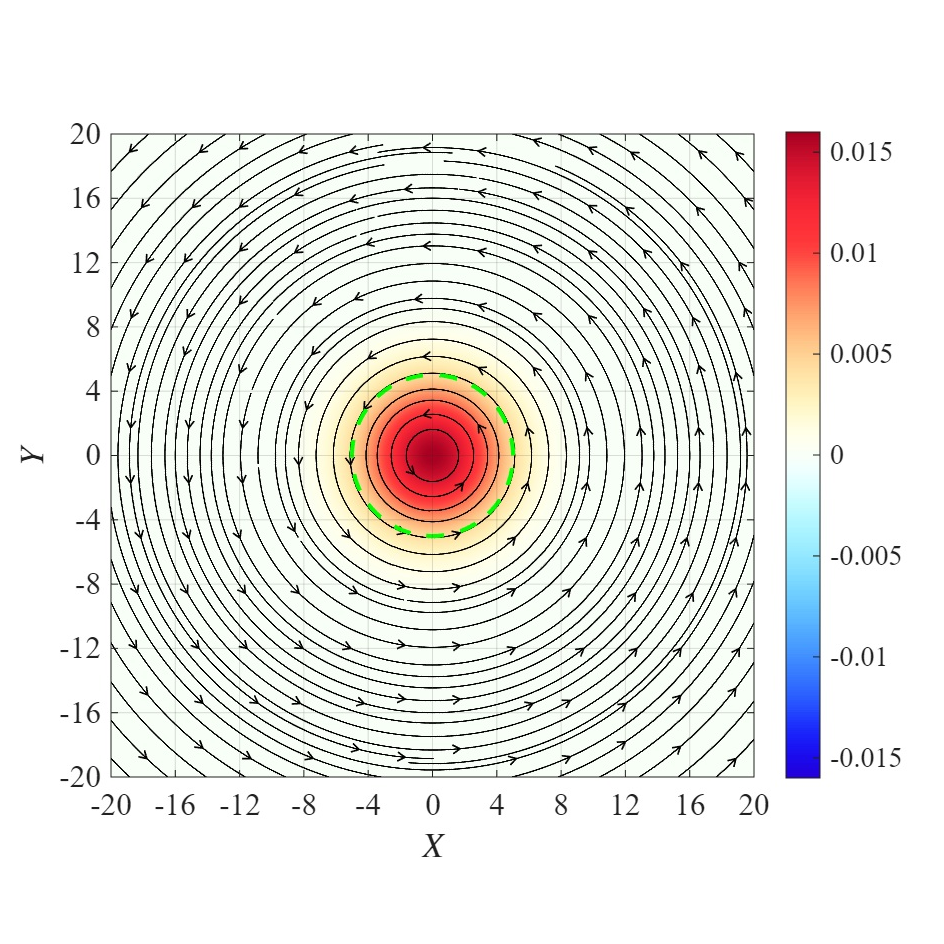}
			\label{omegaz_LO}
		\end{minipage}%
	}%
	
	\subfigure[$\bm{R}_{N}^{+}\bm{\cdot}\bm{e}_{z}$]{
		\begin{minipage}[t]{0.5\linewidth}
			\centering
			\includegraphics[width=1.0\columnwidth,trim={0cm 1.3cm 0cm 1.5cm},clip]{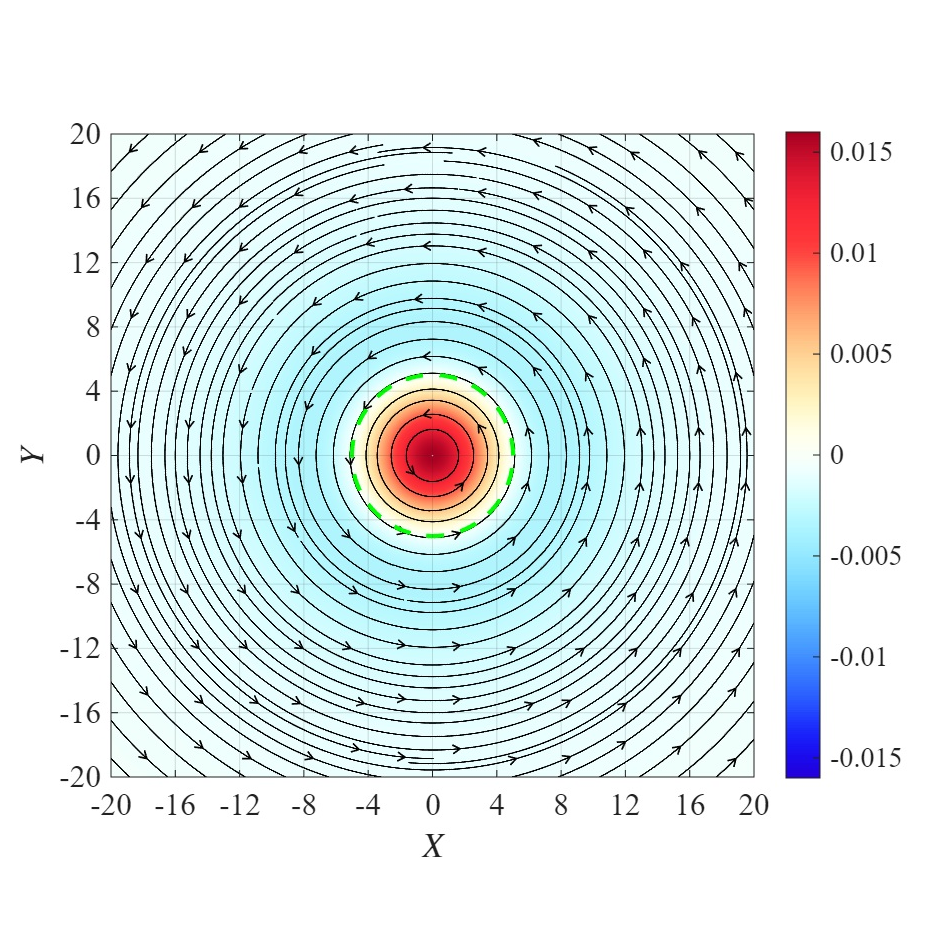}
			\label{RNplus_LO}
		\end{minipage}%
	}%
	\subfigure[$\bm{S}_{N}^{+}\bm{\cdot}\bm{e}_{z}$]{
		\begin{minipage}[t]{0.5\linewidth}
			\centering
			\includegraphics[width=1.0\columnwidth,trim={0cm 1.3cm 0cm 1.5cm},clip]{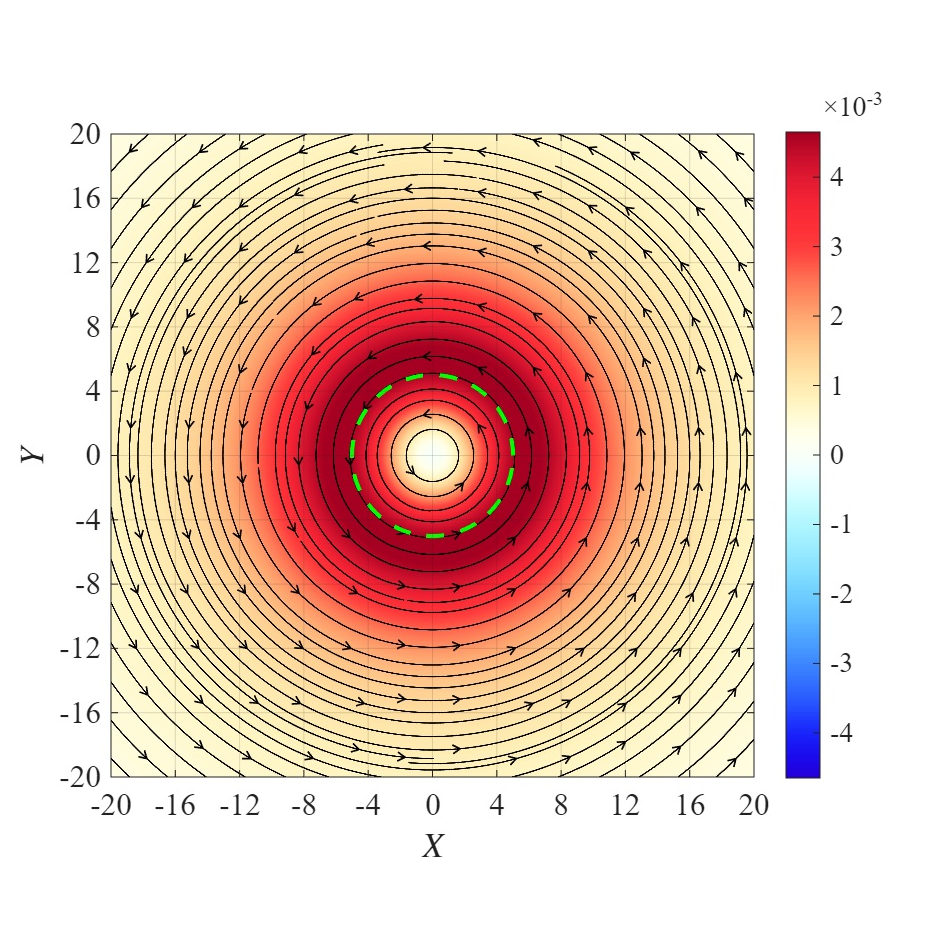}
			\label{SNplus_LO}
		\end{minipage}%
	}%
	
	\subfigure[$\bm{R}_{N}^{-}\bm{\cdot}\bm{e}_{z}$]{
		\begin{minipage}[t]{0.5\linewidth}
			\centering
			\includegraphics[width=1.0\columnwidth,trim={0cm 1.3cm 0cm 1.5cm},clip]{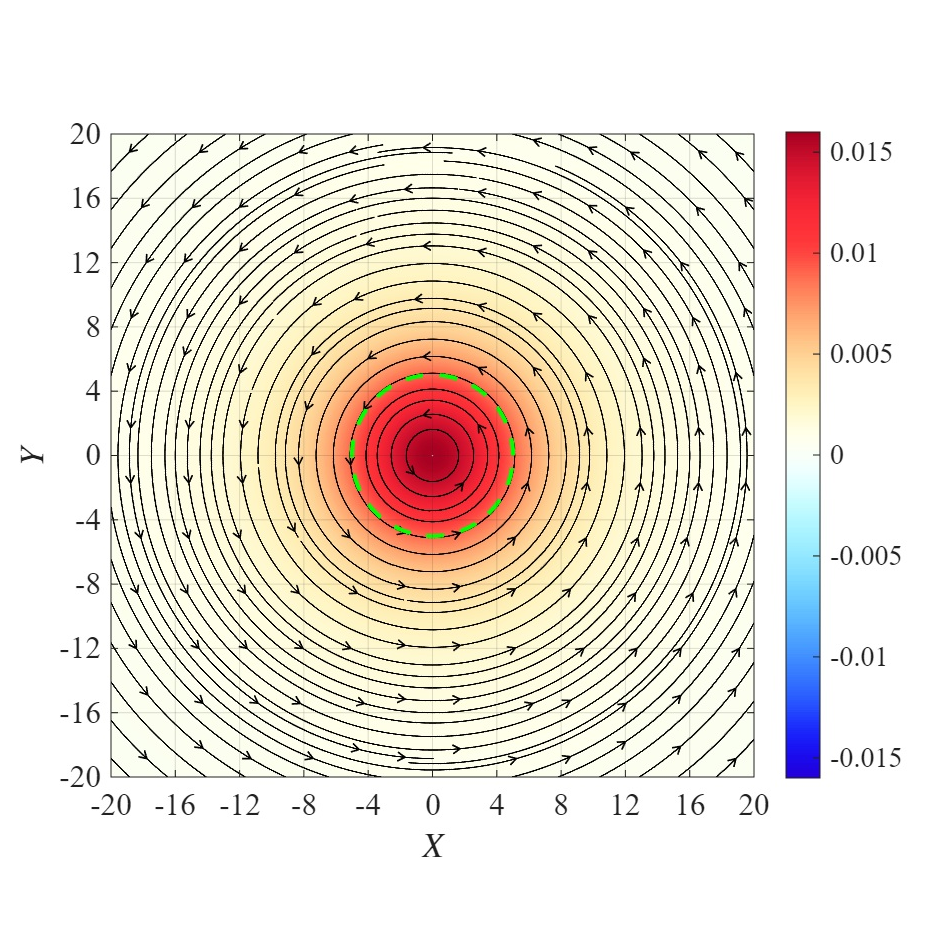}
			\label{RNminus_LO}
		\end{minipage}%
	}%
	\subfigure[$\bm{S}_{N}^{-}\bm{\cdot}\bm{e}_{z}$]{
		\begin{minipage}[t]{0.5\linewidth}
			\centering
			\includegraphics[width=1.0\columnwidth,trim={0cm 1.3cm 0cm 1.5cm},clip]{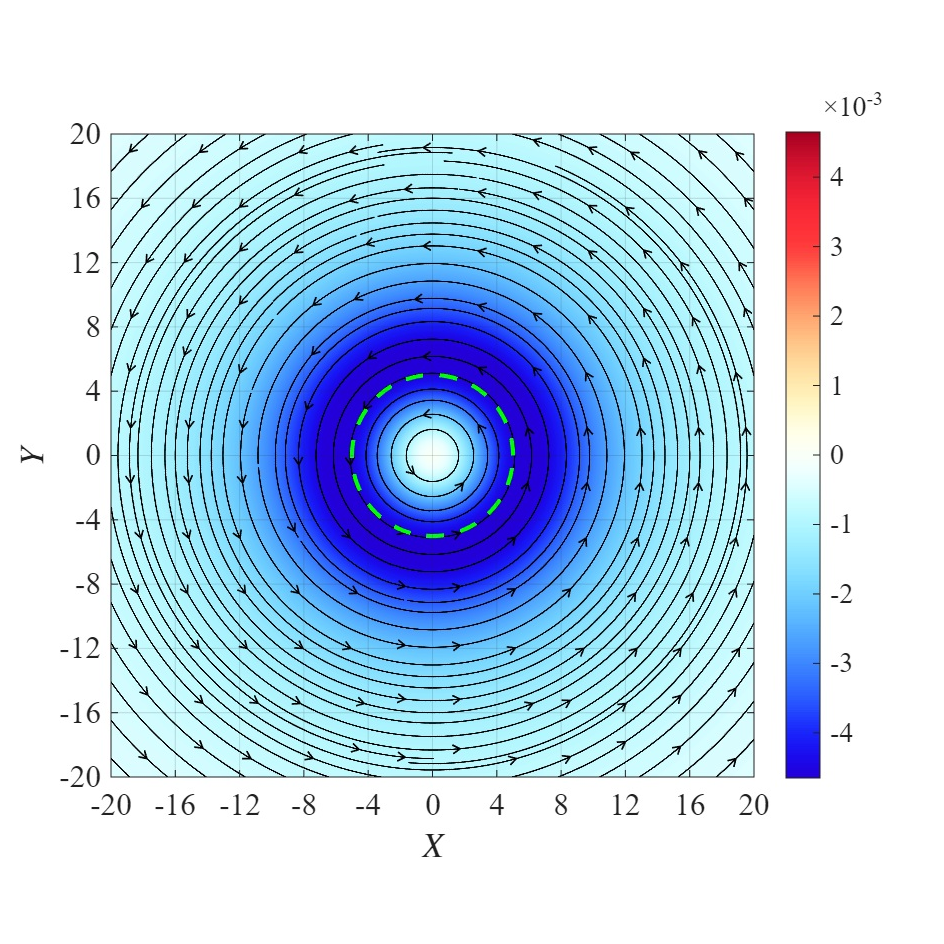}
			\label{SNminus_LO}
		\end{minipage}%
	}%
	\caption{Instantaneous contour maps of (a) $\omega_{z}$, (b) $\bm{R}_{N}^{+}\bm{\cdot}\bm{e}_{z}$, (c) $\bm{S}_{N}^{+}\bm{\cdot}\bm{e}_{z}$, (d) $\bm{R}_{N}^{-}\bm{\cdot}\bm{e}_{z}$, and (e) $\bm{S}_{N}^{-}\bm{\cdot}\bm{e}_{z}$ for the Lamb-Oseen vortex.}
	\label{vorticity_modes_Lamb_Oseen}
\end{figure}

To demonstrate the application of the new decomposition~\eqref{final_expression}, we consider the Lamb--Oseen vortex solution of the incompressible NS equations~\citep{Lamb1932hydrodynamics,Oseen1912wirbel}. This planar axisymmetric analytical solution describes the unsteady diffusion process of a point vortex initially positioned at the origin $O$. We adopt the cylindrical coordinate system $(r,\theta,z)$ with the orthonormal basis $(\bm{e}_{r},\bm{e}_{\theta},\bm{e}_{z})$. The velocity field is expressed as
\begin{eqnarray}\label{utheta}
\bm{u}=u_{\theta}\bm{e}_{\theta}= \frac{\Gamma_0}{2\pi r} \left( 1 - \exp \left( -\frac{r^2}{4\nu t} \right) \right)\bm{e}_{\theta},
\end{eqnarray}
where $\Gamma_0$ characterizes the vortex strength, $t$ is time, and $\nu=\mu/\rho$ is the kinematic viscosity. The normalized contour map of $u_{\theta}$ is shown in figure~\ref{utheta_profile1}, while its radial profile is given in figure~\ref{utheta_profile2}. When $r\rightarrow 0^+$, $u_{\theta}\sim\Gamma_{0}r/(8\pi\nu t)$ behaves like a rigid-body rotation with the angular velocity $\Gamma_{0}/(8\pi\nu t)$. When $r\rightarrow+\infty$, $u_{\theta}\sim\Gamma_{0}/(2\pi r)$ behaves like a point vortex with circulation strength $\Gamma_{0}$. It follows from~\eqref{utheta} that
\begin{subequations}
\begin{equation}\label{LO4}
	\frac{\partial u_\theta}{\partial r}
	=
	\frac{\Gamma_0}{2\pi r^2}
	\left[
	\left(
	1+\frac{r^2}{2\nu t}
	\right)
	\exp\left(-\frac{r^2}{4\nu t}\right)
	-1
	\right],
\end{equation}
\begin{equation}\label{LO5}
	\frac{u_{\theta}}{r}=\frac{\Gamma_0}{2\pi r^2}\left(1-\exp\left(-\frac{r^2}{4\nu t}\right)\right).
\end{equation}
\end{subequations}
The root of the equation $\partial_{r}u_{\theta}=0$ yields the maximum velocity point at $r_{c}=2.2418\sqrt{\nu t}$, which defines the radius of the vortex core. It can be shown that $\partial_{r}u_{\theta}<u_{\theta}/r$ for $r>0$, $t>0$ and $\Gamma_{0}>0$. The curl of~\eqref{utheta} yields the vorticity $\bm{\omega}=\omega_{z}\bm{e}_{z}$ as (see figure~\ref{omegaz_LO})
\begin{eqnarray}\label{LO6}
	\omega_{z}=\frac{\partial u_\theta}{\partial r}+\frac{u_\theta}{r}=\frac{\Gamma_0}{4\pi\nu t}\exp\left(-\frac{r^2}{4\nu t}\right).
\end{eqnarray}
Since $\omega_{z}>0$ for $t>0$ and $r>0$, the rotation axis is determined as $\bm{e}_{3}=\bm{e}_{z}$. The dilatation is $\vartheta=0$.
\begin{figure}[htbp]
	\centering
	\subfigure[$\mu\omega^2$]{
		\begin{minipage}[t]{0.5\linewidth}
			\centering
			\includegraphics[width=1.0\columnwidth,trim={0cm 1.3cm 0cm 1.5cm},clip]{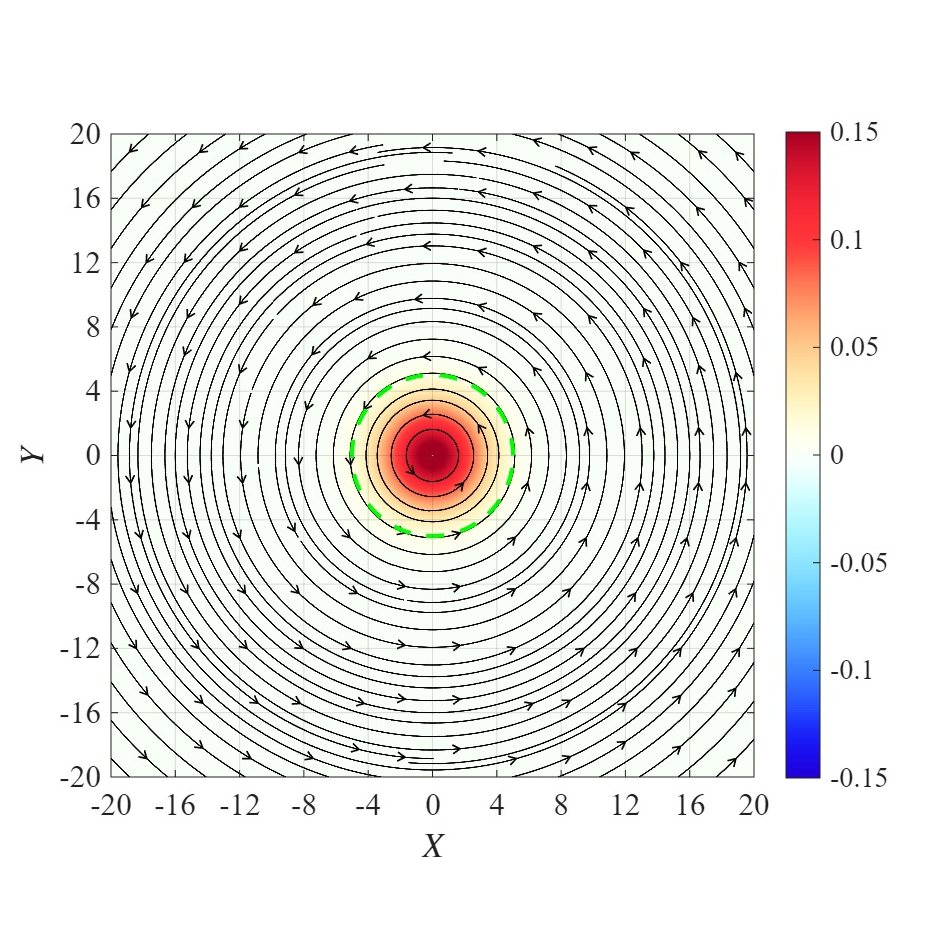}
			\label{Phi_omega}
		\end{minipage}%
	}%
	\subfigure[$\Phi_{B}$]{
		\begin{minipage}[t]{0.5\linewidth}
			\centering
			\includegraphics[width=1.0\columnwidth,trim={0cm 1.3cm 0cm 1.5cm},clip]{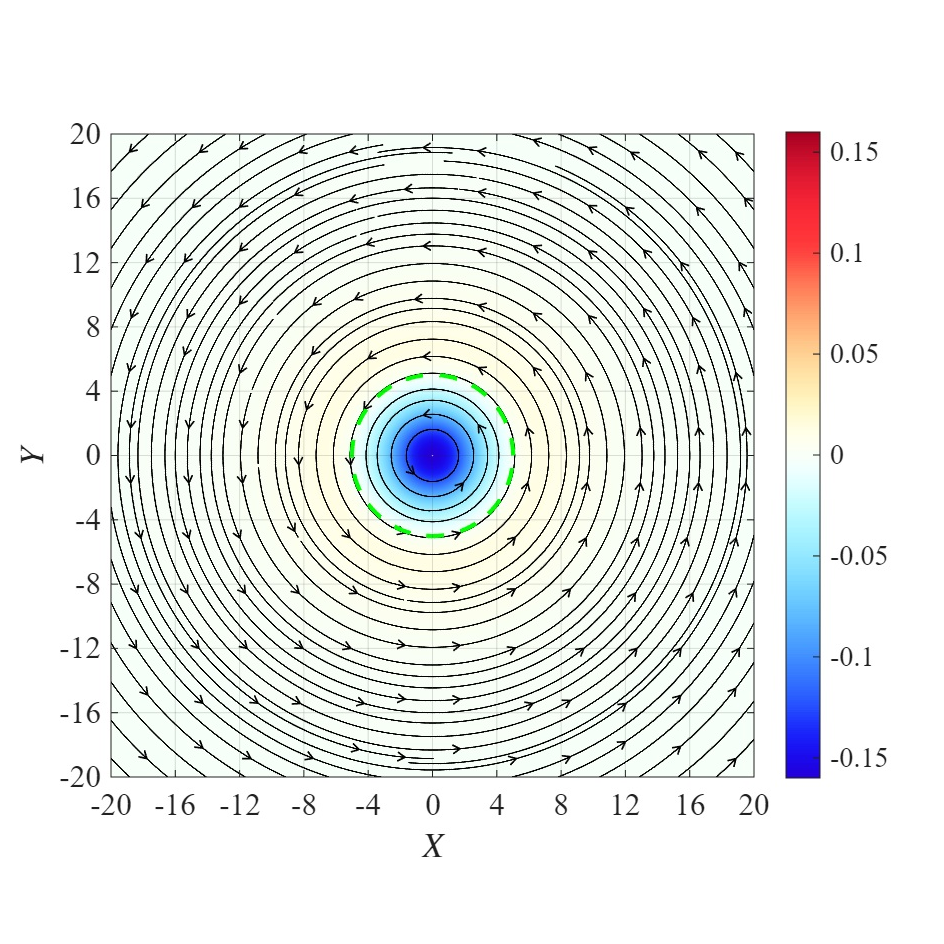}
			\label{Phi_B}
		\end{minipage}%
	}%
	
	\subfigure[$\Phi$]{
		\begin{minipage}[t]{0.5\linewidth}
			\centering
			\includegraphics[width=1.0\columnwidth,trim={0cm 1.3cm 0cm 1.5cm},clip]{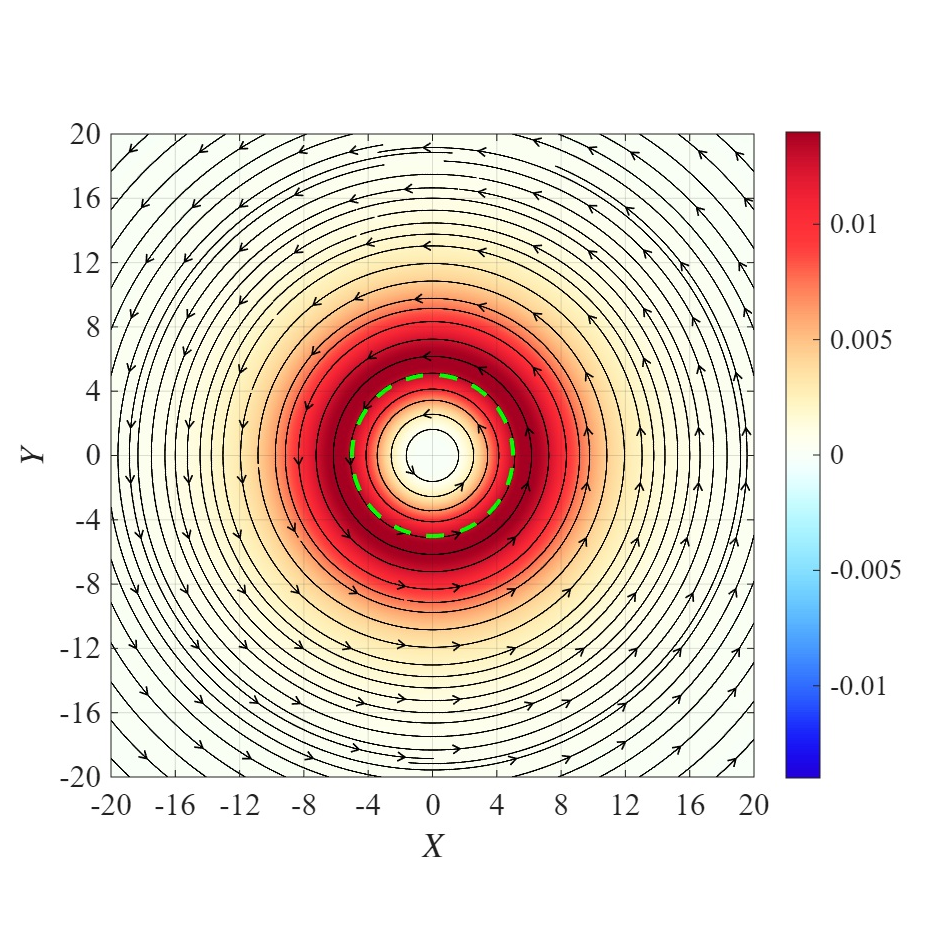}
			\label{Phi_total}
		\end{minipage}%
	}%
	\subfigure[$\mu\Delta$]{
		\begin{minipage}[t]{0.5\linewidth}
			\centering
			\includegraphics[width=1.0\columnwidth,trim={0cm 1.3cm 0cm 1.5cm},clip]{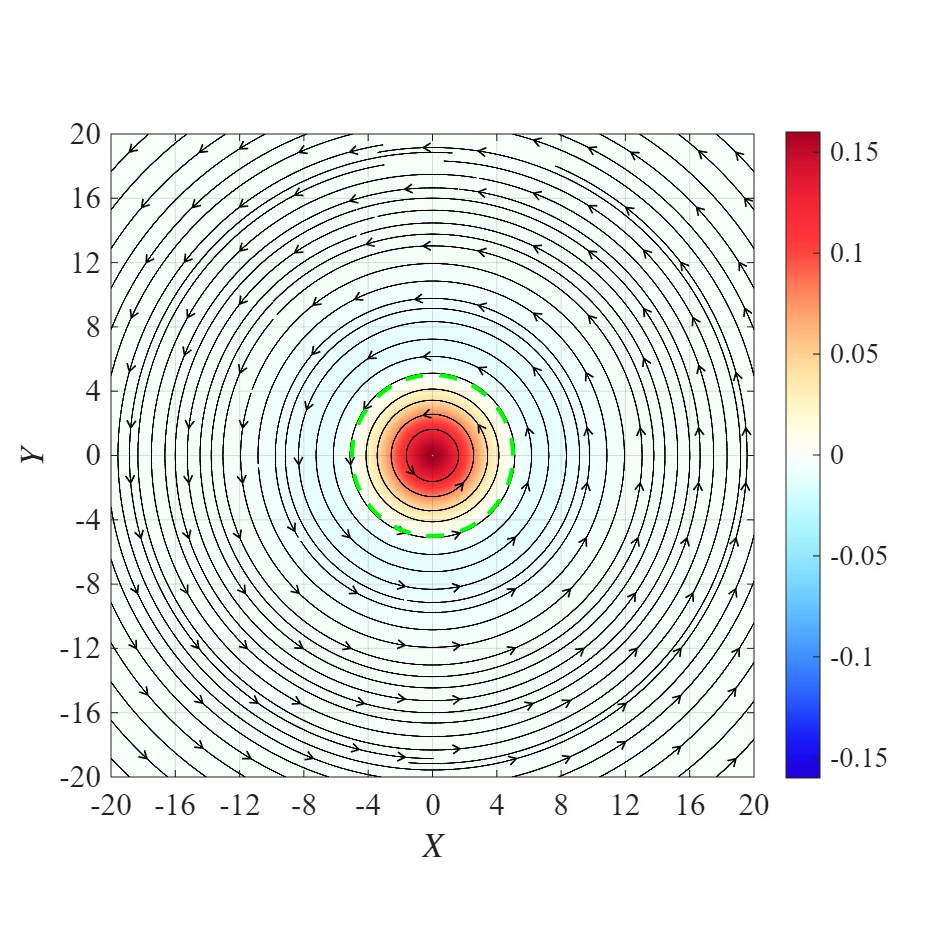}
			\label{muDelta}
		\end{minipage}%
	}%
	\caption{Instantaneous contour maps of (a) $\mu\omega^2$, (b) $\Phi_{B}$, (c) $\Phi$, and (d) $\mu\Delta$. In each subfigure, the green dashed line denotes the vortex--core radius $r_{c}=5.0128$, where $u_{\theta}$ attains its maximum and $\Delta=0$.}
	\label{visual1}
\end{figure}

\subsection{Velocity gradient tensor and characteristic vorticity modes}
For this analytical example, the VGT is expressed as
\begin{eqnarray}
\breve{\bm{A}}=\bm{A}=\dfrac{\partial u_\theta}{\partial r}\bm{e}_{r}\bm{e}_{\theta}-\dfrac{u_\theta}{r}\bm{e}_{\theta}\bm{e}_{r}\mapsto
\begin{bmatrix}
	0& \dfrac{\partial u_\theta}{\partial r} \\
	-\dfrac{u_\theta}{r} & 0
\end{bmatrix}.
\end{eqnarray}
The discriminant of $\breve{\bm{A}}$ is evaluated as
\begin{equation}\label{LO10}
	\Delta=4\lambda_{\rm ci}^2=4\dfrac{\partial u_\theta}{\partial r}\dfrac{u_\theta}{r}.
\end{equation}
Since $u_{\theta}/r>0$, the sign of $\Delta$ is the same as $\partial_{r}u_{\theta}$. The vorticity operators in~\eqref{vorticity_operators} are given by
\begin{equation}\label{LO11}
	\bm{\Psi}_R \mapsto
	\begin{bmatrix}
		2\dfrac{\partial u_\theta}{\partial r} & 0 \\
		0 & 2\dfrac{u_\theta}{r} 
	\end{bmatrix}, \qquad
	\bm{\Gamma}_S \mapsto
	\begin{bmatrix}
		-\left(\dfrac{\partial u_\theta}{\partial r}-\dfrac{u_\theta}{r}\right) & 0 \\
		0 & \left(\dfrac{\partial u_\theta}{\partial r}-\dfrac{u_\theta}{r}\right)
	\end{bmatrix}.
\end{equation}
Therefore, the four Schur frames are determined from their eigenvectors as
\begin{subequations}
	\begin{align}
		\left(\bm{e}_{1(1)}^{+},\bm{e}_{2(1)}^{+},\bm{e}_{3}\right) &= \left(\bm{e}_{\theta},-\bm{e}_{r},\bm{e}_{z}\right), &\left(\bm{e}_{1(2)}^{+},\bm{e}_{2(2)}^{+},\bm{e}_{3}\right) &= \left(-\bm{e}_{\theta},\bm{e}_{r},\bm{e}_{z}\right), \\
		\left(\bm{e}_{1(1)}^{-},\bm{e}_{2(1)}^{-},\bm{e}_{3}\right) &= \left(\bm{e}_{r},\bm{e}_{\theta},\bm{e}_{z}\right), &\left(\bm{e}_{1(2)}^{-},\bm{e}_{2(2)}^{-},\bm{e}_{3}\right) &= \left(-\bm{e}_{r},-\bm{e}_{\theta},\bm{e}_{z}\right).
	\end{align}
\end{subequations}
The corresponding IVDs are given by
\begin{itemize}
	\item \textbf{Case A.} Under the Schur frame $(\bm{e}_{1(\sigma)}^{+},\bm{e}_{2(\sigma)}^{+},\bm{e}_{3})$ where $\sigma\in\left\{1,2\right\}$, the IVD-I reads
\begin{subequations}
	\begin{gather}
		\bm{\omega}=\bm{R}_{N}^{+}+\bm{S}_{N}^{+}, \\
		\bm{R}_{N}^{+}=2\psi^{+}\bm{e}_{3}=2\frac{\partial u_{\theta}}{\partial r}\bm{e}_{3},~\bm{S}_{N}^{+}=\gamma^{+}\bm{e}_{3}=\left(\frac{u_{\theta}}{r} - \frac{\partial u_{\theta}}{\partial r}\right)\bm{e}_{3}.
	\end{gather}
\end{subequations}
	\item \textbf{Case B.} Under the Schur frame $(\bm{e}_{1(\sigma)}^{-},\bm{e}_{2(\sigma)}^{-},\bm{e}_{3})$ where $\sigma\in\left\{1,2\right\}$, the IVD-II reads
\begin{subequations}
	\begin{gather}
		\bm{\omega}=\bm{R}_{N}^{-}+\bm{S}_{N}^{-}, \\
		\bm{R}_{N}^{-}=2\psi^{-}\bm{e}_{3}=2\frac{u_{\theta}}{ r}\bm{e}_{3},~\bm{S}_{N}^{-}=\gamma^{-}\bm{e}_{3}=\left(\frac{\partial u_{\theta}}{\partial r}-\frac{u_{\theta}}{r}\right)\bm{e}_{3}.
	\end{gather}
\end{subequations}
\end{itemize}
In addition, $\chi=\lambda_{r}=0$ holds for this flow. The spatial distributions of the IVD-I and IVD-II vorticity modes are shown in figure~\ref{vorticity_modes_Lamb_Oseen}. It can be observed that the rigid-rotation modes ($\bm{R}_{N}^{+}$ and $\bm{R}_{N}^{-}$) are concentrated primarily within a disc-shaped region near the origin, whereas the spin modes ($\bm{S}_{N}^{+}$ and $\bm{S}_{N}^{-}$) exhibit an annular distribution. $\bm{R}_{N}^{-}$ exhibits a broader Gaussian distribution than $\bm{R}_{N}^{+}$.

\subsection{Analysis of the viscous dissipation rate}
\begin{figure}[t]
	\centering
	\includegraphics[width=1.0\columnwidth,trim={2cm 3.2cm 2cm 3.2cm},clip]{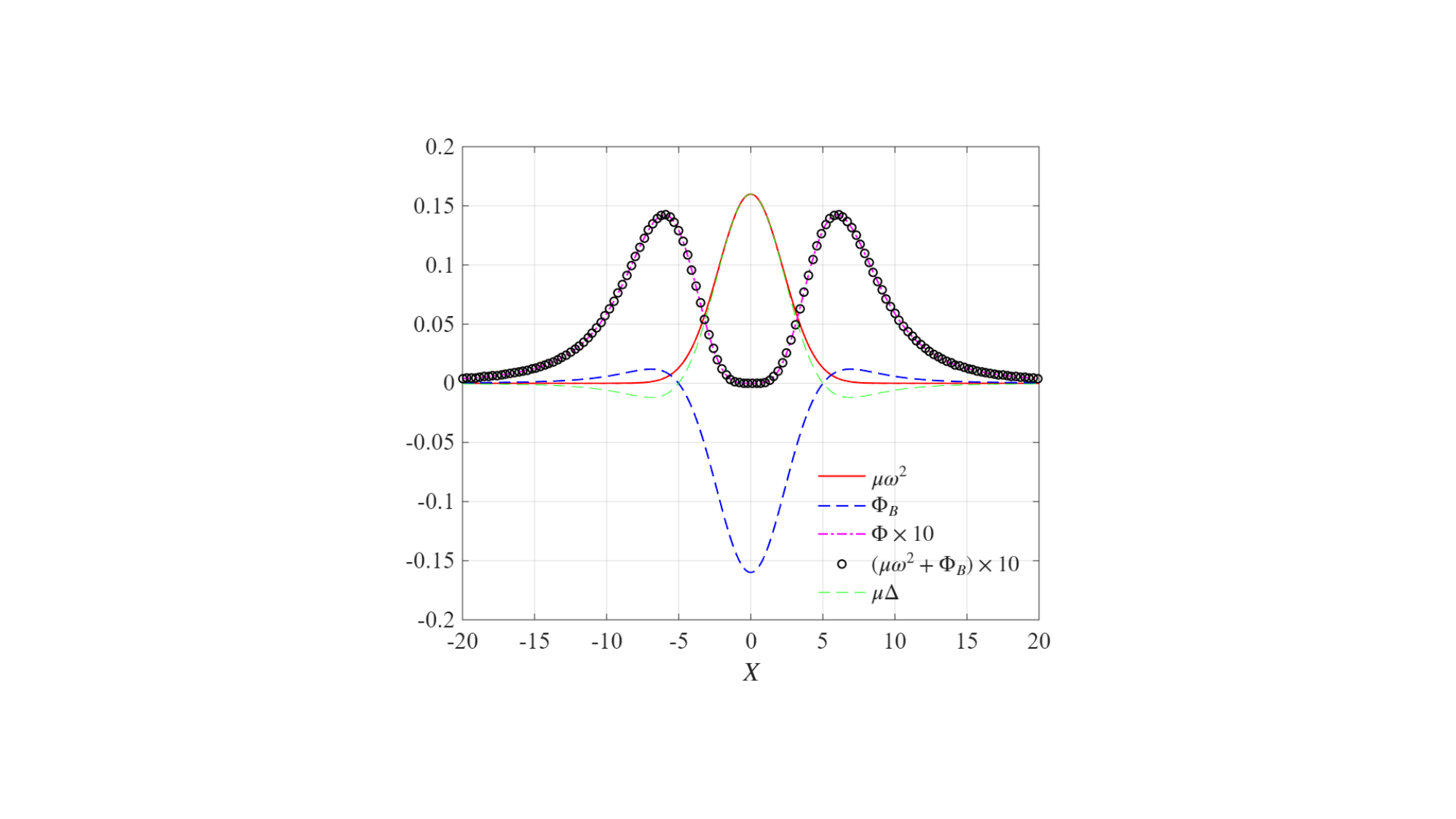}
	\caption{Comparison of the radial profiles for the terms appearing in the decompositions of the viscous dissipation rate. The azimuthal velocity component $u_{\theta}$ reaches its maximum at the vortex-core radius $r_{c}=5.0128$, where $\Delta=0$.}
	\label{dissipation_profiles_comparison}
\end{figure}
By~\eqref{xx1},~\eqref{xx6} and~\eqref{xx5}, the individual terms in Wu's triple decomposition~\eqref{Wu_formula}  are evaluated as
\begin{subequations}
	\begin{align}
		\mu\omega^2 &= \mu\lVert\bm{S}_{N}^{\pm}\rVert^{2}+\mu\Delta=\mu\left(\frac{\partial u_{\theta}}{\partial r}+\frac{u_{\theta}}{r}\right)^2, \\
		\mu\vartheta^2 &= 0,\\
		\Phi_{B}&=-\mu\Delta=-4\mu\frac{\partial u_\theta}{\partial r}\frac{u_\theta}{r}.
	\end{align}
\end{subequations}
The sum of these three constituents gives the total dissipation rate in~\eqref{final_expression}:
\begin{eqnarray}\label{Phi611}
\Phi=(\mu\lVert\bm{S}_{N}^{\pm}\rVert^{2}{+\mu\Delta}){-\mu\Delta}=\mu\lVert\bm{S}_{N}^{\pm}\rVert^{2}=\mu\left(\frac{\partial u_{\theta}}{\partial r}-\frac{u_{\theta}}{r}\right)^2.
\end{eqnarray}
Clearly, the nonphysical effects in the terms $\pm\mu\Delta$ arising from rigid rotation cancel out exactly, so that $\Phi$ is determined solely by pure shear and the dynamic viscosity. In the visualizations, we set $\rho=1$, $\Gamma=1$, $\nu=0.01$, and $t=500$, consistent with the parameters used in~\citet{Chu2025}. The normalized contour maps are shown for the four dissipation terms, including $\mu\omega^2$ (figure~\ref{Phi_omega}), $\Phi_{B}$ (figure~\ref{Phi_B}), $\Phi$ (figure~\ref{Phi_total}), and $\mu\Delta$ (figure~\ref{muDelta}). Their radial profiles are quantitatively compared in figure~\ref{dissipation_profiles_comparison}. It is observed that the vortical constituent $\mu\omega^2$ is mainly concentrated within the vortex core region and decays with the increasing radial distance. The peak amplitudes of $\mu\omega^2$ and $\Phi_{B}$ are comparable within the vortex core despite the opposite signs. They cancel each other, yielding a very small dissipation rate near the center of the vortex core. Outside the vortex core, it remains pure shear that makes the full contribution to $\Phi$ based on~\eqref{final_expression} and~\eqref{Phi611}. Notably, according to Wu's triple decomposition~\eqref{Wu_formula} and figure~\ref{dissipation_profiles_comparison}, $\Phi$ is mainly contributed by $\Phi_{B}$ outside the vortex core, whereas based on~\eqref{xx1} the pure shear dissipation rate should originate from $\mu\omega^2$ rather than $\Phi_{B}$. This apparent contradiction is interpreted as follows: near the positive peaks of $\Phi_{B}$ or $\Phi$, using~\eqref{xx1}, $\mu\omega^2\approx 0$ implies $\mu\lVert\bm{S}_{N}^{\pm}\rVert^{2}\approx-\mu\Delta$. Consequently, $\Phi_{B}=-\mu\Delta\approx\mu\lVert\bm{S}_{N}^{\pm}\rVert^{2}=\Phi$ holds due to~\eqref{xx5} and~\eqref{final_expression}; the total dissipation rate $\Phi$ is predominantly localized outside the vortex core, exhibiting an annular shear band.
It is noted that both the peak magnitudes of $\mu\omega^2$ and $\Phi_{B}$ within the vortex core are approximately one order of magnitude larger than those of $\Phi$ and $\Phi_{B}$ outside the vortex core, due to the inclusion of nonphysical dissipation arising from rigid rotation. The terms $\mu\omega^2$ and $\Phi_{B}$ thus cannot be interpreted as two distinct dissipation mechanisms.
These characteristics are similar to those observed in the Moffatt-Kida-Ohkitani (MKO) vortex solution, where ``the region of large dissipation does not overlap the region of large enstrophy; the dissipation rate is maximal at a distance from the vortex axis at which the enstrophy has fallen to only 2.8\% of its maximum value''~\citep{Moffatt1994}. As $Re\rightarrow+\infty$ and $r_{c}\rightarrow{0}$, the asymptotic structure of the pair $(\mu\omega^2,\Phi_{B})$ is described as a singular spaghetti enclosed by a singular macaroni having the same fractal dimension approaching 1~\citep{WuJZ1999}.

\section{Lid-driven cavity flow with an internal square obstacle}\label{cavity_flow}
\subsection{A brief introduction to the numerical approach}\label{Numerical approach}
The direct numerical simulation is conducted by the lattice Boltzmann model (LBM) with the Bhatnagar--Gross--Krook (BGK) collision operator where the spatiotemporal evolution of the fluid system is governed by the lattice Boltzmann equation (LBE)~\citep{Chen1998lattice}
\begin{equation}
f_\alpha(\bm{x} + \bm{e}_\alpha \Delta t, t + \Delta t) - f_\alpha(\bm{x}, t) = \frac{1}{\tau_L} \left( f_\alpha^{\text{eq}}(\bm{x}, t)-f_\alpha(\bm{x}, t)\right),
\end{equation}
where $f_{\alpha}(\bm{x},t)\equiv f(\bm{x},\bm{e}_{\alpha},t)$ denotes the $\alpha$-th discrete particle distribution function at spatial position $\bm{x}$ and time $t$. The subscript $\alpha\in\left\{0,1,\cdots,8\right\}$ indexes the $\alpha$-th particle velocity $\bm{e}_{\alpha}$ in the D2Q9 particle velocity model, where the weighting factors are given by $W_{0}=4/9$, $W_{1-4}=1/9$, and $W_{5-8}=1/36$~\citep{Qian1992lattice}. The time step is denoted by $\Delta t$. The dimensionless relaxation time is  $\tau_{L}\equiv\tau/\Delta t+1/2$, where the physical relaxation time $\tau$ is related to the kinematic viscosity through $\nu=c_{s}^{2}\tau$, with $c_{s}\equiv\sqrt{RT}$ representing the lattice speed of sound, $R$ the gas constant, and $T$ the temperature. 

The incompressible LBM proposed by~\citet{HeLuo1997} is adopted for the present numerical simulation in which the density is partitioned as $\rho=\rho_{0}+\delta\rho$, with $\rho_{0}$ representing the constant fluid density, and $\delta\rho=\mathscr{O}(Ma^2)$ denoting the density fluctuation at the low-Mach-number limit. The Mach number is defined as $Ma\equiv\lVert\bm{u}\rVert/c_{s}$. Substituting this decomposition into the second-order Taylor-series expansion of the Gaussian-type Maxwell--Boltzmann equilibrium distribution function in terms of \(\bm{u}\) (or equivalently, its Hermite expansion), and neglecting those terms proportional to \(\delta\rho Ma\) and \(\delta\rho Ma^2\), which are of order \(\mathscr{O}(Ma^3)\) or higher, we obtain
\begin{equation}
f_\alpha^{\text{eq}} = W_\alpha \left\{ \delta\rho + \rho_0 \left[ \frac{\bm{e}_\alpha \cdot \bm{u}}{c_s^2} + \frac{(\bm{e}_\alpha \cdot \bm{u})^2}{2c_s^4} - \frac{\bm{u}^2}{2c_s^2} \right] \right\}.
\end{equation}
The density fluctuation and the momentum can be obtained by taking the zeroth- and first-order particle velocity moments of $f_{\alpha}$: 
\begin{equation}
\delta\rho = \sum_{\alpha=0}^{8} f_\alpha, \qquad \rho_0 \bm{u} = \sum_{\alpha=0}^{8} \bm{e}_\alpha f_\alpha.
\end{equation}
After performing the Chapman-Enskog expansion with respect to a small parameter $\varepsilon\equiv\Delta{t}/t_{0}$ ($t_{0}$ is a reference time), the NS equations with the constant density $\rho_{0}$ are obtained as
\begin{subequations}
	\begin{gather}
		\bm{\nabla} \bm{\cdot} \boldsymbol{u} = \mathcal{O}(Ma^2), \label{eq:continuity} \\
		\frac{\partial \boldsymbol{u}}{\partial t} + \boldsymbol{u} \bm{\cdot} \bm{\nabla} \boldsymbol{u} = -\frac{1}{\rho_0} \bm{\nabla} p + \nu \nabla^2 \boldsymbol{u} + \bm{\mathcal{O}}(Ma^3), \label{eq:momentum}
	\end{gather}
\end{subequations}
where the hydrodynamic pressure is given by $p=c_{s}^{2}\delta\rho$. It is seen that the continuity equation holds to \(\mathcal{O}(Ma^2)\) while the momentum equation is accurate to the order of \(\bm{\mathcal{O}}(Ma^3)\). The viscous stress tensor is written as $\bm{T}_{vis}\equiv 2\mu\bm{D}+\bm{\mathcal{O}}(Ma^3)$, where $\bm{D}$ is the strain-rate tensor. The on-wall bounce back scheme is applied to all cavity walls and the four obstacle surfaces, which reads
\begin{equation}
f_{\bar{\alpha}}(\boldsymbol{x}_b, t) = f_{\alpha}(\boldsymbol{x}_b, t) - 2\rho_0 w_{\alpha} \frac{\boldsymbol{e}_{\alpha} \cdot \boldsymbol{u}_w}{c_s^2}.
\end{equation}
Here, $\bm{u}_{w}$ denotes the wall velocity prescribed by the velocity adherence boundary condition. The subscripts, $\alpha$ and $\overline{\alpha}$, denote the incident and outgoing discrete particle velocity directions, respectively.
\begin{figure}[t]
	\centering 
	\includegraphics[width=1.0\columnwidth,trim={2cm 4cm 2cm 2.0cm},clip]{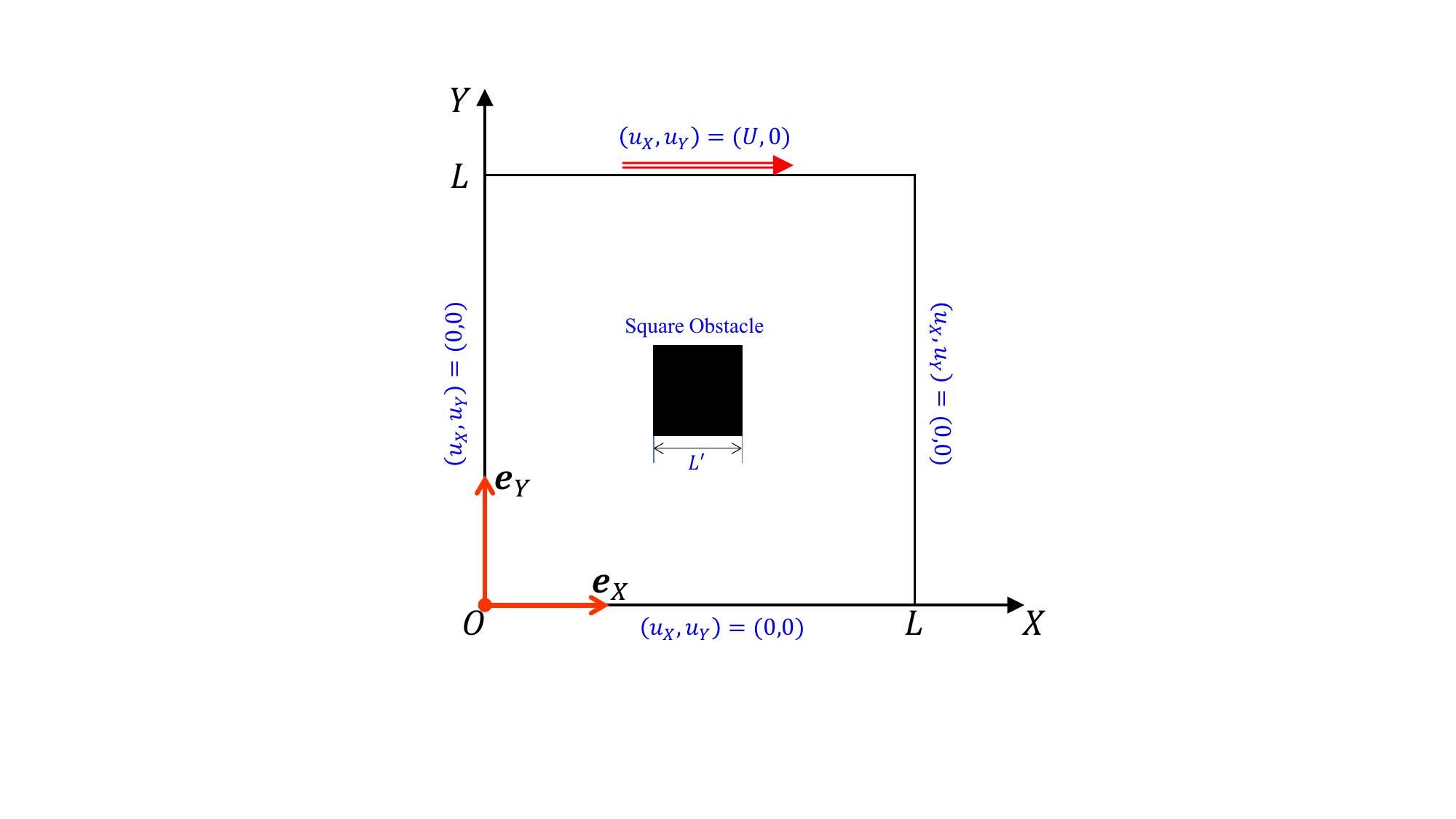}
	\caption{Schematic of the lid-driven cavity flow with a stationary internal square obstacle. The side lengths of the cavity and the obstacle are $L$ and $L^{\prime}$, respectively. The top lid translates horizontally at a constant speed $U$ whereas the other three walls remain stationary.} 
	\label{figure_square_obstacle}
\end{figure}
\begin{figure}[h!]
	\centering
	\subfigure[$\omega_{z}$]{
		\begin{minipage}[t]{0.5\linewidth}
			\centering
			\includegraphics[width=1.0\columnwidth,trim={0cm 1.3cm 0cm 1.5cm},clip]{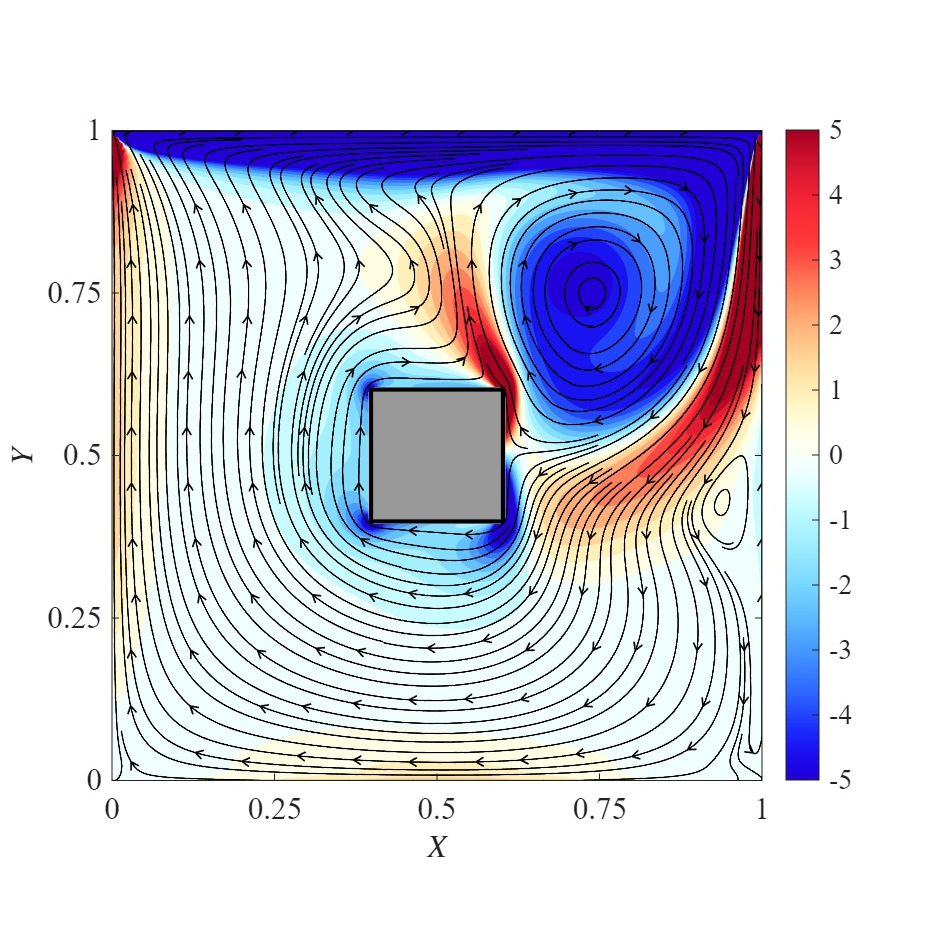}
			\label{omegaz_cavity}
		\end{minipage}%
	}%
	
	\subfigure[$\bm{R}_{N}^{+}\bm{\cdot}\bm{e}_{z}$]{
		\begin{minipage}[t]{0.5\linewidth}
			\centering
			\includegraphics[width=1.0\columnwidth,trim={0cm 1.3cm 0cm 1.5cm},clip]{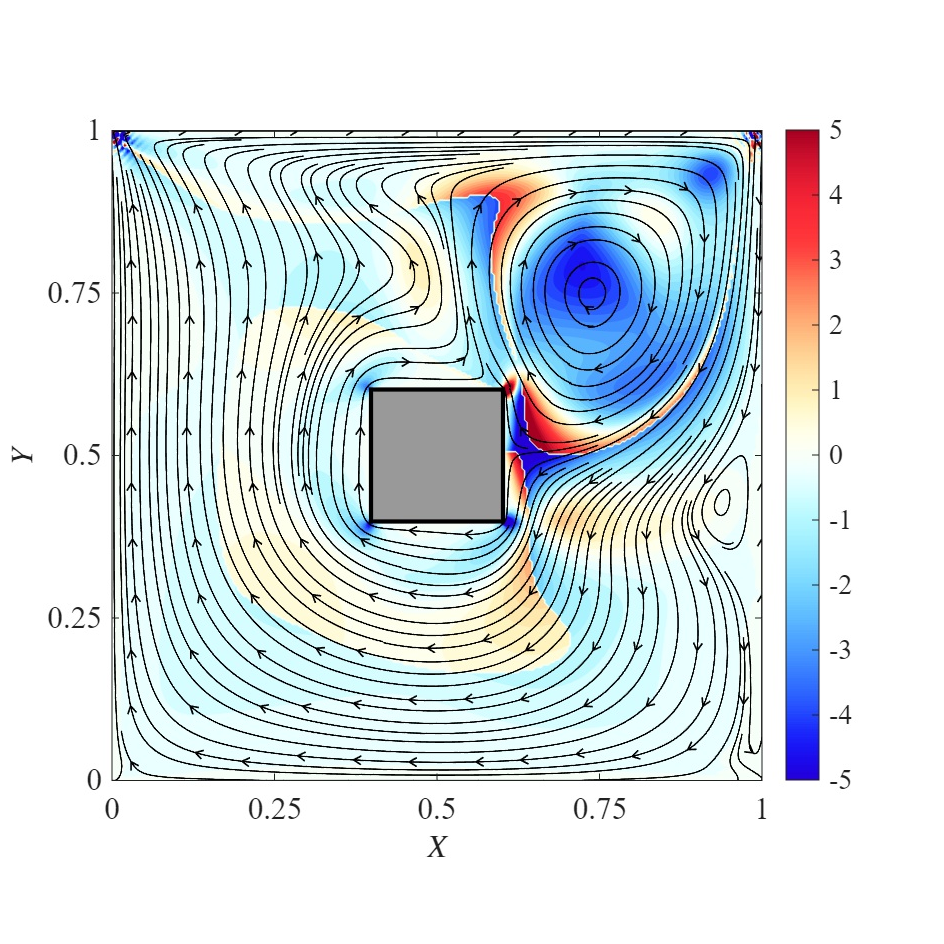}
			\label{RNplus_cavity}
		\end{minipage}%
	}%
	\subfigure[$\bm{S}_{N}^{+}\bm{\cdot}\bm{e}_{z}$]{
		\begin{minipage}[t]{0.5\linewidth}
			\centering
			\includegraphics[width=1.0\columnwidth,trim={0cm 1.3cm 0cm 1.5cm},clip]{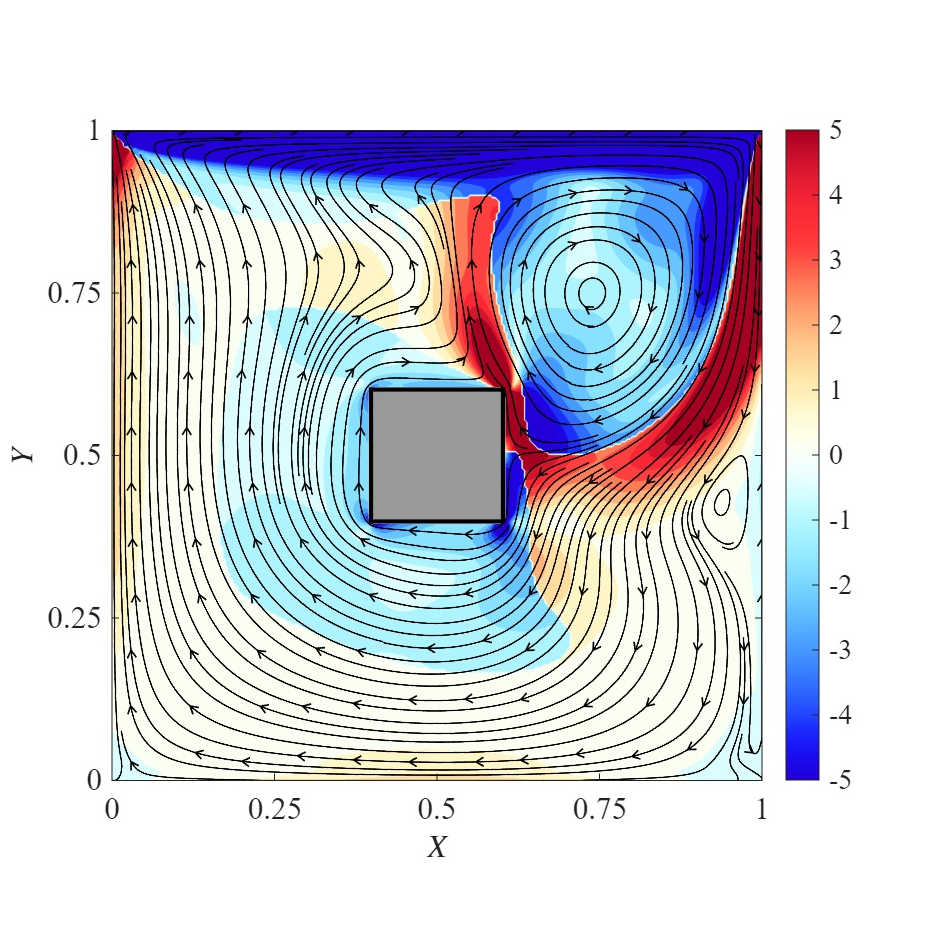}
			\label{SNplus_cavity}
		\end{minipage}%
	}%
	
	\subfigure[$\bm{R}_{N}^{+}\bm{\cdot}\bm{e}_{z}~(\Delta>0)$]{
		\begin{minipage}[t]{0.5\linewidth}
			\centering
			\includegraphics[width=1.0\columnwidth,trim={0cm 1.3cm 0cm 1.5cm},clip]{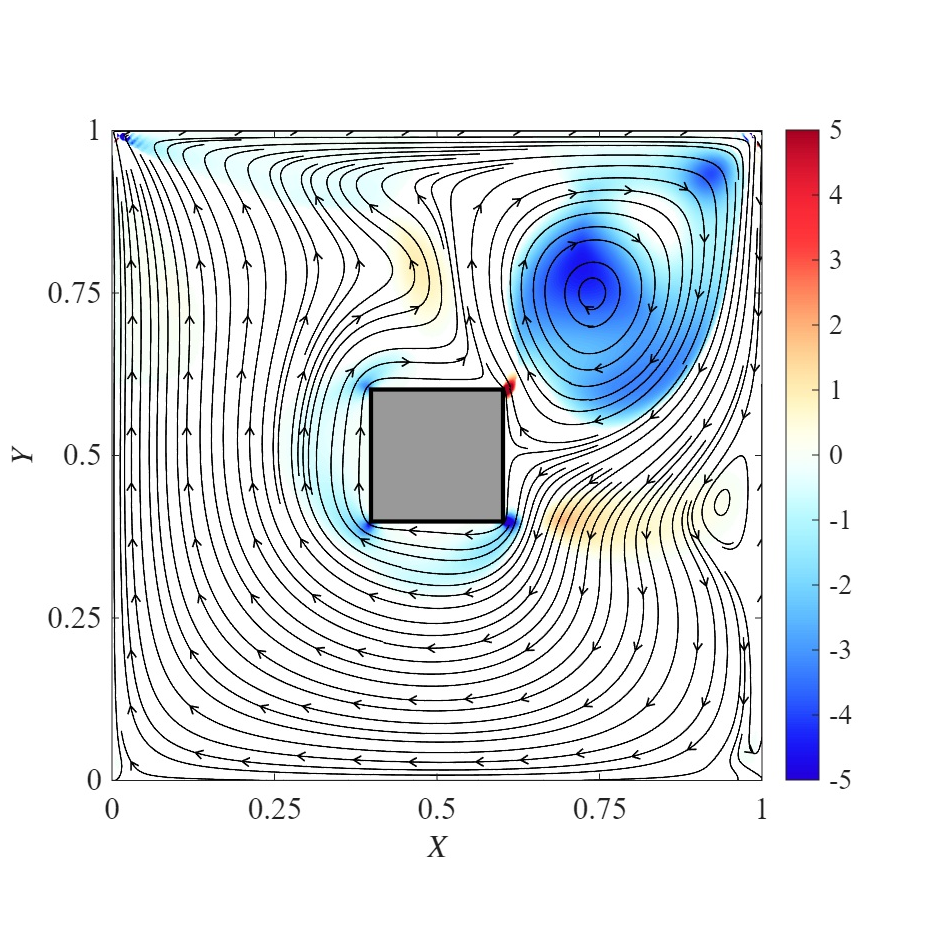}
			\label{RNplus_cavity_positive_Delta}
		\end{minipage}%
	}%
	\subfigure[$\bm{S}_{N}^{+}\bm{\cdot}\bm{e}_{z}~(\Delta>0)$]{
		\begin{minipage}[t]{0.5\linewidth}
			\centering
			\includegraphics[width=1.0\columnwidth,trim={0cm 1.3cm 0cm 1.5cm},clip]{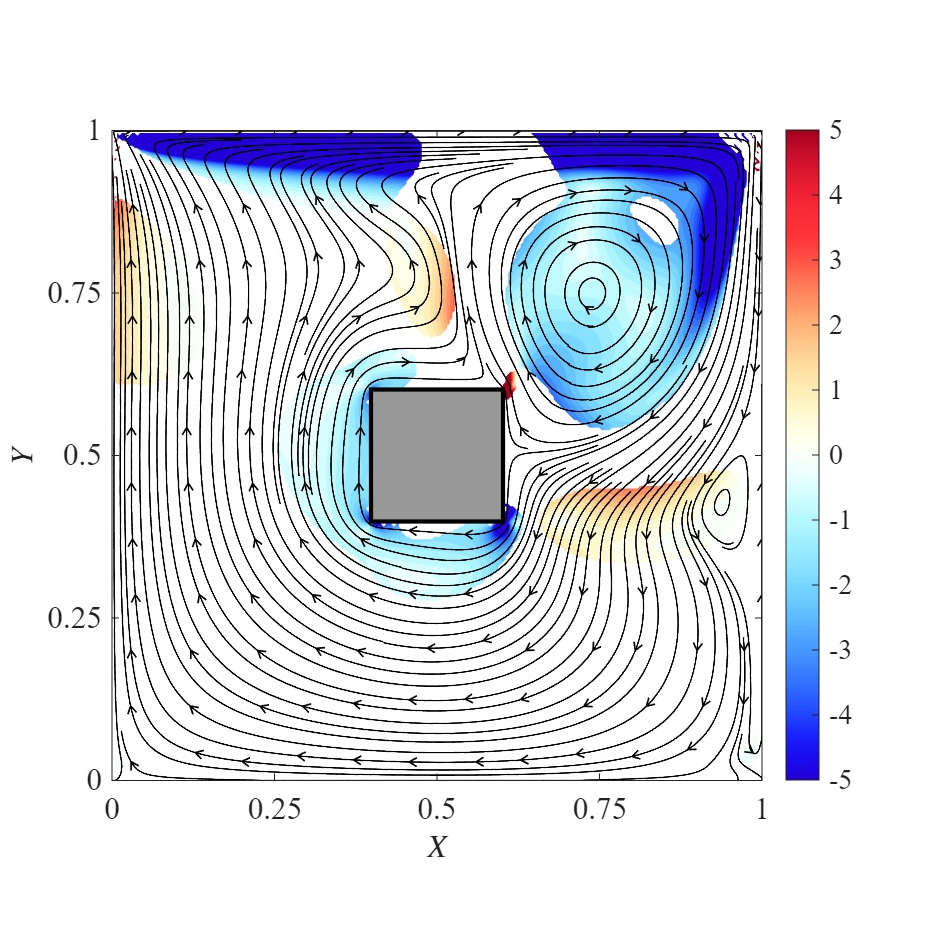}
			\label{SNplus_cavity_positive_Delta}
		\end{minipage}%
	}%
	\caption{Instantaneous contour maps of (a) $\omega_{z}$, (b) $\bm{R}_{N}^{+}\bm{\cdot}\bm{e}_{z}$, (c) $\bm{S}_{N}^{+}\bm{\cdot}\bm{e}_{z}$, (d) $\bm{R}_{N}^{+}\bm{\cdot}\bm{e}_{z}~(\Delta>0)$, and (e) $\bm{S}_{N}^{+}\bm{\cdot}\bm{e}_{z}~(\Delta>0)$ for the lid-driven cavity flow with an internal square obstacle at the dimensionless time $t^*=4.688$.}
	\label{visual4}
\end{figure}
\begin{figure}[htbp]
	\centering
	\subfigure[$\bm{R}_{N}^{-}\bm{\cdot}\bm{e}_{z}$]{
		\begin{minipage}[t]{0.5\linewidth}
			\centering
			\includegraphics[width=1.0\columnwidth,trim={0cm 1.3cm 0cm 1.5cm},clip]{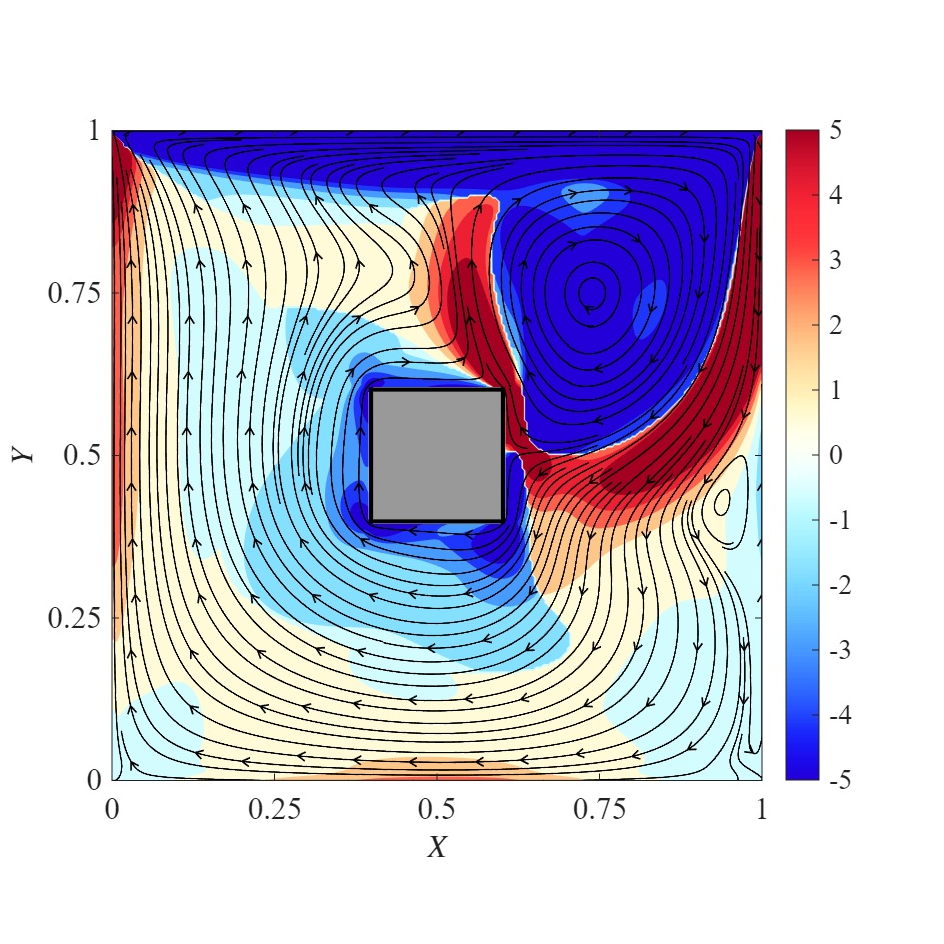}
			\label{RNminus_cavity}
		\end{minipage}%
	}%
	\subfigure[$\bm{S}_{N}^{-}\bm{\cdot}\bm{e}_{z}$]{
		\begin{minipage}[t]{0.5\linewidth}
			\centering
			\includegraphics[width=1.0\columnwidth,trim={0cm 1.3cm 0cm 1.5cm},clip]{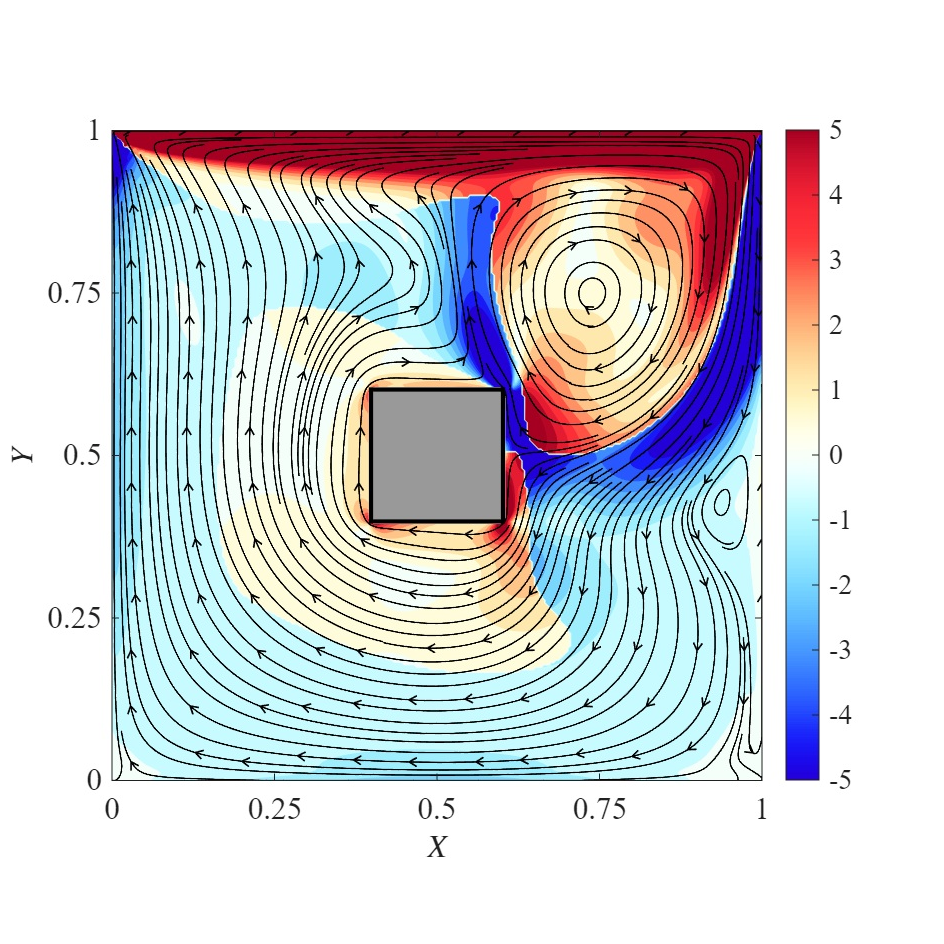}
			\label{SNminus_cavity}
		\end{minipage}%
	}%
	
	\subfigure[$\bm{R}_{N}^{-}\bm{\cdot}\bm{e}_{z}~(\Delta>0)$]{
		\begin{minipage}[t]{0.5\linewidth}
			\centering
			\includegraphics[width=1.0\columnwidth,trim={0cm 1.3cm 0cm 1.5cm},clip]{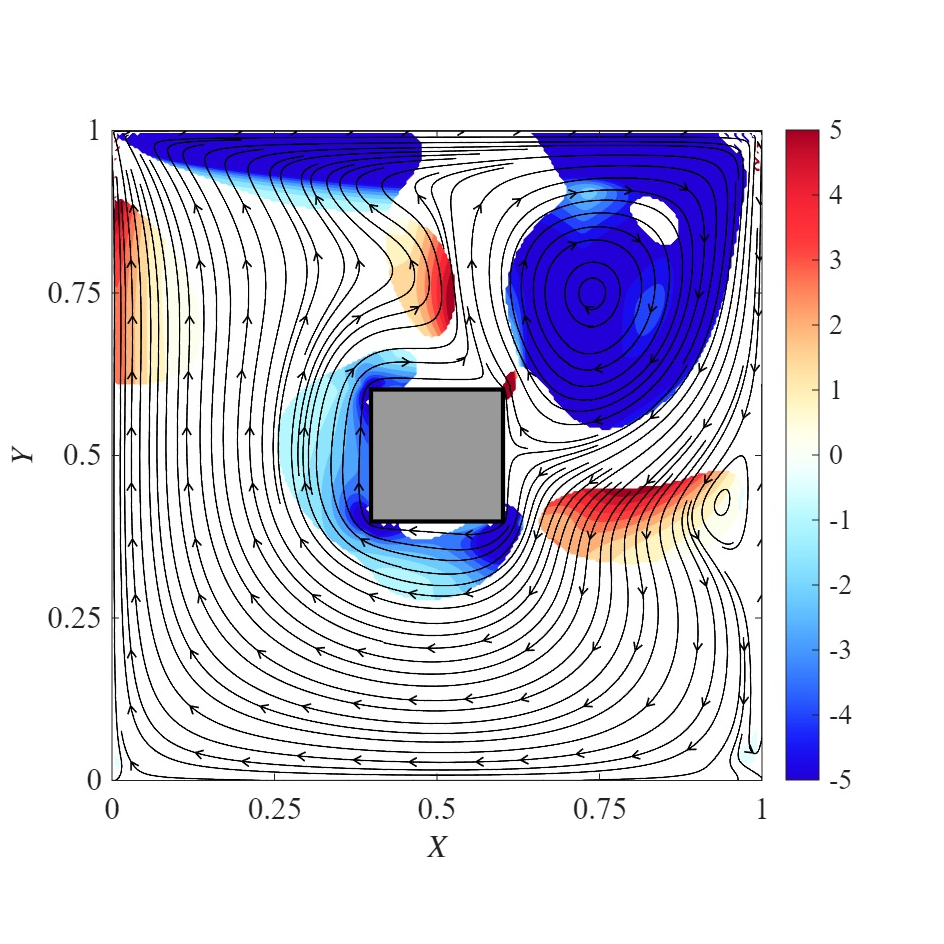}
			\label{RNminus_cavity_positive_Delta}
		\end{minipage}%
	}%
	\subfigure[$\bm{S}_{N}^{-}\bm{\cdot}\bm{e}_{z}~(\Delta>0)$]{
		\begin{minipage}[t]{0.5\linewidth}
			\centering
			\includegraphics[width=1.0\columnwidth,trim={0cm 1.3cm 0cm 1.5cm},clip]{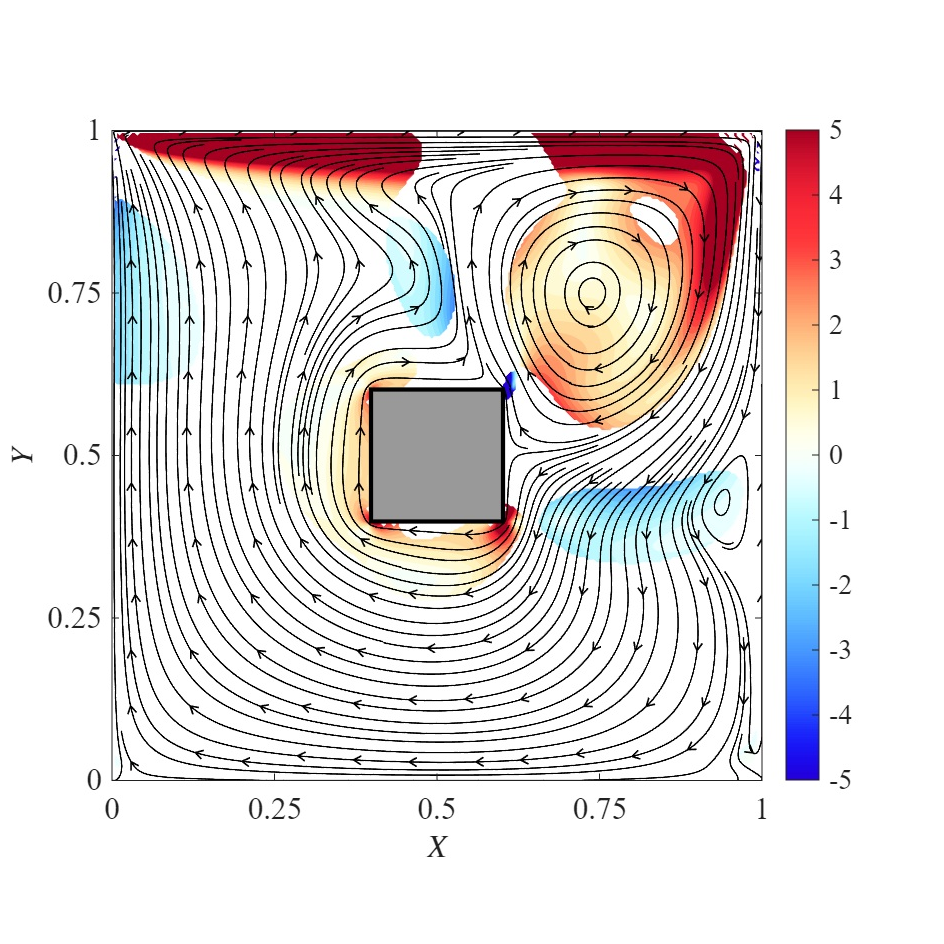}
			\label{SNminus_cavity_positive_Delta}
		\end{minipage}%
	}%
	\caption{Instantaneous contour maps of (a) $\bm{R}_{N}^{-}\bm{\cdot}\bm{e}_{z}$, (b) $\bm{S}_{N}^{-}\bm{\cdot}\bm{e}_{z}$, (c) $\bm{R}_{N}^{-}\bm{\cdot}\bm{e}_{z}~(\Delta>0)$, and (d) $\bm{S}_{N}^{-}\bm{\cdot}\bm{e}_{z}~(\Delta>0)$ for the lid-driven cavity flow with an internal square obstacle at the dimensionless time $t^*=4.688$.}
	\label{visual_minus}
\end{figure}
\subsection{Results and analysis}
We apply the LBM approach described in~\S\ref{Numerical approach} to simulate a lid--driven square cavity flow with an internal square obstacle, as shown in figure~\ref{figure_square_obstacle}. The cavity is filled with an incompressible Newtonian fluid of constant density $\rho_{0}$. The Reynolds number, defined as $Re\equiv UL/\nu$ is set to 1000, where $U$ is the uniform speed of the top lid, and $L$ is the height of the square cavity. The other three walls are kept stationary in the present inertial frame of reference. No--slip boundary conditions are imposed on all cavity walls and on the obstacle surface. The reference time is selected as $L/U$. In the numerical calculation, we adopt the Cartesian coordinate system $(X,Y,Z)$ with the origin placed at the bottom-left corner of the square cavity. The obstacle side length $L^{\prime}$ is $0.203$ of the cavity height $L$. Using Prandtl's boundary layer theory, the boundary layer thickness is estimated as $\delta\sim LRe^{-1/2}\approx8\Delta{x}$, where $\Delta{x}$ denotes the uniform grid spacing and $L=256\Delta{x}$. Note that the Mach number $(Ma\equiv U/c_{s})$ and the Knudsen number $(Kn\equiv c_{s}\tau/L=Ma/Re)$ for this flow are $0.173$ and $1.73\times10^{-4}$, respectively, allowing the continuum-flow physics to be accurately captured by the NS equations with no--slip boundary conditions. Although lid--driven cavity flows with embedded obstacles of various shapes and configurations have been simulated for different purposes~\citep{Huang2020,Rajan2021,LiYang2022,TanH2023}, the decompositions of vorticity and viscous dissipation rate have not yet been explored in such problems.
\begin{figure}[t]
	\centering
	\subfigure[$\mu\omega^2$]{
		\begin{minipage}[t]{0.5\linewidth}
			\centering
			\includegraphics[width=1.0\columnwidth,trim={0cm 1.3cm 0cm 1.5cm},clip]{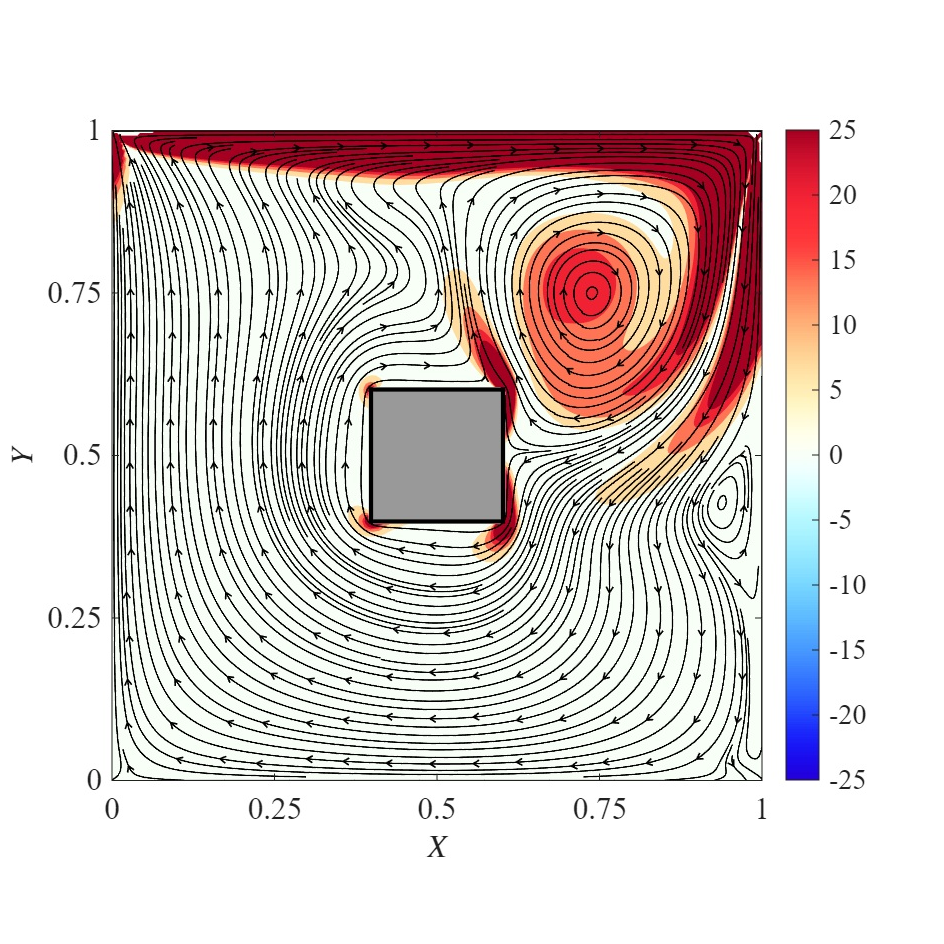}
			\label{Phi_omega_cavity}
		\end{minipage}%
	}%
	\subfigure[$\Phi_{B}$]{
		\begin{minipage}[t]{0.5\linewidth}
			\centering
			\includegraphics[width=1.0\columnwidth,trim={0cm 1.3cm 0cm 1.5cm},clip]{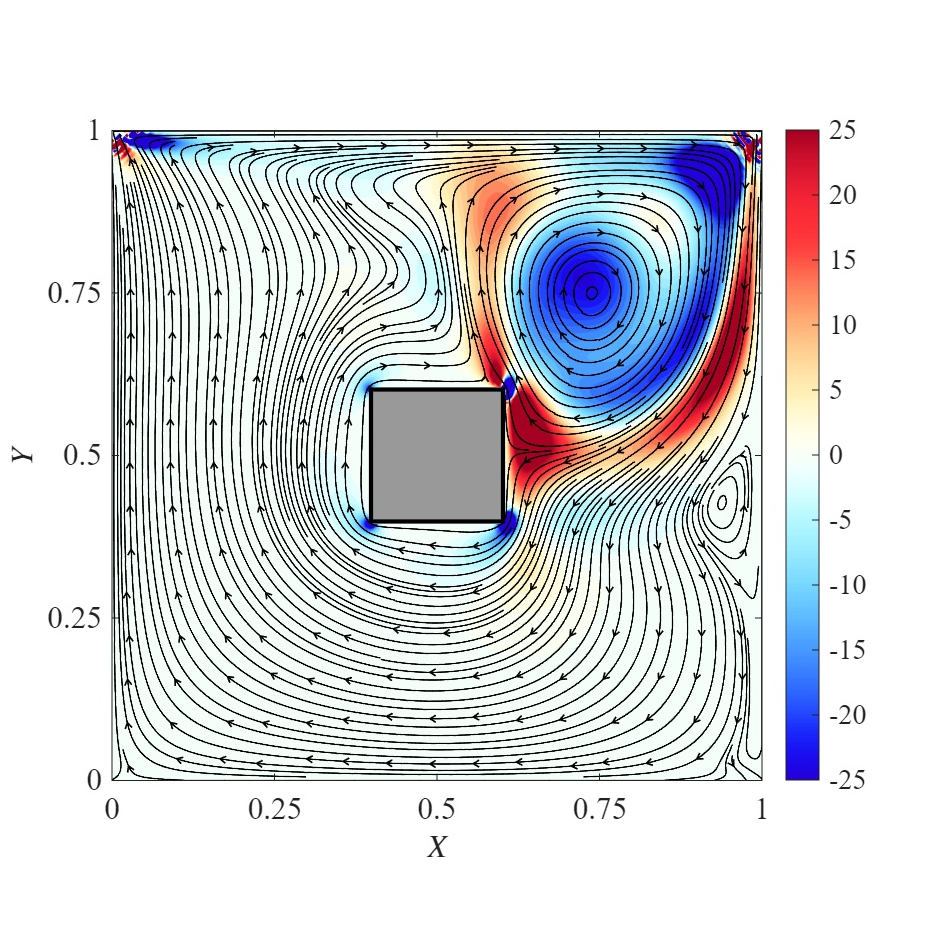}
			\label{Phi_B_cavity}
		\end{minipage}%
	}%
	
	\subfigure[$\Phi$]{
		\begin{minipage}[t]{0.5\linewidth}
			\centering
			\includegraphics[width=1.0\columnwidth,trim={0cm 1.3cm 0cm 1.5cm},clip]{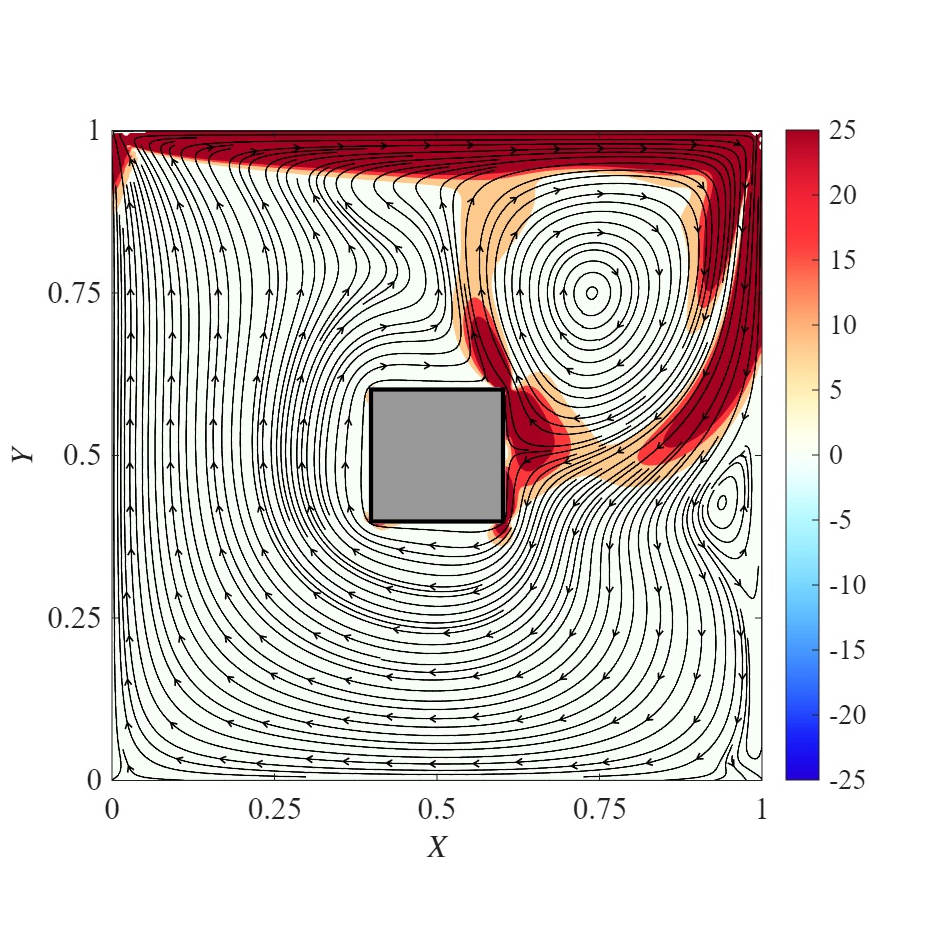}
			\label{Phi_S_cavity}
		\end{minipage}%
	}%
	\subfigure[$\mu\Delta$]{
		\begin{minipage}[t]{0.5\linewidth}
			\centering
			\includegraphics[width=1.0\columnwidth,trim={0cm 1.3cm 0cm 1.5cm},clip]{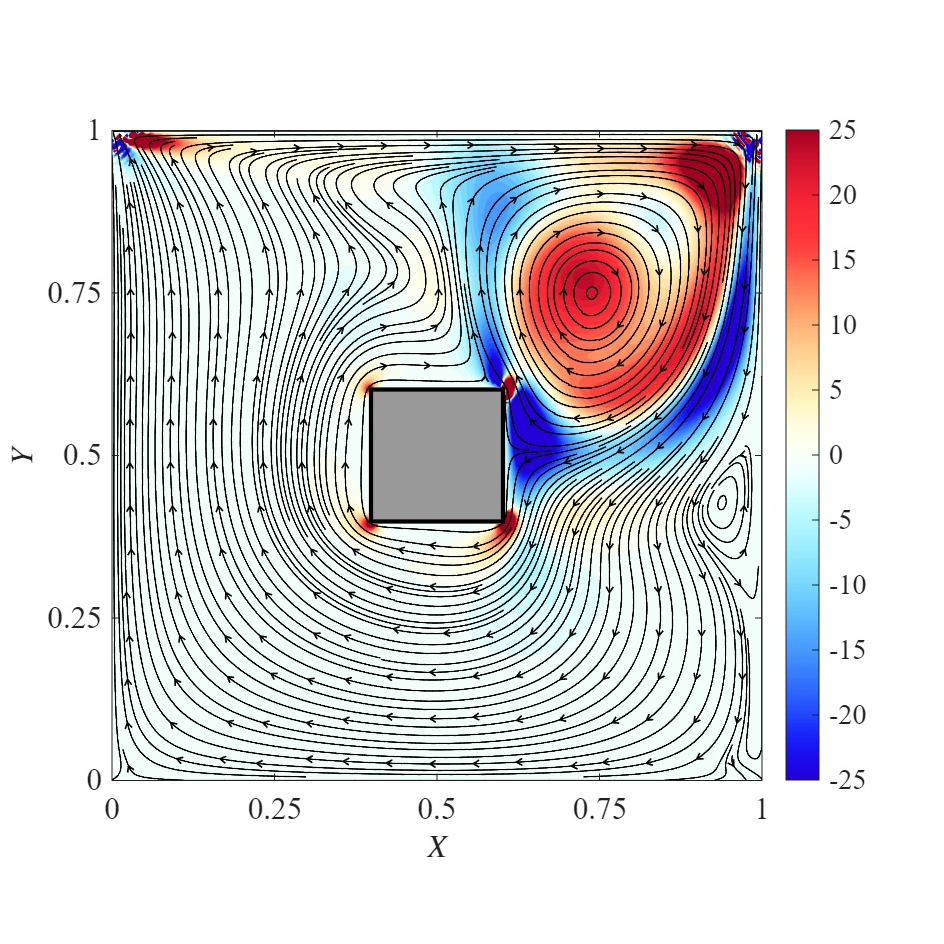}
			\label{Phi_B_Delta}
		\end{minipage}%
	}%
	\caption{Instantaneous contour maps of (a) $\mu\omega^2$, (b) $\Phi_{B}$, (c) $\Phi$, and (d) $\mu\Delta$ for the lid-driven cavity flow with internal square obstacle at the dimensionless time $t^*=4.688$.}
	\label{dissipation_rate1}
\end{figure}

Figure~\ref{omegaz_cavity} presents the normalized contour map of the vorticity $\omega_{z}$. The rightward translation of the cavity lid drives a large-amplitude, clockwise primary vortex of negative vorticity that dominates the cavity flow. The interaction between this primary vortex and the right cavity wall produces a strip region of strong positive vorticity adjacent to the wall. Upon impinging on the right face of the internal square obstacle, the primary vortex bifurcates into two stream branches. One branch travels upward around the obstacle's top--right corner, forming an intense shear layer. The other follows the solid boundary and circulates clockwise around the square, yielding three distinct regions of high--magnitude negative vorticity. Figures~\ref{RNplus_cavity} and~\ref{SNplus_cavity} show the normalized contour maps of the $\bm{e}_{z}$--components of the IVD-I vorticity modes $(\bm{R}_{N}^{+},\bm{S}_{N}^{+})$, respectively. For comparison, figures~\ref{RNplus_cavity_positive_Delta} and~\ref{SNplus_cavity_positive_Delta} present the results restricted to the conventional vortex regions with positive discriminant of the VGT. It is observed that both the rigid-rotation mode $\bm{R}_{N}^{+}$ and the spin/shear mode $\bm{S}_{N}^{+}$ are important within the primary vortex. The rigid-rotation behavior is well captured by $\bm{R}_{N}^{+}$ near the four corner points of the square obstacle, where the contribution from the shear mode $\bm{S}_{N}^{+}$ is also significant. Notably, an annular shear layer develops surrounding the primary vortex. The discriminant within the annular shear layer remains predominantly negative, which is automatically excluded by the conventional $\Delta$-criterion. Physically, the roll-up of shear layers gives rise to the formation of an axial vortex, and both structures coexist in a swirling system arising from strong coupling between longitudinal and transverse flow processes~\citep{Wu2006vorticity,Chen2026General}. In the regions near the top lid and the right cavity wall, the vorticity is dominated by $\bm{S}_{N}^{+}$, while $\bm{R}_{N}^{+}$ is relatively weak. The normalized contour maps of the IVD-II vorticity modes $(\bm{R}_{N}^{-},\bm{S}_{N}^{-})$ are displayed in figures~\ref{RNminus_cavity} and~\ref{SNminus_cavity}, respectively. Correspondingly, the plots restricted to $\Delta>0$ are illustrated in figures~\ref{RNminus_cavity_positive_Delta} and~\ref{SNminus_cavity_positive_Delta}. Their spatial patterns are very similar to those of IVD-I. The magnitude of $\bm{R}_{N}^{-}\bm{\cdot}\bm{e}_{z}$ is obviously higher than that of $\bm{S}_{N}^{-}\bm{\cdot}\bm{e}_{z}$. Both quantities correspond to the two eigenvalues of the rigid-rotation operator $\bm{\Phi}_{S}$. The sign of $\bm{S}_{N}^{-}\bm{\cdot}\bm{e}_{z}$ is opposite to that of $\bm{S}_{N}^{+}\bm{\cdot}\bm{e}_{z}$, and both quantities correspond to the two eigenvalues of the spin vorticity operator $\bm{\Gamma}_{S}$.
\begin{figure}[t]
	\centering
	\subfigure[$\mu\omega^2$]{
		\begin{minipage}[t]{0.5\linewidth}
			\centering
			\includegraphics[width=1.0\columnwidth,trim={0cm 1.3cm 0cm 1.5cm},clip]{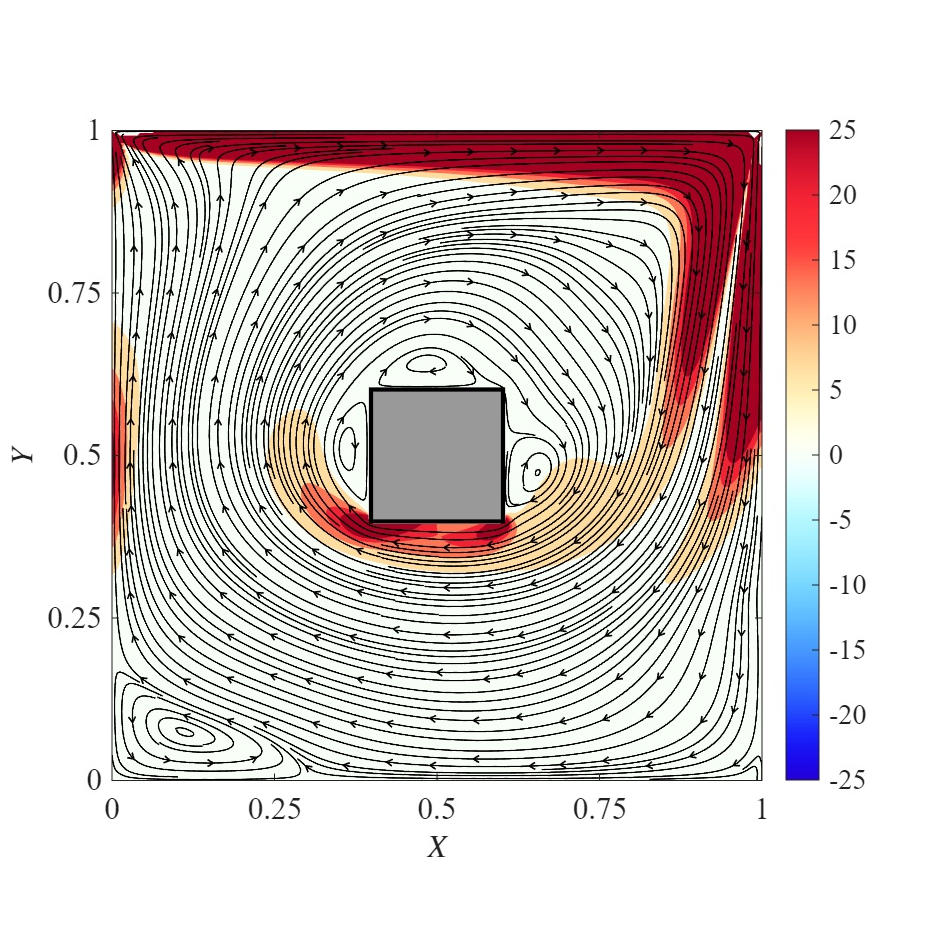}
			\label{Phi_omega_cavity24000}
		\end{minipage}%
	}%
	\subfigure[$\Phi_{B}$]{
		\begin{minipage}[t]{0.5\linewidth}
			\centering
			\includegraphics[width=1.0\columnwidth,trim={0cm 1.3cm 0cm 1.5cm},clip]{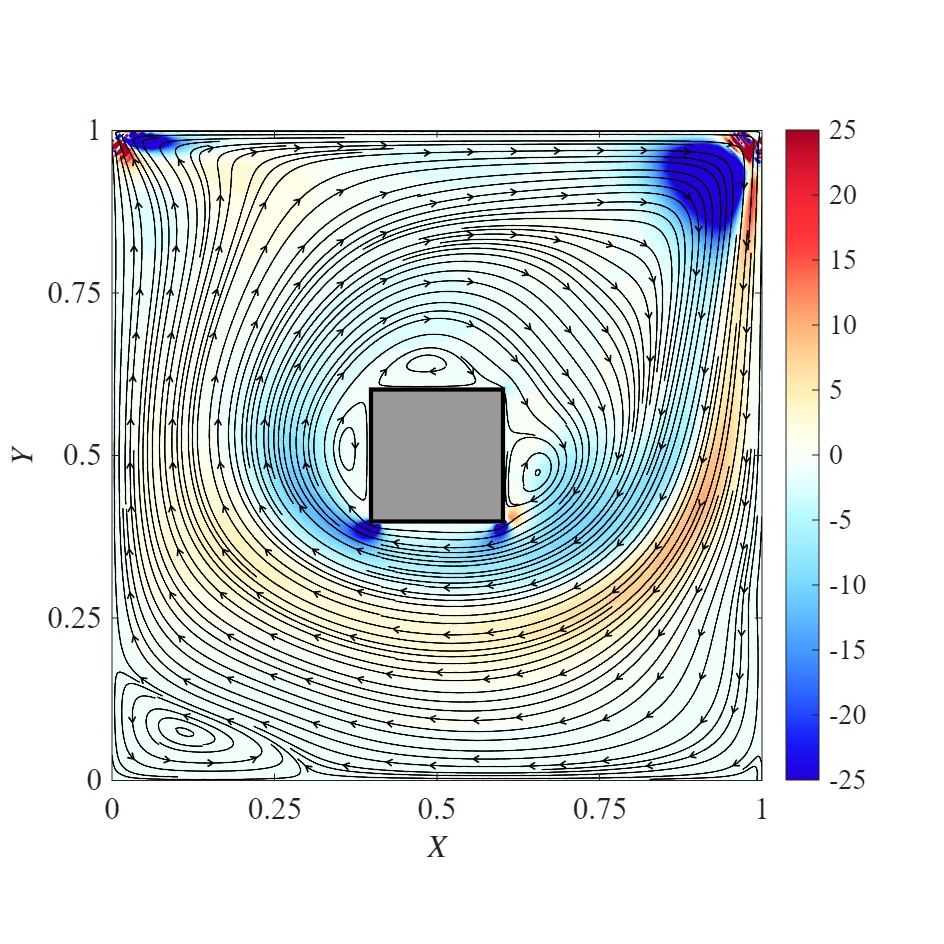}
			\label{Phi_B_cavity24000}
		\end{minipage}%
	}%
	
	\subfigure[$\Phi$]{
		\begin{minipage}[t]{0.5\linewidth}
			\centering
			\includegraphics[width=1.0\columnwidth,trim={0cm 1.3cm 0cm 1.5cm},clip]{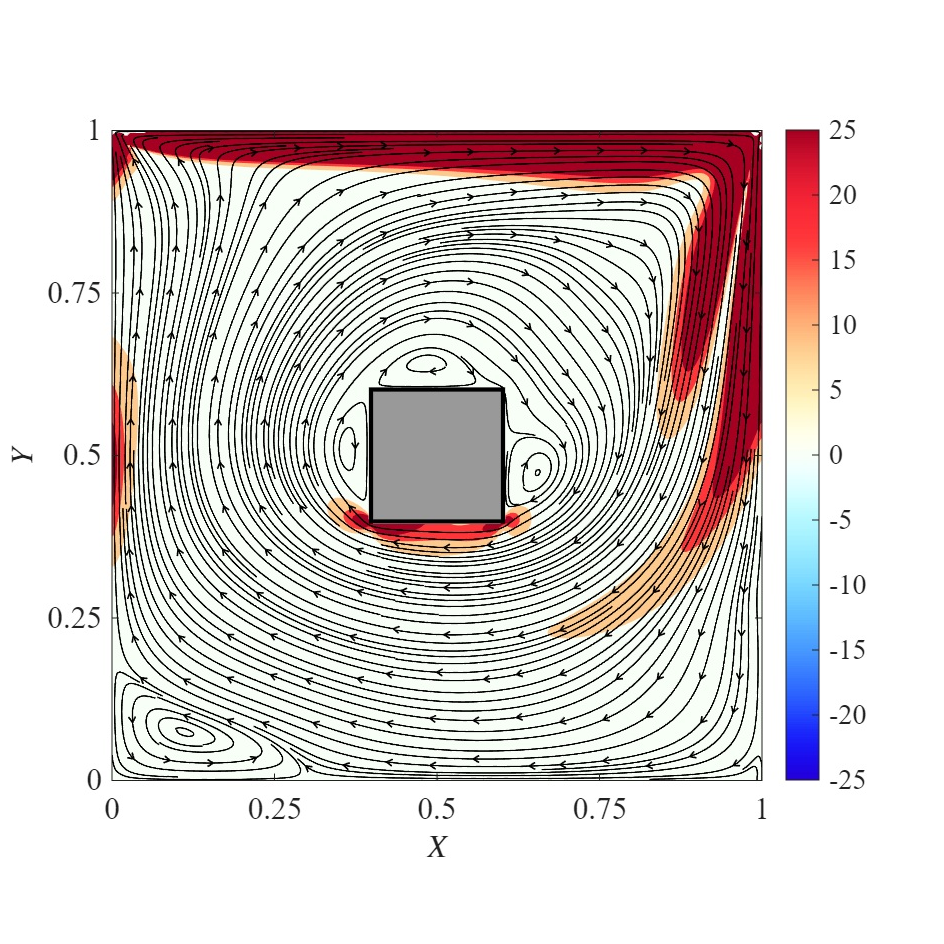}
			\label{Phi_S_cavity24000}
		\end{minipage}%
	}%
	\subfigure[$\mu\Delta$]{
		\begin{minipage}[t]{0.5\linewidth}
			\centering
			\includegraphics[width=1.0\columnwidth,trim={0cm 1.3cm 0cm 1.5cm},clip]{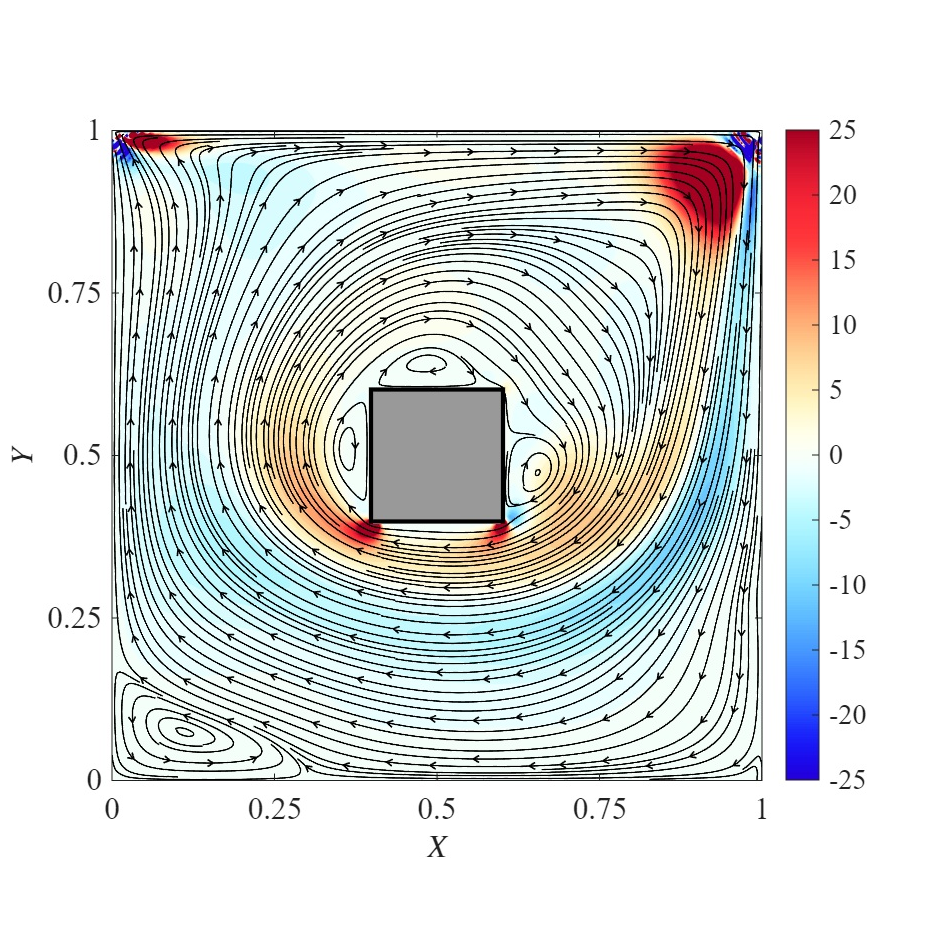}
			\label{Phi_B_Delta24000}
		\end{minipage}%
	}%
	\caption{Instantaneous contour maps of (a) $\mu\omega^2$, (b) $\Phi_{B}$, (c) $\Phi$, and (d) $\mu\Delta$ for the lid-driven cavity flow with internal square obstacle at the dimensionless time $t^*=9.375$.}
	\label{second_time_instant}
\end{figure}

We demonstrate the normalized quantities related to the viscous dissipation rate for $\mu\omega^2$ (figure~\ref{Phi_omega_cavity}), $\Phi_{B}$ (figure~\ref{Phi_B_cavity}), $\Phi$ (figure~\ref{Phi_S_cavity}), and $\mu\Delta$ (figure~\ref{Phi_B_Delta}) at the dimensionless time instant $t^{*}=4.688$. The term $\mu\omega^2$ in~\eqref{xx1} is directly associated with the enstrophy, which exhibits pronounced peaks in the primary vortex dominated by the rigid-rotation mode and in the wall-generated shear layers dominated by the spin/shear mode. Since the rigid-rotation mode cannot generate any viscous dissipation, it cannot be interpreted as an independent dissipation mechanism. For the present case ($\vartheta=\varepsilon=0$), it follows from~\eqref{Phi_B_and_Q} and~\eqref{xx5} that $\Phi_{B}=2\mu\operatorname{tr}(\bm{A}^2)=-4\mu\mathcal{Q}=-\mu\Delta$, which comprises the contributions from both the rigid-rotation and spin modes. Owing to the cancellation between $\Phi_{B}=-\mu\Delta$ (figure~\ref{Phi_B_cavity}) and the term $\mu\Delta$ (figure~\ref{Phi_B_Delta}) in $\mu\omega^2$, the total dissipation rate $\Phi$ is determined solely by shear, as evidenced from~\eqref{final_expression}. As displayed in figure~\ref{Phi_S_cavity}, the region of high $\Phi$ corresponds to the annular shear layer surrounding the primary vortex and to the shear layer developed along the right obstacle surface. Although $\Phi_{B}$ cannot be regarded as a standalone mechanism for viscous dissipation, it provides a new physical interpretation for the conventional criteria ($Q$ and $\Delta$) widely adopted in vortex identification, i.e., the work rate done by the surface deformation stress. Interestingly, the spatial structures of $(\mu\omega^2,\Phi_{B},\Phi)$ closely resemble those observed in the Lamb--Oseen vortex: the axial vortex dominated by the rigid--rotation mode is surrounded by a strong annular shear layer dominated by the shear mode. Moreover, as shown in figure~\ref{second_time_instant}, similar interpretations also apply at $t^*=9.375$, where three separate recirculation bubble structures form near the three lateral faces of the internal square obstacle. The total viscous dissipation rate arising from high shear is concentrated near the top and right walls of the cavity, as well as the bottom surface of the internal obstacle. In contrast, the contributions from the three recirculation bubble structures are negligible, and the flow therein is dominated by the rigid-rotation mode.

\section{Conclusions and discussions}\label{Conclusions and Outlook}
\begin{enumerate}
	\item This study proposes a new triple decomposition formula~\eqref{final_expression} for the viscous dissipation rate in a generic compressible Newtonian fluid. This rigorous result is developed on the basis of commutative vorticity operators, real Schur form, and invariant vorticity decompositions, in which the rigid rotation, pure shear, and normal straining components of local fluid motion are clearly separated. This notable feature differentiates the present study from prior works adopting single-vorticity paradigm.
	\item The viscous dissipation rate $\Phi$ is intrinsically decomposed into three physical constituents arising from pure shear (i.e., $\mu\lVert\bm{S}_{N}\rVert^2$), isotropic dilatation $(\mu_{b}\vartheta^2)$, and anisotropic straining $(4\mu\varepsilon^2/3)$. Consequently, rigid rotation definitely makes no actual contribution to $\Phi$. Note that both of the constituents from pure shear and anisotropic straining are caused by the dynamic viscosity. The constituent from isotropic dilatation is only caused by the bulk viscosity, independent of the dynamic viscosity.
	\item We discuss the relationship between the new triple decomposition formula~\eqref{final_expression} and the existing ones, such as those reported in~\citet{Andreopoulos2000} and~\citet{WuJZ1999} (see~\eqref{Wu_formula}). It is shown that the vortical term $\mu\omega^2$ and the surface-deformation-stress related term $\Phi_{B}\equiv-2\mu\bm{\nabla}\bm{\cdot}(\bm{B}\bm{\cdot}\bm{u})$ comprise nonphysical contributions from rigid rotation in the terms $\pm\mu\Delta$ (where $\Delta$ is the discriminant of the restricted velocity gradient tensor to the rotation-axis-normal plane). Since rigid rotation motion does not cause actual dissipation, these terms cannot be interpreted as independent dissipation mechanisms. Nevertheless, $\mu\omega^2=2\mu\Omega$ measures the strength of enstrophy $\Omega\equiv\omega^2/2$ while $\Phi_{B}$ equals exactly the work rate per unit volume done by the surface deformation stress. The shear dissipation rate $\mu\lVert\bm{S}_{N}\rVert^2$ comes from the term $\mu\omega^2$ while the isotropic dilatational dissipation rate $\mu_{b}\vartheta^2$ is a part of the term $\mu_{\vartheta}\vartheta^2$. The anisotropic straining dissipation rate $4\mu\varepsilon^{2}/3$ in the new formula originates from the normal straining contributions in both $\mu_{\vartheta}\vartheta^2$ and $\Phi_{B}$.
	\item We review the Bobyleff-Forsyth (B-F) formula for the viscous dissipation rate in incompressible flow and its compressible extension. These formulae provide effective theoretical expressions for evaluating the global dissipation rate within the single-vorticity-based framework. Using the new decomposition formula for the dissipation rate, we obtain a new integral identity in which the non-positive-definite surface integral term disappears and the contributions from pure shear, isotropic dilatation, and anisotropic straining to the global dissipation rate are clearly distinguished.
	\item These triple decomposition formulae are applied to analyze the spatial characteristics of the viscous dissipation rate in the Lamb-Oseen vortex and in the lid-driven cavity flow with an internal square obstacle at the Reynolds number $Re=1000$. These two distinct vortex systems share certain similarities in the observed swirling structures. Within the vortex core, $\mu\omega^2$ and $\Phi_{B}$ usually have opposite signs but comparable magnitudes; their mutual cancellation yields low--magnitude $\Phi$. In the annular shear band encircling the vortex core, $\Phi_B$ and $\Phi$ can reach comparable peak values where $\mu\omega^2$ is weak. In regions of strong $\mu\omega^2$, the spatial distributions of $\Phi_B$ and $\Phi$ are typically affected by the rolled-up shear layers generated from the wall.
	\item By combining the present theory with the reported numerical results, it may be inferred that the large--scale energetic tubular/axial vortices, dominated by the rigid--rotation mode, contribute negligibly to the dissipation rate, whereas the small--scale shear layers dominated by the shear mode account for the final dissipation of kinetic energy. This conclusion is conceptually consistent with the classical picture of the turbulent kinetic energy cascade. In future work, we will focus on applying this new formula to isotropic and wall--bounded turbulent flows, with the aim of revealing both the instantaneous structures and the turbulence statistics of the dissipation-rate constituents.
\end{enumerate}

\section*{Declarations}
\begin{itemize}
	\item \textbf{Funding} This work was funded by the National Natural Science
	Foundation of China (Grant No. 12402262).
	\item \textbf{Conflict of interest} The authors have no conflicts to disclose.
	\item \textbf{Data availability} The data that support the findings of this study are available from the corresponding author upon reasonable request.
	\item \textbf{Author contributions}	Tao Chen was involved in conceptualization, formal analysis, funding acquisition, investigation, visualization, methodology, the original draft preparation, review and editing of the manuscript. Yanxu Yao contributes to data acquisition and flow visualization.
	\item \textbf{Author ORCID} Tao Chen https://orcid.org/0000-0001-6838-204X.
\end{itemize}

\backmatter


\begin{appendices}




\end{appendices}


\bibliography{sn-bibliography}

@book{Wu2006vorticity,
  title={Vorticity and Vortex Dynamics},
  author={Wu, J.-Z. and Ma, H.-Y. and Zhou, M.-D.},
  year={2006},
  publisher={Springer},
  address={Berlin}
}

@article{Chen2025Kinematic,
  title={Kinematic vorticity decomposition for generic two-dimensional flow},
  author={Chen, T. and Liu, T.},
  journal={Physics of Fluids},
  volume={37},
  year={2025}
}

@article{Chen2026General,
  title={A general kinematic theory of fluid-element rotation and intrinsic vorticity decompositions},
  author={Chen, T. and Wu, J.-Z. and Mao, F. and Liu, T.},
  journal={Journal of Fluid Mechanics},
  volume={1032},
  pages={A55},
  year={2026}
}

@article{Chen2026Kinematic,
  title={Kinematic vorticity decompositions and operator commutativity},
  author={Chen, T.},
  journal={Physics of Fluids},
  volume={38},
  pages={027140},
  year={2026}
}

@article{LiuCQ2018,
  author    = {Liu, Chao and Gao, Yang and Tian, Shuying and Dong, Xiang},
  title     = {Rortex-A new vortex vector definition and vorticity tensor and vector decompositions},
  journal   = {Physics of Fluids},
  volume    = {30},
  pages     = {035103},
  year      = {2018},
}

@article{Chong1990General,
  author    = {Chong, M. S. and Perry, A. E. and Cantwell, B. J.},
  title     = {A general classification of three-dimensional flow fields},
  journal   = {Physics of Fluids A},
  volume    = {2},
  pages     = {765--777},
  year      = {1990},
}

@article{Dishington1965,
  author    = {Dishington, R. H.},
  title     = {Rate of surface-strain tensor},
  journal   = {American Journal of Physics},
  volume    = {33},
  pages     = {827--831},
  year      = {1965},
}

@book{Batchelor1967,
  author    = {Batchelor, G. K.},
  title     = {An introduction to fluid dynamics},
  publisher = {Cambridge University Press},
  address   = {Cambridge},
  year      = {1967},
}

@book{Truesdell1954,
  author = {Truesdell, C.},
  title = {The Kinematics of Vorticity},
  publisher = {Indiana University Press},
  address = {Bloomington, IN},
  year = {1954}
}

@article{Wu2005FluidKinematics,
  title={Fluid kinematics on a deformable surface},
  author={Wu, J.-Z. and Yang, Y.-T. and Luo, Y.-B. and Pozrikidis, C.},
  journal={Journal of Fluid Mechanics},
  volume={541},
  pages={371--381},
  year={2005}
}

@article{Xie2013,
author  = {Xie, X. L. and Chen, Y. and Shi, Q.},
title   = {Some studies on mechanics of continuous mediums viewed as differential manifolds},
journal = {Sci. China-Phys. Mech. Astron.},
volume  = {56},
pages   = {432--456},
year    = {2013},
}

@article{WuJZ1999,
author  = {Wu, Jie-Zhi and Zhou, Ye and Fan, Meng},
title   = {A note on kinetic energy, dissipation and enstrophy},
journal = {Physics of Fluids},
volume  = {11},
number  = {3},
pages   = {503--505},
year    = {1999},
}

@techreport{Hunt1988eddies,
author      = {Hunt, J. C. R. and Wray, A. A. and Moin, P.},
title       = {Eddies, streams, and convergence zones in turbulent flows},
year        = {1988},
institution = {Center for Turbulence Research, Stanford University},
number      = {CTR-S88},
type        = {Tech. Rep.},
}

@book{Lamb1932hydrodynamics,
  author = {Lamb, Horace},
  title = {Hydrodynamics},
  edition = {6},
  publisher = {Cambridge University Press},
  year = {1932},
  address={Cambridge},
}

@article{Oseen1912wirbel,
  author = {Oseen, Carl Wilhelm},
  title = {{\"U}ber die Wirbelbewegung in einer reibenden Fl{\"u}ssigkeit},
  journal = {Arkiv f{\"o}r Matematik, Astronomi och Fysik},
  volume = {7},
  pages = {14--26},
  year = {1912},
  language = {German}
}

@article{Jeong1995Vortex,
  author    = {J. Jeong and F. Hussain},
  title     = {On the identification of a vortex},
  journal   = {Journal of Fluid Mechanics},
  volume    = {285},
  pages     = {69--94},
  year      = {1995},
}

@article{Wang2019Liutex,
  author    = {Wang, Y. and Gao, Y. and Liu, J. and Liu, C.},
  title     = {{Explicit formula for the Liutex vector and physical meaning of vorticity based on the Liutex-Shear decomposition}},
  journal   = {Journal of Hydrodynamics},
  volume    = {31},
  number    = {3},
  pages     = {464--474},
  year      = {2019},
}

@article{Liu2020LiutexActa,
  author  = {Liu, C. Q.},
  title   = {Liutex-third generation of vortex definition and identification methods},
  journal = {Acta Aerodynamica Sinica},
  volume  = {38},
  number  = {3},
  pages   = {405--431, 478},
  year    = {2020},
}

@article{Liu2019ObjectiveRortex,
  author  = {Liu, Jianming and Gao, Yisheng and Liu, Chaoqun},
  title   = {An objective version of the Rortex vector for vortex identification},
  journal = {Physics of Fluids},
  volume  = {31},
  number  = {6},
  pages   = {065112},
  year    = {2019},
}

@article{Chen2026LagrangianVGT,
  author  = {Chen, Tao},
  title   = {Lagrangian dynamical theory of the velocity gradient tensor: real Schur form, Schur frame, characteristic vorticity modes, and commutative vorticity operators},
  journal = {Transport Phenomena},
  volume  = {1},
  number  = {4},
  pages   = {20260120},
  year    = {2026},
}

@Article{LiZhen2024,
  author = {Li, Z.},
  title =  {Schur {F}orms and {N}ormal-{N}ilpotent {D}ecompositions},
  year ={2024},
  journal = {Applied Mathematics and Mechanics},
  volume = {45},
  number={9},
  pages ={1-12},
}

@article{Tian2018VortexVector,
  author    = {Tian, S. and Gao, Y. and Dong, X. and Liu, C.},
  title     = {A definition of vortex vector and vortex},
  journal   = {Journal of Fluid Mechanics},
  volume    = {849},
  pages     = {312--339},
  year      = {2018},
}

@book{Richardson1922,
  author    = {Richardson, Lewis Fry},
  title     = {Weather Prediction by Numerical Process},
  publisher = {Cambridge University Press},
  address   = {Cambridge},
  year      = {1922},
  pages     = {236},
}

@book{Moin2024fundamentals,
  title={Fundamentals of Turbulent Flows},
  author={Parviz Moin and W. H. Ronald Chan},
  year={2024},
  address={Cambridge, UK},
  publisher={Cambridge University Press},
}

@article{Buaria2026turbulence,
  title={Turbulence intermittency and velocity gradients},
  author={Buaria, Dhawal and Pumir, Alain},
  journal={Journal of Fluid Mechanics},
  volume={1034},
  pages={P1},
  year={2026},
}

@article{Sarkar1991,
  title={The analysis and modelling of dilatational terms in compressible turbulence},
  author={Sarkar, S. and Erlebacher, G. and Hussaini, M. Y. and Kreiss, H. O.},
  journal={Journal of Fluid Mechanics},
  volume={227},
  pages={473--493},
  year={1991},
}

@article{Lele1994,
  title={Compressibility effects on turbulence},
  author={Lele, Sanjiva K.},
  journal={Annual Review of Fluid Mechanics},
  volume={26},
  pages={211--254},
  year={1994},
}

@article{Samtaney2001,
  title={Direct numerical simulation of decaying compressible turbulence and shocklet statistics},
  author={Samtaney, Ravi and Pullin, D. I. and Kosović, Branko},
  journal={Physics of Fluids},
  volume={13},
  pages={1415},
  year={2001},
}

@article{WangJC2012,
  title={Effect of compressibility on the small-scale structures in isotropic turbulence},
  author={Jianchun Wang and Yipeng Shi and Lian-Ping Wang and Zuoli Xiao and X. T. He and Shiyi Chen},
  journal={Journal of Fluid Mechanics},
  volume={713},
  pages={588--631},
  year={2012},
}

@article{Andreopoulos2000,
  title={Shock Wave-Turbulence Interactions},
  author={Yiannis Andreopoulos and Juan H. Agui and George Briassulis},
  journal={Annual Review of Fluid Mechanics},
  volume={32},
  pages={309--345},
  year={2000},
}

@article{Zeman1990,
  author = {Zeman, O.},
  title = {Dilatation dissipation: the concept and application in modeling compressible mixing layers},
  journal = {Physics of Fluids A},
  volume = {2},
  pages = {178--188},
  year = {1990},
}

@article{Johnson2024Multiscale,
  author    = {Johnson, Perry L. and Wilczek, Michael},
  title     = {Multiscale velocity gradients in turbulence},
  journal   = {Annual Review of Fluid Mechanics},
  volume    = {56},
  pages     = {463--490},
  year     = {2024},
}

@article{Kolar2007VortexID,
  author  = {Kol\'{a}\v{r}, V\'{a}clav},
  title   = {{Vortex identification: New requirements and limitations}},
  journal = {International Journal of Heat and Fluid Flow},
  year    = {2007},
  volume  = {28},
  number  = {4},
  pages   = {638--652},
}

@article{Helmholtz1858,
  title={{\"U}ber Integrale der hydrodynamischen Gleichungen, welche den Wirbelbewegungen entsprechen},
  author={Helmholtz, H.},
  journal={Journal f{\"u}r die reine und angewandte Mathematik},
  volume={55},
  pages={25--55},
  year={1858},
}

@article{Kronborg2023,
  author = {Kronborg, Joel and Hoffman, Johan},
  title = {{The triple decomposition of the velocity gradient tensor as a standardized real Schur form}},
  journal = {Physics of Fluids},
  volume = {35},
  number = {3},
  pages = {031703},
  year = {2023},
}

@Article{LiZhen2014,
  author = {Li, Z. and Zhang, X.-W. and He, F.},
  title =  {Evaluation of vortex criteria by virtue of the quadruple decomposition of velocity gradient tensor},
  year ={2014},
  journal = {Acta Physica Sinica},
  volume = {63},
  number={5},
  pages ={054704},
}

@article{Keylock2025,
  title = {The role of normal and non-normal contributions to enstrophy production in the near-wall region of a turbulent channel flow},
  author = {Keylock, Christopher J.},
  journal = {Journal of Fluid Mechanics},
  volume = {1006},
  pages = {A3},
  year = {2025},
}

@article{Keylock2018schur,
  author = {Keylock, C. J.},
  title = {{The Schur decomposition of the velocity gradient tensor for turbulent flows}},
  journal = {Journal of Fluid Mechanics},
  volume = {848},
  pages = {876--904},
  year = {2018}
}

@article{Nagata2020,
  title={Triple decomposition of velocity gradient tensor in homogeneous isotropic turbulence},
  author={Nagata, Ryosuke and Watanabe, Tomoaki and Nagata, Koji and da Silva, Carlos B.},
  journal={Computers and Fluids},
  volume={198},
  pages={104389},
  year={2020},
}

@article{Gao2019RortexVGT,
  author  = {Gao, Yisheng and Liu, Chaoqun},
  title   = {{Rortex based velocity gradient tensor decomposition}},
  journal = {Physics of Fluids},
  year    = {2019},
  volume  = {31},
  number  = {1},
  pages   = {011704},
}

@article{Arun2024,
    author = {Rahul Arun and Tim Colonius},
    title = {Velocity gradient partitioning in turbulent flows},
    journal = {Journal of Fluid Mechanics},
    volume = {1000},
    pages = {R5},
    year = {2024},
}

@article{Das2020,
    author = {Rishita Das and Sharath S. Girimaji},
    title = {Revisiting turbulence small-scale behavior using velocity gradient triple decomposition},
    journal = {New Journal of Physics},
    volume = {22},
    pages = {063015},
    year = {2020},
}

@article{Boukharfane2021,
  author  = {Boukharfane, Radouan and Er-raiy, Aimad and Alzaben, Linda and Parsani, Matteo},
  title   = {{Triple Decomposition of Velocity Gradient Tensor in Compressible Turbulence}},
  journal = {Fluids},
  year    = {2021},
  volume  = {6},
  number  = {3},
  pages   = {98},
}

@article{Keylock2019,
  title = {Turbulence at the {Lee} bound: maximally non-normal vortex filaments and the decay of a local dissipation rate},
  author = {Keylock, Christopher J.},
  journal = {Journal of Fluid Mechanics},
  volume = {881},
  pages = {283--312},
  year = {2019},
}

@article{Yu2021,
  author = {Yu, Jia-Lin and Zhao, Zhe and Lu, Xi-Yun},
  title = {Non-normal effect of the velocity gradient tensor and the relevant subgrid-scale model in compressible turbulent boundary layer},
  journal = {Physics of Fluids},
  volume = {33},
  pages = {025103},
  year = {2021}
}

@article{Beaumard2019,
  title = {The importance of non-normal contributions to velocity gradient tensor dynamics for spatially developing, inhomogeneous, turbulent flows},
  author = {Beaumard, P. and Buxton, O. R. H. and Keylock, C. J.},
  journal = {Journal of Turbulence},
  volume = {20},
  number = {9},
  pages = {577--598},
  year = {2019},
}

@article{BilbaoLudena2025,
  author = {Bilbao-Ludena, Juan Carlos and Papadakis, George},
  title = {Non-normality and small-scale statistics in a three-dimensional, separated shear flow},
  journal = {Journal of Fluid Mechanics},
  volume = {1010},
  pages = {A41},
  year = {2025},
}

@article{WuYF2020,
  title = {Energy dissipation analysis based on velocity gradient tensor decomposition},
  author = {Wu, Yifei and Zhang, Weihao and Wang, Yufan and Zou, Zhengping and Chen, Jiang},
  journal = {Physics of Fluids},
  volume = {32},
  number = {3},
  pages = {035114},
  year = {2020},
}

@article{Chu2025,
  title={{Liutex-shear interaction in Lamb-Oseen vortex and three-dimensional cylinder flow at Re=3900 simulated with SWLBM}},
  author={Chu, Xue-Sen and Jiang, Shang and Zhu, Jian-Song and Wang, Yi-Qian},
  journal={Journal of Hydrodynamics},
  year={2025},
  volume={37},
  number={2},
  pages={230--238},
}

@article{Bobyleff1873,
  author  = {Bobyleff, D.},
  title   = {Einige Betrachtungen {\"u}ber die Gleichungen der Hydrodynamik},
  journal = {Mathematische Annalen},
  volume  = {6},
  number  = {1},
  pages   = {72--84},
  year    = {1873}
}

@article{Forsyth1880,
  author  = {Forsyth, A. R.},
  title   = {On the motion of a viscous incompressible fluid},
  journal = {Messenger of Mathematics},
  volume  = {9},
  pages   = {134--139},
  year    = {1880}
}

@incollection{Serrin1959,
  author    = {Serrin, James},
  title     = {Mathematical Principles of Classical Fluid Mechanics},
  booktitle = {Handbuch der Physik},
  editor    = {Fl{\"u}gge, S.},
  volume    = {VIII/1},
  publisher = {Springer-Verlag},
  address   = {Berlin Heidelberg New York},
  pages     = {125--263},
  year      = {1959}
}

@article{Buresti2009,
  author    = {Guido Buresti},
  title     = {Notes on the role of viscosity, vorticity and dissipation in incompressible flows},
  journal   = {Meccanica},
  volume    = {44},
  pages     = {469--487},
  year      = {2009},
}

@article{Joseph2003,
  author    = {D. D. Joseph},
  title     = {Viscous potential flow},
  journal   = {Journal of Fluid Mechanics},
  volume    = {479},
  pages     = {191--197},
  year      = {2003},
}

@book{Buresti2012elements,
  author    = {Buresti, Guido},
  title     = {Elements of Fluid Dynamics},
  publisher = {Imperial College Press},
  address   = {London},
  year      = {2012},
  series    = {ICP Fluid Mechanics},
  volume    = {3},
}

@article{Chen2024,
  author    = {Tao Chen and Jie-Zhi Wu and Tianshu Liu and David M. Salazar},
  title     = {Boundary sources of velocity gradient tensor and its invariants},
  journal   = {Physics of Fluids},
  volume    = {36},
  number    = {11},
  pages     = {117161},
  year      = {2024},
}

@article{Mao2022a,
  author    = {F. Mao and L. Kang and L. Liu and J. Wu},
  title     = {A unified theory for gas dynamics and aeroacoustics in viscous compressible flows. Part I. Unbounded fluid},
  journal   = {Acta Mechanica Sinica},
  volume    = {38},
  pages     = {321492},
  year      = {2022},
}

@article{Qian1992lattice,
  title={Lattice {BGK} models for {Navier-Stokes} equation},
  author={Qian, Y. H. and d'Humi{\`e}res, D. and Lallemand, P.},
  journal={Europhysics Letters},
  volume={17},
  number={6},
  pages={479--484},
  year={1992},
}

@article{HeLuo1997,
  title={Lattice {Boltzmann} model for the incompressible {Navier-Stokes} equation},
  author={He, Xiaoyi and Luo, Li-Shi},
  journal={Journal of Statistical Physics},
  volume={88},
  number={3},
  pages={927--944},
  year={1997},
}

@article{Chen1998lattice,
  title={Lattice {Boltzmann} method for fluid flows},
  author={Chen, Shiyi and Doolen, Gary D.},
  journal={Annual Review of Fluid Mechanics},
  volume={30},
  number={1},
  pages={329--364},
  year={1998},
}

@article{Huang2020,
  author={Tingting Huang and Hee-Chang Lim},
  title={Simulation of Lid-Driven Cavity Flow with Internal Circular Obstacles},
  journal={Applied Sciences},
  volume={10},
  pages={4583},
  year={2020},
}

@article{Rajan2021,
  author={Rajan, I. and Perumal, D. A.},
  title={Flow dynamics of lid-driven cavities with obstacles of various shapes and configurations using the lattice Boltzmann method},
  journal={Journal of Thermal Engineering},
  volume={7},
  pages={83--102},
  year={2021}
}

@article{LiYang2022,
  author={Li, Y. and Xia, Z. H.},
  title={A neutrally buoyant finite-size spherical particle in three-dimensional lid-driven cavity flow},
  journal={Acta Aerodynamica Sinica},
  volume={40},
  number={3},
  pages={109--119},
  year={2022},
  note={(in Chinese)}
}

@inproceedings{TanH2023,
  author={Tan, Huaxing and Cheng, Lianglun and Wang, Zhuowei},
  title={Parallel Simulation of Lid-Driven Flow with Internal Square Obstacle},
  booktitle={Proceedings of the 2023 15th International Conference on Machine Learning and Computing},
  pages={12--18},
  year={2023},
}

@article{Zhang2026effect,
  title={Effect of a rear-attached splitter plate on the vortex dynamics and turbulence characteristics in a cylinder wake},
  author={Yuxin Zhang and Xiaoying Ju and Hongyi Jiang},
  journal={Journal of Fluid Mechanics},
  volume={1034},
  pages={A20},
  year={2026},
}

@article{Elsner1996,
  author={Elsner, J. W. and Elsner, W.},
  title={On the measurement of turbulence energy dissipation},
  journal={Measurement Science and Technology},
  volume={7},
  pages={1334--1348},
  year={1996},
}

@article{Watanabe2020,
  author={Watanabe, T. and Tanaka, K. and Nagata, K.},
  title={Characteristics of shearing motions in incompressible isotropic turbulence},
  journal={Physical Review Fluids},
  volume={5},
  pages={072601(R)},
  year={2020},
}

@article{Moffatt1994,
  AUTHOR = {Moffatt, H. K. and Kida, S. and Ohkitani, K.},
  TITLE = {{Stretched vortices -- the sinews of turbulence; large-Reynolds-number asymptotics}},
  JOURNAL = {Journal of Fluid Mechanics},
  VOLUME = {259},
  PAGES = {241--264},
  YEAR = {1994},
}

@article{Reynolds1972,
  AUTHOR = {Reynolds, W. C. and Hussain, A. K. M. F.},
  TITLE = {{The mechanics of an organized wave in turbulent shear flow. Part 3. Theoretical models and comparisons with experiments}},
  JOURNAL = {Journal of Fluid Mechanics},
  VOLUME = {54},
  PAGES = {263--288},
  YEAR = {1972},
}

@book{Fu2010DNS,
  title = {Direct Numerical Simulation of Compressible Turbulence},
  author = {Fu, Dexun and Ma, Yanwen and Li, Xinliang and Wang, Qiang},
  year = {2010},
  publisher = {Science Press},
  address = {Beijing},
  note = {(in Chinese)}
}

@article{Tanaka1993,
  title = {Characterization of vortex tubes and sheets},
  author = {Tanaka, Mitsuru and Kida, Shigeo},
  journal = {Physics of Fluids A},
  volume = {5},
  pages = {2079--2082},
  year = {1993},
}

@article{Kolmogorov1941b,
  author = {Kolmogorov, A. N.},
  title = {The local structure of turbulence in incompressible viscous fluid for very large {R}eynolds numbers},
  journal = {Dokl. Akad. Nauk SSSR},
  volume = {30},
  pages = {299--303},
  year = {1941},
}

@article{Kolmogorov1941a,
  author = {Kolmogorov, A. N.},
  title = {Dissipation of energy in locally isotropic turbulence},
  journal = {Dokl. Akad. Nauk SSSR},
  volume = {32},
  pages = {16--18},
  year = {1941},
}

@book{Pope2000,
  author = {Pope, S. B.},
  title = {Turbulent Flows},
  publisher = {Cambridge University Press},
  address = {Cambridge, UK},
  year = {2000},
}

\end{document}